\documentclass[11pt,letterpaper]{article}

\usepackage{stmaryrd}
\usepackage{amsmath,amssymb,amsthm}
\usepackage{authblk}
\usepackage{braket}
\usepackage{caption}
\usepackage{xcolor}
\usepackage{graphicx}
\usepackage{float}
\usepackage{mdframed}
\usepackage{tikz}
\usetikzlibrary{arrows.meta,calc,positioning}
\tikzset{qfe step/.style={circle,draw=black!55,fill=black!5,line width=.45pt,
    minimum size=.34cm,inner sep=1pt,font=\footnotesize\bfseries}}
\DeclareRobustCommand{\qfestep}[1]{%
    \tikz[baseline=(qfestep.base)]\node[qfe step] (qfestep) {#1};}
\usepackage{xspace}
\usepackage[margin=1in]{geometry}
\usepackage{aliascnt}
\usepackage[colorlinks=true,linkcolor=blue,citecolor=blue,urlcolor=blue]{hyperref}
\usepackage{cleveref}

\makeatletter
\newcommand{\framedblock@begin}[3]{%
    \begin{mdframed}[
        linewidth=0.4pt,
        linecolor=black,
        backgroundcolor=white,
        innerleftmargin=8pt,
        innerrightmargin=8pt,
        innertopmargin=6pt,
        innerbottommargin=6pt,
        skipabove=\intextsep,
        skipbelow=\intextsep,
        splittopskip=\topskip,
        splitbottomskip=6pt,
        needspace=6\baselineskip,
        nobreak=false,
        everyline=false,
        font=\small
    ]%
    \@beginparpenalty=\@M
    \refstepcounter{#1}%
    \NR@gettitle{#3}%
    \addcontentsline{\csname ext@#1\endcsname}{#1}{\protect\numberline{\csname the#1\endcsname}#3}%
    {\normalfont\normalsize\bfseries\raggedright
        \interlinepenalty=\@M
        \noindent #2~\csname the#1\endcsname: #3\par
    }%
    \nobreak\vspace{4pt}%
    \hrule height 0.4pt\relax
    \nobreak\vspace{6pt}%
    \@afterheading
    \ignorespaces
}
\newcommand{\newframedblock}[4]{%
    \newaliascnt{#1}{theorem}%
    \crefname{#1}{#2}{#3}%
    \Crefname{#1}{#2}{#3}%
    \expandafter\newcommand\csname ext@#1\endcsname{#4}%
    \expandafter\newcommand\csname list#1name\endcsname{List of #3}%
    \expandafter\newcommand\csname listof#1s\endcsname{\listof{#1}{\csname list#1name\endcsname}}%
    \newenvironment{#1}[1]{\framedblock@begin{#1}{#2}{##1}}{\end{mdframed}}%
}
\makeatother

\newcommand{\newsharedtheorem}[2]{%
  \newaliascnt{#1}{theorem}%
  \newtheorem{#1}[#1]{#2}%
  \aliascntresetthe{#1}%
}

\newtheorem{theorem}{Theorem}[section]
\newsharedtheorem{lemma}{Lemma}
\newsharedtheorem{corollary}{Corollary}
\newsharedtheorem{claim}{Claim}
\theoremstyle{definition}
\newsharedtheorem{definition}{Definition}
\theoremstyle{remark}
\newsharedtheorem{remark}{Remark}
\newframedblock{protocol}{Protocol}{Protocols}{lop}
\newframedblock{algorithm}{Algorithm}{Algorithms}{loa}
\newframedblock{functionality}{Functionality}{Functionalities}{lofn}

\newcommand{\hybridbranch}[1]{\textcolor{magenta!80!black}{\textbf{#1}}}

\makeatletter
\newcommand{\sharetheoremcounter}[1]{%
    \counterwithin*{#1}{section}%
    \expandafter\let\csname c@#1\endcsname\c@theorem
    \expandafter\let\csname the#1\endcsname\thetheorem
    \expandafter\let\csname theH#1\endcsname\theHtheorem
    \expandafter\let\csname p@#1\endcsname\p@theorem
    \expandafter\def\csname cl@#1\endcsname{\cl@theorem}%
}
\sharetheoremcounter{equation}
\sharetheoremcounter{figure}
\sharetheoremcounter{table}
\makeatother

\crefname{claim}{Claim}{Claims}
\crefname{corollary}{Corollary}{Corollaries}
\crefname{definition}{Definition}{Definitions}
\crefname{equation}{Equation}{Equations}
\crefname{figure}{Figure}{Figures}
\crefname{lemma}{Lemma}{Lemmas}
\crefname{remark}{Remark}{Remarks}
\crefname{section}{Section}{Sections}
\crefname{subsection}{Section}{Sections}
\crefname{subsubsection}{Section}{Sections}
\crefname{table}{Table}{Tables}
\crefname{theorem}{Theorem}{Theorems}

\newcommand{\abs}[1]{\lvert #1 \rvert}
\newcommand{\dyad}[1]{\ket{#1}\!\bra{#1}}

\newcommand{\norm}[1]{\left\lVert #1 \right\rVert}
\newcommand{\of}[1]{\left(#1\right)}

\renewcommand{\set}[1]{\left\{#1\right\}}

\newcommand{\sample}{\mathrel{\overset{\$}{\gets}}}
\DeclareMathOperator{\id}{id}
\DeclareMathOperator{\Img}{Im}
\DeclareMathOperator{\poly}{poly}
\DeclareMathOperator{\tr}{tr}
\DeclareMathOperator{\Span}{span}
\DeclareMathOperator{\Sym}{Sym}
\DeclareMathOperator*{\E}{\mathbb{E}}

\newcommand{\Tr}{\tr}
\newcommand{\negl}{\operatorname{negl}}

\newcommand{\comp}{\stackrel{\scriptscriptstyle\mathrm{C}}{\equiv}}
\newcommand{\stat}{\stackrel{\scriptscriptstyle\mathrm{S}}{\equiv}}

\newcommand{\cA}{\mathcal{A}}

\newcommand{\cF}{\mathcal{F}}

\newcommand{\cR}{\mathcal{R}}

\newcommand{\bbN}{\mathbb{N}}

\newcommand{\secparam}{\kappa}
\newcommand{\numinputs}{\ell_{\mathsf{in}}}

\newcommand{\codelength}{\ell_{\mathsf{code}}}

\newcommand{\AliceInputLength}{\ensuremath{\ell_A}}
\newcommand{\BobInputLength}{\ensuremath{\ell_B}}

\newcommand{\acc}{\mathsf{acc}}
\newcommand{\rej}{\mathsf{rej}}
\newcommand{\abort}{\mathsf{abort}}

\newcommand{\adv}{\mathcal{A}}
\newcommand{\aux}{\mathsf{aux}}
\newcommand{\Sim}{\mathsf{Sim}}
\newcommand{\REAL}{\mathsf{REAL}}
\newcommand{\IDEAL}{\mathsf{IDEAL}}

\newcommand{\Hyb}{\mathsf{Hyb}}

\newcommand{\Ffair}{\mathcal{F}_{\mathsf{FE}}\xspace}

\newcommand{\VerCircuit}{\mathsf{Ver}\xspace}
\newcommand{\trusted}{\mathsf{T}\xspace}
\newcommand{\logicalwidth}{\ensuremath{{w}}}
\newcommand{\pty}{\mathsf{p}}
\newcommand{\counter}{\mathsf{ctr}}
\newcommand{\faccept}{\mathsf{acc}}
\newcommand{\freject}{\mathsf{rej}}
\newcommand{\classicalTrust}{\mathsf{CTTP}\xspace}
\newcommand{\trustQStorage}{\mathsf{CTQS}\xspace}
\newcommand{\leak}{\mathsf{leak}\xspace}
\newcommand{\ppt}{\textsc{ppt}\xspace}
\newcommand{\qpt}{\textsc{qpt}\xspace}

\newcommand{\QECC}{\mathsf{QECC}}
\newcommand{\QEnc}{\mathsf{QECC.Enc}}
\newcommand{\QDec}{\mathsf{QECC.Dec}}
\newcommand{\QDecZ}{\mathsf{QECC.Dec}^{Z}}
\newcommand{\QTrans}{\mathsf{QECC.Trans}}
\newcommand{\OTP}{\mathsf{OTP}}

\newcommand{\PauliGroup}{\mathcal{P}}
\newcommand{\PauliGroupOf}[1]{\PauliGroup^{\otimes #1}}
\newcommand{\CNOT}{\mathsf{CNOT}}
\newcommand{\Ham}{\mathsf{Ham}}

\newcommand{\loPh}[2]{_{#1,#2}}
\newcommand{\loPhLa}[3]{_{#1,#2}^{(#3)}}

\newcommand{\PiGate}{\Pi_{\mathsf{gate}}}
\newcommand{\PiMeas}{\Pi_{\mathsf{meas}}}
\newcommand{\PiOne}{\Pi_{\mathsf{OneSide}}}
\newcommand{\PiFair}{\Pi_{\mathsf{FE}}}

\ifdefined\Draft
\newcommand{\Ethan}[1]{{\color{olive}[Ethan: #1]}}
\newcommand{\Hao}[1]{{\color{blue}[Hao: #1]}}
\newcommand{\Aravind}[1]{{\color{red}[Aravind: #1]}}
\newcommand{\Justin}[1]{{\color{teal}[Justin: #1]}}
\newcommand{\Codex}[1]{{\color{purple}[Codex: #1]}}
\newcommand{\TODO}[1]{{\color{brown}[TODO: #1]}}

\else
\newcommand{\Ethan}[1]{}
\newcommand{\Hao}[1]{}
\newcommand{\Aravind}[1]{}
\newcommand{\Justin}[1]{}
\newcommand{\Codex}[1]{}
\newcommand{\TODO}[1]{}
\fi

\title{Quantum Fair Exchange}
\author[1]{Hao Chung}
\author[2]{Yi Lee}
\author[3]{Justin Raizes}
\author[4]{Sri AravindaKrishnan Thyagarajan}

\affil[1]{LayerZero Labs, Canada\protect\\
\href{mailto:chunghaoqc@gmail.com}{\texttt{chunghaoqc@gmail.com}}}
\affil[2]{University of Maryland, USA\protect\\
\href{mailto:ylee1228@umd.edu}{\texttt{ylee1228@umd.edu}}}
\affil[3]{NTT Research, USA\protect\\
\href{mailto:jraizes@alumni.cmu.edu}{\texttt{jraizes@alumni.cmu.edu}}}
\affil[4]{University of Sydney, Australia\protect\\
\href{mailto:aravind.thyagarajan@sydney.edu.au}{\texttt{aravind.thyagarajan@sydney.edu.au}}}

\begin{document}

\maketitle

\begin{abstract}
In quantum fair exchange, two mutually distrustful parties exchange quantum states whose validity can be publicly checked.
Fairness requires that an honest party receive the other party's verified state if the exchange succeeds,
or recover its own state after verification if it fails.
Unlike classical data, which parties can copy before an exchange,
quantum states in general admit no such backup.

In this work, we give the first formal treatment of quantum fair exchange via a simulation-based definition
and establish two complementary results.
\begin{enumerate}
\item
On the impossibility side, we show that, with a fully classical trusted third party,
quantum fair exchange is impossible for non-trivial verification circuits, even against fail-stop adversaries.
We give two incomparable results.
The first is information-theoretic: it rules out perfect security whenever both accepting subspaces have dimension at least two.
The second is computational: assuming unclonable states exist, it rules out negligible-error security for exchanging such states,
without any restriction on the dimension of the accepting subspaces.
\item
On the feasibility side, we consider a trusted party whose only quantum capability is storage:
it can receive, store, and send quantum states, but performs no quantum computation.
In light of the impossibility results, this is arguably the minimal quantum capability a trusted party needs to enable quantum fair exchange.
In this setting, we construct a protocol that achieves quantum fair exchange
provided the trusted party is given input-independent quantum states from a trusted preprocessing phase.
Whether this preprocessing can be removed remains open.
\end{enumerate}

\end{abstract}

\clearpage
\setcounter{tocdepth}{3}
\tableofcontents
\clearpage

\section{Introduction}

Can two parties exchange unknown quantum states? 
This question places two basic ideas in direct tension.
Fair exchange demands that transfer be atomic.
A successful execution delivers to each party the item promised by the other,
and a failed execution leaves an honest party in possession of its own item.
Over classical data the second requirement is a matter of bookkeeping, since a
party may submit a copy of its input and retain the original.
Over quantum data no such copy is available~\cite{WoottersZurek82}, and
rollback has no such straightforward implementation.

Classical fair exchange has a long history in contract signing and the
exchange of signatures, secrets, and other digital goods~\cite{C:EveGolLem82,
BenOrGoldreichMicaliRivest90,EC:AsoShoWai98}.
Its difficulty lies in coordinating delivery between parties that may stop
participating, and classical impossibility results constrain what communication
alone can achieve~\cite{PagniaGaertner99}.
Trusted third parties (TTP) provide a standard solution by completing interrupted
exchanges or resolving disputes~\cite{EC:AsoShoWai98}.

For quantum data, however, failure has a different meaning.
A quantum banknote, signing token, secret keys or other cryptographic state may be valuable
precisely because no efficient party can create another accepted
copy~\cite{Wiesner83,AaronsonChristiano12,JC:Zhandry21}.
Suppose Alice submits such a state to an exchange and Bob submits garbage.
By the time Bob's deviation is detected, Alice's state may already have been
transmitted, measured, or incorporated into an authenticated computation.
Returning a rejection flag does not restore the lost state,
so Alice bears the entire loss.
The rejection branch must therefore specify not only a decision but also
a usable quantum state that remains with the honest party.

% \Hao{I suggest removing this paragraph, and directly go to defining quantum fair exchange.
% This also explains why an intermediary is natural.
% If one party obtains the other's state before completing its own transfer,
% it can stop and leave the other party without either state.
% That party can then stop before completing its own transfer.
% A TTP can avoid this imbalance by withholding both outputs
% until both inputs have been verified.
% In the quantum setting, however, withholding is not enough.
% The TTP must preserve the submitted states while verification is in
% progress and must retain the ability to exchange or return them once the
% outcome is fixed.
% Quantum fair exchange is therefore both a release problem and a custody
% problem.}

\smallskip\noindent\textbf{Quantum fair exchange in more detail.}
For $b\in\{0,1\}$, party $P_b$ holds a quantum state $\rho_b$. The parties agree on public projective verification circuits
$\mathsf{Ver}_0$ and $\mathsf{Ver}_1$, where $\mathsf{Ver}_b$
checks the input supplied by $P_b$.
Each verification returns a decision and a residual quantum state.
The exchange is required to be all or nothing.
If the exchange completes, each party receives the other party's accepted
residual state.
If it fails, an honest party with a valid input recovers its own accepted
residual state, and the adversary does not receive that state.
We formalize these requirements through an ideal functionality
$\Ffair$, which specifies the joint output states on both successful
and failed exchanges
(\Cref{fig:main_functionality,sec:formal_model}).

% This requirement can be formally captured through an ideal functionality
% $\mathcal F_{\mathsf{FE}}$ shown in \Cref{fig:main_functionality}.
% The functionality takes custody of both states and releases nothing until the
% verification outcome is fixed.
% If both verifications accept, it sends each accepted state to the opposite
% party.
% Otherwise, it returns the honest party's accepted state to its original owner.
% The exchange is therefore decided while both states remain under trusted
% custody.
% Security is defined through simulation:
% For every adversary controlling one exchange party, there must exist a
% simulator interacting only with $\mathcal F_{\mathsf{FE}}$ such that the real
% and ideal executions are  indistinguishable.
% The ideal functionality thus specifies both what the adversary may learn and
% which state each party receives in every outcome.

An unrestricted quantum TTP can realize $\mathcal F_{\mathsf{FE}}$ trivially: 
It can receive both states, run the verification circuits, and then exchange
or return the resulting states.
This establishes feasibility, but it does not identify which part of that power is necessary.
Is a trusted party needed?
Can the trusted party be purely classical?
If some quantum capability is necessary, how limited can it be?
In this work, we formally study this resource boundary that enables quantum fair exchange.

\subsection{Our Contributions}

\paragraph{A simulation based definition.}
We define quantum fair exchange through an ideal functionality $\Ffair$
(\Cref{fig:main_functionality,sec:formal_model}).
The functionality verifies the honest party's input and then allows the
adversary either to abort or to submit a state.
An abort returns the honest party's residual state.
Otherwise, the functionality verifies the submitted state and exchanges the
two residual states exactly when both verifications accept.
If either verification rejects, it returns the residual states to their
original owners.

Security requires that every real adversarial execution be simulatable using
only this interface.
The comparison concerns the joint outputs, including the honest party's
quantum output and the adversary's side information.
% Thus the definition specifies both the permitted release of information and
% the state returned when the exchange fails.

\paragraph{Classical TTP is insufficient.}
Our second result takes a first step at establishing a resource boundary for the TTP. 
We consider the TTP to have only classical internal state and classical communication.
We present two impossibility results for quantum fair exchange with a classical TTP.
Both results hold even against \emph{fail-stop} adversaries.
Such an adversary follows the protocol honestly and simply stops sending messages at some point.
Since stopping is just one way to deviate, every fail-stop adversary is also a malicious adversary.
Hence a protocol secure against malicious adversaries is in particular secure against fail-stop ones,
and ruling out the latter also rules out the former.
The first impossibility result is information-theoretic:
all parties are computationally unbounded
and the exchange parties may additionally apply quantum operations.
Henceforth, a quantum fair exchange protocol is called \emph{perfectly complete} 
if both parties accept with probability 1 when both parties are honest.

\smallskip
\noindent\textbf{(Informal) Theorem 1. [Formally Theorem~\ref{thm:fair-exchange-impossible-alternating}]}
{\em 
% Suppose the trusted third party is purely classical, and the exchange parties are computationally unbounded.
Let $\mathsf{Ver}_0$ and $\mathsf{Ver}_1$ be projective verification
procedures whose accepting subspaces both have dimension at least two.
Then no protocol is both perfectly complete 
and guarantees that an honest party either obtains the other valid input or retains the valid state
that it submitted.}
\smallskip

% \Hao{This paragraph is a bit deplicate with the technical overview section, so I suggest to remove it.
% The proof reduces such a protocol to a basis guessing game on BB84
% states~\cite{BennettBrassard84}, with the dimension condition allowing an
% unknown qubit to be embedded in each accepting subspace.
% The key observation is that the classical state of the TTP can be copied,
% allowing each party to continue separately with its own copy while the
% other party is absent.
% Only the TTP's state is copied, and this step is unavailable when it holds
% an unknown quantum register, leaving room for the positive result below.
% The obstruction therefore persists even when the exchange parties have
% unlimited quantum computation and the only deviation is to stop sending
% messages at a round fixed before execution.
% Moreover, a protocol without an intermediary is a special case in which the
% classical TTP is unused, so the same impossibility applies.}

The dimension condition in the above Theorem is not an artifact of the reduction proof.
A one dimensional accepting subspace contains a single state determined by the
public verification circuit, 
so either party can directly construct that state from the circuit description
regardless of the other party's input,
so no unconditional impossibility can hold.
Any impossibility in this case must therefore be computational.

Our second impossibility result is computational:
We assume the existence of unclonable states defined in ~\cite[Section 3.3]{TCC:GoyMalRai24}.
Briefly, a generator produces a quantum state and a public label that
specifies its verifier.
An honestly generated state is accepted with overwhelming
probability and is negligibly disturbed by verification.
Given one such state and its label, no efficient adversary can
produce two registers that both pass verification under that label.
The two registers need not contain identical states.
Public key quantum money is the instantiation given there, with the serial
number as the label.

\smallskip
\noindent\textbf{(Informal) Theorem 2. [Formally Theorem~\ref{thm:fair-exchange-impossible-unclonable}]}
{\em Let $(\mathsf{Gen},\mathsf{Ver})$ be a family of unclonable states with projective verification.
Suppose each party $P_b$ holds a state produced by $\mathsf{Gen}$ with public
label $\ell_b$, and let $\mathsf{Ver}_b$ be the corresponding verification procedure.
Then no protocol is both complete and guarantees that an honest party either obtains the other valid input or retains the valid state that it submitted,
even when negligible error is allowed, 
and the accepting subspaces are one dimensional.}
\smallskip

Theorem~2 thus covers one-dimensional accepting subspaces, which Theorem~1 must exclude.
In that case the label still determines the unique valid state,
so an unbounded party could reconstruct it;
unclonability ensures that no efficient party can.

% \Hao{I suggest not mentioning the proof idea here, and just interpreting the result. 
% The reduction only needs to produce two states accepted under the same
% public label, so it does not require the outputs to be identical copies.
% Sampling the stopping round at random keeps the reduction efficient.}
% \Aravind{Is this fine for a non-trivial observation about the proof?}

\paragraph{Quantum storage with trusted preprocessing suffices.}
The impossibility results motivate separating the TTP's role in \emph{holding
the inputs} from the quantum computation needed to verify them.
Receiving, storing, and returning or forwarding quantum registers are
the operations naturally associated with this custody role.
This suggests a restricted extension of a classical TTP: give it the
ability to hold quantum information, while delegating verification to
the exchange parties.
Accordingly, our online TTP can receive, store, and send quantum registers,
but cannot apply quantum gates or perform measurements.
Its choices of which registers to send, and to whom, depend only on
\textit{classical information}.
The question is whether this limited interface can support verification
without compromising the ability to recover an honest input.

Since this restriction also prevents the TTP from preparing quantum
states, we separately allow trusted preprocessing.
Before the exchange, a trusted source supplies an inventory of prepared quantum states.
The inventory depends \emph{only} on the security parameter and the public
verification circuits, and is \emph{independent} of the parties' inputs.
Trusted quantum preparation can therefore be completed before any input
is supplied, and the source need not participate in the exchange.
All quantum computation and measurement during the exchange are
performed by the exchange parties.

\noindent\textbf{(Informal) Theorem 3.}
{\em
For any two public efficient projective verification circuits, a TTP
with quantum storage and trusted preprocessing suffices to statistically
realize $\Ffair$ against one malicious exchange party.
The protocol has perfect correctness and requires no computational
assumptions.
}
\smallskip
% \smallskip
% \noindent\textbf{(Informal) Theorem 3.}
% {\em
% For any two public efficiently computable verification circuits over Pauli gates,
% $H$, $\CNOT$, $P$, $T$, and computational basis measurements \Aravind{Can this be abstracted as some circuit class?} \Justin{I'm guessing AI wrote this theorem statement because it's exactly the kind of over-hedging it likes to do. We can handle any efficient verification circuit up to negligible error because this class is universal.}, a TTP
% with quantum storage supplied with the prescribed trusted inventory
% suffices to statistically realize $\Ffair$ against one malicious
% exchange party.
% The protocol has perfect correctness and requires no computational
% assumptions.
% }
% \smallskip

In particular, public verifiers for two quantum money
schemes with projective verification can serve as the verification circuits of our protocol.
The above theorem gives a
statistically secure exchange of their banknotes, including
recovery on rejection as specified by $\Ffair$.
The exchange protocol adds no computational assumption beyond
those needed to construct the underlying assets.
More generally, the same construction applies to quantum assets
with the required public verification interface.

Theorem~3 still relies on trusted preprocessing, and we do not know whether it is necessary.
Also, our impossibility results do not rule out a TTP with quantum storage alone.
Since the preprocessed states are independent of the inputs,
one might hope that the exchange parties prepare them
and the TTP tests them using only storage and classical checks.
Whether trusted preprocessing can be removed is an interesting open question.

\subsection{Related work}
We discuss topics that are related to, but incomparable with, quantum fair exchange.

\paragraph{Impossibility of fairness.}
% Cleve showed that fair coin tossing is impossible without an honest majority~\cite{STOC:Cleve86}.
% The crux of the proof is that if we view each party's outcome as a random variable, 
% two random variables are independent to begin with, 
% and they must agree except with negligible probability at the end.
% Given any protocol with polynomially many rounds, there must be a round in which one party is closer to determining the outcome than the other by a non-negligible amount.
% This argument does not rely on the difference between classical and quantum communication, 
% so allowing quantum communication does not remove this barrier.
In fair coin tossing, two parties want to agree on a uniformly random bit, and an honest party must output a bit even if the other party aborts.
Classically, Cleve showed that every $r$-round protocol can be biased by $\Omega(1/r)$ by an efficient adversary that only aborts early~\cite{STOC:Cleve86}.
With quantum communication, Kitaev~\cite{Kitaev03} (see also~\cite{STOC:GutWat07}) showed that every two-party quantum strong coin-tossing protocol has bias at least $1/\sqrt{2}-1/2$ against unbounded adversaries regardless of the number of rounds,
and Chailloux and Kerenidis give protocols, in which an honest party may abort, whose bias is arbitrarily close to this bound~\cite{FOCS:ChaKer09}.

Fair coin tossing can be reduced to fair exchange of classical bits as follows.
Alice and Bob independently sample private uniform bits \(a,b\).
They fairly exchange these bits.
On successful exchange, each outputs \(a\oplus b\). 
On abort, the honest party outputs a fresh uniform bit.
If the exchange has simulation error \(\epsilon\), the resulting coin has bias at most \(\epsilon\).
Hence, even with quantum communication, perfectly correct fair exchange of classical bits with negligible error against unbounded adversaries is impossible without a trusted third party.
A trusted third party, even a classical one, removes this obstacle for classical data;
our impossibility shows that a classical trusted party does not suffice for quantum states.

% Classically, a trusted third party makes fair exchange straightforward, and Gordon et al.\ and Agrawal and Prabhakaran study which trusted primitives suffice for fairness~\cite{TCC:GIMOS10,C:AgrPra13}.
% Our impossibility holds even with an honest classical trusted party, so for quantum states the question becomes which quantum capabilities the trusted party needs.

\paragraph{Multiparty computation with identifiable abort.}
In secure multiparty computation, mutually distrusting parties jointly compute a function of their inputs.
Without an honest majority, fairness, which requires that either all parties receive the output or none do, cannot be achieved for general functions, since it would in particular yield fair exchange.
A meaningful guarantee in this setting is \emph{security with identifiable abort}:
whenever the computation aborts, the honest parties receive no output but agree on the identity of a corrupted party.
Ishai, Ostrovsky, and Zikas~\cite{C:IshOstZik14} formalize this notion and construct classical protocols that achieve it, and Alon et al.~\cite{C:ACCHLS21} extend it to the quantum setting.
Chung et al.~\cite{EC:CHTZ24} give a best-of-both-worlds protocol that guarantees output delivery when a majority of the parties are honest and provides publicly verifiable identifiable abort otherwise.

Our building block, the one-sided verification protocol $\PiOne$, resembles these quantum protocols with identifiable abort~\cite{C:ACCHLS21,EC:CHTZ24}:
in both, the parties' inputs are encoded with error-correcting codes, 
so the quantum states remain protected even if some of their qubits are lost.
Nevertheless, fair exchange and multiparty computation with identifiable abort are incomparable.
Multiparty computation with identifiable abort evaluates an arbitrary function of the parties' inputs, but on abort it only requires the honest parties to agree on a corrupted party, even if their inputs are lost.
Fair exchange, in contrast, does not evaluate a general function of the inputs, but it requires that an honest party's valid input be preserved when the exchange fails.

\paragraph{Exchanging quantum assets.}
% Besides quantum money~\cite{Wiesner83,AaronsonChristiano12,JC:Zhandry21}, 
Sattath~\cite{Sattath22} studies the secure exchange of quantum money,
where Alice holds a quantum token representing one asset, e.g., USD, and Bob holds a quantum token representing another asset, e.g., EUR.
This protocol guarantees that the malicious party cannot run away with both the honest party's token and its own.
However, the malicious party can cause the honest party's token to be locked
without the honest party receiving the other party's token, so the protocol does not achieve fairness in our sense.

\section{Technical Overview}
\label{sec:technical-overview}
We will now give a high-level overview of our techniques and results.

\subsection{Why a classical trusted party cannot mediate a fair exchange}
We consider a purely classical trusted party $\classicalTrust$ that maintains only classical internal state and sends and receives only classical messages.
$P_0$ and $P_1$, however, can perform quantum computation and exchange quantum messages.
Our impossibility results show that no protocol provides fair exchange even against the mildest form of misbehavior.

\paragraph{Pre-determined fail-stop adversary.}
Let $T$ bound the number of rounds in the protocol.
A \emph{pre-determined fail-stop} adversary (\cref{def:fail-stop-adversary}) corrupts one party and fixes a stopping cut $t \in \{0,1,\dots,T\}$ before execution begins.
It follows the protocol honestly on its supplied input through round $t$ and then permanently stops sending messages.
It never deviates otherwise and does not choose when to stop adaptively based on its observations.
If $t = 0$, the corrupted party sends no messages; if $t = T$, it behaves honestly throughout the protocol.
Any protocol secure against malicious adversaries is also secure against these adversaries, so proving impossibility even against fail-stop adversaries gives a stronger result.

We require the protocol to satisfy two natural properties against these adversaries.
\begin{itemize}
    \item \textbf{Completeness.}
    If both parties follow the protocol to completion on valid inputs, both accept.
    \item \textbf{Valid-state preservation.}
    The honest party either accepts and outputs a state that the other party's verifier accepts, or rejects and outputs a state that its own verifier accepts.
\end{itemize}
Both properties may fail with negligible probability.
For the first lower bound, we additionally require \emph{exact state resilience}: with probability one, rejection returns the honest party's original input, and acceptance returns the other party's original input.
This is stronger than validity alone, which may allow many different output states.
Our first result rules out perfect completeness together with exact state resilience without computational assumptions when both accepting spaces have dimension at least two (\cref{thm:fair-exchange-impossible-alternating}).
Our second rules out efficient protocols satisfying the two properties with negligible error for computationally unclonable inputs, without a restriction on the accepting dimensions (\cref{thm:fair-exchange-impossible-unclonable}).
Both proofs turn incompatible decisions in two continuations into two outputs associated with the same input.

\paragraph{From fair exchange to cloning.} The central idea is to exploit the fact that the classical state of
$\classicalTrust$ can be copied.
Consider a pre-determined fail-stop adversary that stops at some cut $t$.
Run the protocol honestly through this cut and duplicate the classical state of $\classicalTrust$.
Then run two continuations of the remaining rounds side by side (\cref{alg:impossibility-reduction-alternating}).
In one, $P_0$ and a copy of $\classicalTrust$ complete the protocol with every scheduled message from $P_1$ missing; in the other, $P_1$ and the second copy do the same with $P_0$ absent.
From the joint perspective of $P_0$ and its copy of $\classicalTrust$, this is exactly an execution in which $P_1$ stopped at cut $t$; the same holds for $P_1$.
Only the trusted party is duplicated.
Neither party's quantum registers are copied or rewound, and no quantum message is replayed.
This is the only step that uses classicality: a trusted party holding an unknown quantum register at the cut could be continued along one branch, but not along both.

Suppose $P_0$ accepts in the first continuation while $P_1$ rejects in the second.
Under exact state resilience, $P_0$ must hold $P_1$'s original input, while $P_1$ must have recovered that same input.
For a pure input $\ket{\psi_1}$, both output marginals are therefore $\ket{\psi_1}$, forcing their joint state to be $\ket{\psi_1}\otimes\ket{\psi_1}$.
The opposite disagreement similarly duplicates $P_0$'s input.
The recovery promises have become a cloning procedure, provided that the two continuations can be made to disagree on acceptance.

% The two continuations may end with different decisions, and a disagreement yields a cloning procedure.
% For simplicity, consider the case of perfect correctness \Aravind{Do you mean completeness?} and exact-state resilience.
% Suppose $P_0$ accepts and $P_1$ rejects.
% From $P_0$'s perspective, the exchange has completed, so it holds a state that $P_1$'s verifier accepts.
% From $P_1$'s perspective, the exchange has been rejected, so it has kept a state that its own verifier accepts.
% Two states valid for $P_1$'s verifier have thus been produced from $P_1$'s single valid input, and under exact-state resilience both are exact copies of that input.
% Each outcome individually satisfies the definition. \Aravind{What are the two outcomes and definitions
% you are referring to here?}
% what a classical trusted party cannot prevent is that both are realized at once.

It remains to show that some cut produces a disagreement with noticeable probability.
At cut $0$, the corrupted party sends no messages, so the honest party's output cannot depend on the other party's input and the honest party cannot accept.
At cut $T$, both parties always accept by completeness.
Hence each party's acceptance probability rises from $0$ to $1$ over the course of the protocol.
We may assume that $P_0$ and $P_1$ send in alternating rounds, while $\classicalTrust$ may send in every round.
This is without loss of generality: 
given any protocol, we can
split each simultaneous round into two and defer the use of received messages until both finish.
% Any pre-determined stopping cut then corresponds to a stop before or after the corresponding original round.
This alternating schedule forces $P_0$'s and $P_1$'s acceptance probabilities to rise at different times.
A party has the same view whether its counterpart stops just before or just after a round in which the counterpart is not scheduled to send.
Thus, $P_0$'s acceptance probability can change only in rounds in which $P_1$ sends, and $P_1$'s only in rounds in which $P_0$ sends.
The two probabilities therefore cannot rise simultaneously, 
and at some cut they differ by an amount inverse polynomial in the round bound $T$.
At that cut, the two continuations disagree with at least this probability.

\paragraph{Reduction to the BB84 guessing game.}
The first result (\cref{thm:fair-exchange-impossible-alternating}) uses exact copies to derive an information-theoretic contradiction.
We show that if the verification circuits have accepting subspaces of dimension at least two, then no protocol can satisfy both perfect correctness and exact-state resilience.

A \emph{BB84 state} is one of $\set{\ket{0},\ket{1},\ket{+},\ket{-}}$,
where $\ket{+} := \frac{1}{\sqrt{2}}(\ket{0} + \ket{1}),\ket{-} := \frac{1}{\sqrt{2}}(\ket{0} - \ket{1})$.
The first two states are in the computational basis, and the last two are in the Hadamard basis.
Given one state sampled uniformly from these four, one can guess its basis correctly with probability exactly $1/2$;
in other words, a single uniformly random BB84 state carries no information about its basis.
However, two copies of the same state reveal the basis with constant advantage (\cref{sec:bb84-basis-guessing}).
Because both accepting subspaces have dimension at least two, an unknown BB84 qubit can be hidden inside each valid input.
The reduction receives one copy of a random BB84 state and is asked to guess its basis.
It runs the forking experiment at a cut where the decisions disagree with noticeable probability and, on a disagreement, decodes the two outputs and applies the two-copy basis guesser (mentioned above).
The resulting advantage is inverse polynomial in $T$, contradicting to the probability $1/2$
if one is only given a single copy of the state.
Exact-state resilience ensures that the two outputs are identical copies, while the dimension assumption allows a qubit to be hidden inside a valid input.

In the information-theoretic setting, the dimension assumption is necessary.
A one-dimensional accepting subspace contains a unique valid state determined by the public verifier, so both parties who are unbounded can always output that state without communicating, trivially satisfying perfect correctness and exact-state resilience.

\paragraph{Reduction to unclonable states.}
The second result (\cref{thm:fair-exchange-impossible-unclonable}) establishes a similar impossibility in the computational setting.
The completeness and valid-state preservation properties are now allowed to fail with negligible probability, and the accepting subspaces may have any dimension including equal to 1.

Each party now holds an unclonable input state in the sense of quantum money, whose public label specifies its verifier (\cref{def:unclonable-states}).
Unclonability requires that no efficient adversary given one such state can produce two registers that both pass verification under its label.
On a disagreement, both outputs of the forking experiment pass verification under the rejecting party's label, which is exactly what unclonability forbids.
Unlike in the BB84 reduction, the outputs need not be exact copies; it suffices that both pass verification.
% The endpoint at cut $0$ also follows from unclonability: the public label reveals information about the absent input, but accepting without the counterpart's participation is itself a cloning attack, since the counterpart's state was never touched and still verifies alongside the honest party's output.
The reduction places the single unclonable state in a random party's input slot, samples the cut at random, and returns both outputs whenever the continuations disagree.
Choosing the cut at random avoids the potentially inefficient task of finding a round that maximizes the disagreement probability.

Notably, this result assumes the existence of unclonable states.
Such states can be obtained from the hidden-subspace quantum money construction of Aaronson and Christiano~\cite{AaronsonChristiano12}, instantiated and proved secure by Zhandry~\cite{JC:Zhandry21} using quantum-secure indistinguishability obfuscation and quantum-secure injective one-way functions.

% Its verifier projects onto the valid banknote state, so it also satisfies the projective-verification requirement used here.

% Both results use the classicality of $\classicalTrust$ at exactly one point, the copy of its state at the cut, and both apply in particular when the trusted party is unused, so exchange without any intermediary is ruled out as well.
% A trusted party that holds even a single unknown quantum register denies the reduction this copy.
% The construction of \cref{sec:overview-construction} starts from exactly this capability.

% Let $t^*$ be any round such that $\left| \Pr[d^A_{t^*} = \acc] - \Pr[d^B_{t^*} = \acc] \right| \geq \frac{1}{2T}$.
% Suppose $t^*$ is even, [TODO: come up with a concrete example to illustrate the idea
% where we can construct a reduction that uses the protocol to clone the state with advantage over 1/2T.]

\subsection{Building a fair exchange protocol with a weak quantum TTP} 
For our construction, we assume the existence of an entity who is nothing more than a \emph{classical trusted third party with quantum storage and communication}, denoted $\trustQStorage$.
In more detail, $\trustQStorage$ can receive quantum registers from either party, store them, and send them to either party in an order of its choosing.
It cannot apply any quantum gate or perform any measurement, so which registers it sends, and to whom, depends only on classical information.
Recall that the impossibility results used the classicality of $\classicalTrust$ at exactly one point, namely copying its state at the cut, and this step fails once the trusted party holds an unknown quantum register.
Hence, $\trustQStorage$ is arguably the weakest natural quantum trusted party to which the impossibility results do not apply.

Since $\trustQStorage$ cannot prepare quantum states itself, we assume that before the protocol starts, a trusted source supplies it with an \emph{inventory} of quantum states. 
The inventory contains encoded EPR pairs for receiving the inputs, encoded workspace qubits and magic states for the verification circuits, and unencoded single-qubit \emph{traps} in the states $\ket{0}$ and $\ket{+}$.
Every state in it is encrypted under a quantum one-time pad, that is, a uniformly random Pauli, whose key only $\trustQStorage$ knows.
The inventory can be prepared in the pre-processing stage of the protocol, 
before knowing the parties' inputs.
% We will briefly explain how to reduce this assumption in~\cref{sec:reduce_trusted_preprocess}.

% Before the protocol starts, a trusted source supplies $\trustQStorage$ with an \emph{inventory} of quantum states that depends only on the two public verification circuits.
% The inventory contains encoded EPR pairs, encoded workspace qubits and magic states for the verification circuits, and single-qubit traps.
% Every state in it is encrypted under a quantum one-time pad, that is, a uniformly random Pauli, whose key only $\trustQStorage$ knows.
% Given this inventory, our protocol (\cref{alg:fair-exchange-rewrite}) is perfectly correct and realizes the ideal functionality $\Ffair$ against one malicious party without computational assumptions (\cref{thm:sim-security}).
% In particular, it achieves completeness and valid-state preservation, even against malicious adversaries.
% The forking argument fails here because $\trustQStorage$ holds the inputs in quantum memory, which cannot be duplicated at the cut.

\paragraph{One-sided verification.}
Recall that in fair exchange, each party holds a quantum state and a public verification circuit.
An honest party should receive the other party's state after verification upon acceptance, or recover its own state after verification upon rejection.
We first isolate the computation that must preserve both possibilities: one sided verification $\PiOne$ (\cref{alg:pi-circuit}).
In $\PiOne$, the \emph{sender} supplies the state, and the other party
takes the \emph{verifier} role, with the verification circuit public
to both.
The goal is to apply the verifier's circuit to the sender's state, so that at the end $\trustQStorage$ holds the post-verification state in its quantum registers together with the decision bit. In doing this, we have to overcome the following challenges.

% Before verification begins, the sender teleports its input through halves of encoded EPR pairs supplied by $\trustQStorage$ (\cref{algorithm:input-commitment}).
% Afterwards, $\trustQStorage$ holds the input encoded under an error-correcting code and encrypted under a key that only it knows.

\smallskip\noindent\emph{Challenge 1.} The main challenge is that $\trustQStorage$ cannot apply any quantum operation,
so it must delegate every gate of the verification circuit to the sender and the verifier, one of whom may cheat.
If the malicious party held the entire state at once, it could simply discard it, and the state would be permanently lost. Our first step is therefore to limit what can be lost in a single delegated action.
The sender's input is encoded under a quantum error-correcting code. The sender teleports its input through encoded EPR halves supplied by $\trustQStorage$, leaving an encoded and encrypted input in trusted storage (\cref{algorithm:input-commitment}).
To apply a gate, $\trustQStorage$ then releases only one physical qubit of each code block at a time,
so even if the malicious party discards that qubit, the code can still recover the original state.
This works because the Pauli gates, $H$, and $\CNOT$ are transversal for the concatenated Steane code:
applying the gate to each physical qubit of a code block implements the same logical gate on the encoded state~\cite{FOCS:Shor96}; see also~\cite[Sec.~10.6.2]{nielsen-chuang}.

\smallskip\noindent\emph{Challenge 2.} Note that the malicious party may apply a gate incorrectly, so that the final state is not the post-verification state.
To detect incorrect gate applications, $\trustQStorage$ releases not only the physical qubit of each code block but also some fresh traps from its inventory, each under its own one-time pad and randomly permuted together with the data qubits (\cref{alg:eval-clifford}).
The party applying the gate, called the \emph{evaluator}, cannot tell data qubits from traps, so any tampering with the data disturbs a trap with constant probability.

However, $\trustQStorage$ cannot measure the returned traps itself.
It retains the data and sends only the traps to the party that did not
apply the gate, called the \emph{checker}, which measures them and reports
the outcomes.
To test these reports, $\trustQStorage$ secretly mixes the returned traps
with fresh traps whose expected outcomes it knows and which never passed
through the evaluator.
A failed fresh trap therefore identifies the checker as dishonest.
If a returned trap fails while the fresh traps pass, the fault could lie
with either party, so $\trustQStorage$ records a \emph{strike}\footnote{Similar to a strike against a batter in baseball.} against the evaluator.
It identifies the evaluator only after $\secparam$ strikes.
That is because a dishonest checker trying to frame an honest evaluator must repeatedly
avoid tampering the hidden fresh traps, making a false identification happen only with negligible probability.
Once a party is identified, $\trustQStorage$ excludes it and assigns all remaining roles to the counter-party (\cref{def:identification}), so verification always runs to completion.

The traps must remain effective throughout the computation, even though
the same data registers are released repeatedly.
A malicious party can retain quantum memory from one interaction to the
next.
The protocol protects later interactions by placing the returning data
under a fresh Pauli mask unknown to that party.
A refresh applies an additional random Pauli and updates the encryption
key so that decryption recovers the same underlying state.
Since $\trustQStorage$ cannot apply this extra Pauli itself, it samples
independent uniform Paulis and sends their descriptions privately to the
evaluator with each gate request.
The evaluator applies the requested gate to every data and trap register,
then applies the supplied Paulis and returns the packet.

The evaluator may be malicious and may omit these operations.
Even if it follows the instructions, it knows the extra Paulis it applied.
Its own refresh therefore supplies no randomness hidden from itself.
Therefore, the protocol must also obtain a refresh performed by the other party.

\smallskip\noindent\emph{An honest refresh from untrusted parties.}
For each unitary instruction, the input owner and the other exchange
party therefore make two complete passes over the physical coordinates
(\cref{alg:pi-circuit}).
In the first pass, the other exchange party applies the requested gate
and fresh Pauli pads, one coordinate at a time, while the input owner
measures the traps.
After every coordinate has been processed, the input owner makes a second
pass that applies only fresh Pauli pads, while the other party measures
the traps.
This uses the same gate protocol with the requested gate set to the
identity, so the second pass adds no logical gate.
Both passes include the trap tests described above.
At most one party is malicious.
While both parties remain active, this ordering places an honest refresh
between successive adversarial accesses to each surviving data qubit
during evaluation.
The honest party's fresh Pauli instructions remain hidden from the
malicious party.

% However, $\trustQStorage$ cannot measure the returned traps itself. Instead, the counter-party, called the \emph{checker}, measures them and reports the outcomes.
% % Since $\trustQStorage$ cannot measure the returned traps itself, the counter-party, called the \emph{checker}, measures them and reports the outcomes.
% Because the checker may also be malicious, each time $\trustQStorage$ delegates trap measurements, it also mixes in some fresh traps in a random order. A pictorial sketch is given in~\cref{fig:qfe-delegated-gate-flow}.
% Consequently, if the checker misreports the outcome of a fresh trap, the checker is certainly malicious.
% If instead it misreports only the outcomes of old traps, either party may be malicious.
% Since each incorrect gate application disturbs a trap with constant probability, $\trustQStorage$ identifies the evaluator only after $\secparam$ failed traps, so a cheating checker is unlikely to cause an honest evaluator to be identified.

Throughout both passes, $\trustQStorage$ tracks the encryption using
only classical computation.
For a released data register with current pad $Q$, prescribed Clifford
gate $U$, and fresh Pauli $R$, it records
\[
    Q' = R U Q U^\dagger.
\]
Since Clifford gates map Paulis to Paulis under conjugation, $Q'$ is
again a Pauli key.
In the second pass, $U=I$, so the update is simply $Q'=RQ$.
\Cref{fig:qfe-delegated-gate-flow} shows one coordinate of either pass.

Measurements are delegated similarly (\cref{alg:meas}).
Pauli gates, $H$, and $\CNOT$ alone are not universal,
but adding the phase gate $P$ and the $T$ gate yields the universal gate set~\cite{FOCS:BMPRV99}.
The compiler of \cref{sec:verification-compilation} translates a verification circuit over this gate set into instructions from \(\set{I,X,Z,H,\CNOT}\) and computational-basis measurements, with prescribed workspace and magic states from the inventory.
The protocol evaluates this compiled circuit using the interfaces above.

\begin{figure}[ht]
\centering
\begin{tikzpicture}[
    x=1cm,y=1cm,
    font=\small,
    actor/.style={font=\small\bfseries,align=center},
    quantum/.style={-{Stealth[length=1.8mm]},line width=.7pt},
    classical/.style={-{Stealth[length=1.8mm]},line width=.6pt,
        dash pattern=on 3pt off 2pt},
    wire/.style={-{Stealth[length=1.35mm]},line width=.55pt},
    gate/.style={draw=black!65,fill=white,line width=.5pt,
        minimum width=.58cm,minimum height=.48cm,inner sep=2pt},
    packet/.style={draw=black!40,rounded corners=2pt,line width=.45pt},
    label/.style={fill=white,inner sep=1.5pt,align=center},
    pics/register/.style n args={2}{code={
        \draw[draw=black!50,fill=white,line width=.4pt]
            (-.20,-.13) rectangle (.30,.23);
        \draw[draw=black!65,fill=#2,line width=.5pt]
            (-.25,-.18) rectangle (.25,.18);
        \node[inner sep=0pt,font=\small] at (0,0) {$#1$};
    }},
    pics/data packet/.style={code={
        \draw[packet] (-.98,-.29) rectangle (.98,.33);
        \pic at (-.62,0) {register={T}{white}};
        \pic at (0,0) {register={D}{black!12}};
        \pic at (.62,0) {register={T}{white}};
    }},
    pics/returned packet/.style={code={
        \draw[packet,fill=black!2] (-.98,-.29) rectangle (.98,.33);
        \pic at (-.62,0) {register={T'}{black!5}};
        \pic at (0,0) {register={D'}{black!18}};
        \pic at (.62,0) {register={T'}{black!5}};
    }},
    pics/trap pair/.style args={#1}{code={
        \draw[packet] (-.67,-.29) rectangle (.67,.33);
        \pic at (-.31,0) {register={T'}{black!5}};
        \pic at (.31,0) {register={F}{black!3}};
        \node[font=\footnotesize,inner sep=0pt] at (0,.51) {$#1$};
    }}
]
% The three columns show the duties within one delegated pass.
\node[actor] at (0,0) {Evaluator};
\node[actor] at (5.1,0) {$\trustQStorage$};
\node[actor] at (10.2,0) {Checker};
\foreach \x in {0,5.1,10.2}
    \draw[black!20,line width=.45pt] (\x,-.30) -- (\x,-6.53);

% Classical refresh instructions and a secretly ordered quantum packet.
\draw[classical] (5.1,-.55) --
    node[label,above=1pt] {$R$ \textup{(private)}} (0,-.55);
\pic at (2.55,-1.04) {data packet};
\draw[quantum] (5.1,-1.47) -- (0,-1.47);

% The requested operation precedes the independent fresh Pauli masks.
\node[qfe step] at (-1.10,-1.98) {1};
\node[gate] (evalU) at (-.44,-1.98) {$U$};
\node[gate] (evalR) at (.44,-1.98) {$R$};
\draw[wire] (evalU.east) -- (evalR.west);

\pic at (2.55,-2.23) {returned packet};
\draw[quantum] (0,-2.65) -- (5.1,-2.65);

% The data stays in storage. Each checker pair has its own hidden order.
\pic at (5.1,-3.11) {register={D'}{black!18}};
\node[font=\footnotesize,inner sep=0pt,anchor=east,align=right]
    at (4.70,-3.11) {Retain data\\Update key};
\pic at (6.78,-3.10) {trap pair={Z}};
\pic at (8.40,-3.10) {trap pair={X}};
\draw[quantum] (5.1,-3.58) -- (10.2,-3.58);

% Undo the requested gate before the two prescribed trap measurements.
\node[qfe step] at (9.02,-4.06) {2};
\node[gate,minimum width=.66cm] (checkU) at (9.75,-4.06) {$U^\dagger$};
\node[gate,minimum width=.58cm] (meter) at (10.65,-4.06) {};
\draw[wire] (checkU.east) -- (meter.west);
\draw[line width=.55pt]
    ([xshift=-4.5pt,yshift=-3pt]meter.center)
    arc[start angle=180,end angle=0,radius=4.5pt];
\draw[-{Stealth[length=1.05mm]},line width=.55pt]
    ([yshift=-3pt]meter.center) -- ([xshift=4pt,yshift=4pt]meter.center);

\draw[classical] (10.2,-4.70) --
    node[label,above=1pt] {outcomes} (5.1,-4.70);
\node[qfe step] at (2.13,-5.08) {3};
\node[label,font=\footnotesize] at (5.1,-5.08)
    {Compare reports with expected bits};
\node[draw=black!35,rounded corners=2pt,fill=black!3,
    line width=.45pt,inner sep=5pt,font=\footnotesize,align=left]
    at (5.1,-5.91) {%
        If $F$ fails: exclude checker\\
        Else if $T'$ fails: evaluator strike\\
        Else: continue};

% The schedule refers to full passes over all physical coordinates.
\draw[black!20,line width=.45pt] (-1.10,-6.75) -- (11.30,-6.75);
\node[anchor=north,inner sep=0pt,font=\small] at (5.1,-6.94) {%
    \renewcommand{\arraystretch}{1.18}%
    \setlength{\tabcolsep}{12pt}%
    \begin{tabular}{@{}lccc@{}}
        \textbf{Complete pass} & \textbf{Evaluator} & \textbf{Checker} & \textbf{Operations} \\
        Gate & Other party & Input owner & $U = $ target gate, then fresh pads $R$ \\
        Refresh & Input owner & Other party & $U = I$, so fresh pads $R$ only 
    \end{tabular}%
};
\end{tikzpicture}
\caption{One coordinate of a delegated pass.
$D$ contains one qubit per active code block, $T$ denotes an evaluator
trap, and $F$ a fresh checker trap.
$T', D', T'$ denote the returned registers, without asserting correct processing.
\qfestep{1} The Clifford gate $U$ acts on each register, followed by independent fresh
Pauli pads $R$.
The displayed register roles are hidden from the evaluator and checker
by padding and secret permutations.
\qfestep{2} The checker applies $U^\dagger$ to undo the $U$ gate on the traps. 
Then, it measures the two pairs in $Z$ and $X$,
and reports the raw outcomes.
\qfestep{3} $\trustQStorage$ computes the expected bits from its private pads and
register order, then applies the listed checks.
The evaluator is excluded when its cumulative strike counter reaches
threshold $\secparam$.
Solid arrows carry registers and dashed arrows classical messages.
For each gate, the figure is applied twice,
where the evaluator and checker swap roles.
In the first pass, gate pass, the input owner is the checker and the other party is the evaluator;
in the second pass, refresh pass, the input owner is the evaluator and the other party is the checker.
The gate pass completes before the refresh pass, with fresh pads for every packet.}
\label{fig:qfe-delegated-gate-flow}
\end{figure}

\paragraph{Completing the exchange.}
The full protocol (\cref{alg:fair-exchange-rewrite}) first places both inputs in trusted storage and then runs $\PiOne$ twice, first on $P_0$'s input with $P_1$ as verifier and then with the roles reversed.
A party identified in the first run stays excluded in the second.
$\trustQStorage$ withholds the complete encoded outputs and their keys until both runs finish.
If neither party has been identified and both inputs are accepted, it swaps the two outputs.
Otherwise, it returns each output to its owner, except that an identified party receives nothing.
Each recipient receives the corresponding key and decrypts and decodes locally.
The intermediate computation therefore preserves the choice required by $\Ffair$: exchange the verified states or return them.

\paragraph{Why the construction is secure.}
Consider a cheating party.
It learns nothing about the honest party's state before the release, since every qubit it handles is encrypted under a key that only $\trustQStorage$ knows.
It cannot destroy the honest party's state, since it holds at most one qubit per block at a time and is identified with high probability 
before its undetected errors exceed what the code can correct.
It cannot cause the honest party to be identified as cheating, since each false report is at least as likely to expose the cheating party itself.
Hence, except with negligible probability, both verifications produce the ideal decisions, and the release matches $\Ffair$.

Formalizing this intuition as a simulator (\cref{sec:sim-proof}) requires some care. 
Not only do we have to ensure that the honest party's output is correct, but also that the cheater sees an indistinguishable view. 
This is complicated by the ordering of the protocol; both inputs must be individually checked in sequence before the outputs are determined. As a result, the simulator must perform both one-sided protocols \emph{without} either input.
It cannot simply treat the two sessions as disposable, either.
For example, if the cheater deliberately inflicts a recognizable damage pattern to the encoded inputs during verification, then the simulator must match the pattern during output or risk being detected. 
Our solution is to ``record'' the attack pattern for later by playing the verification phase using half of an EPR pair. 
The substitution is indistinguishable since the cheater only ever sees encrypted qubits during the one-sided verification. After the output is decided, it can then be teleported into the EPR half that recorded the damage pattern, 
placing the output underneath the accumulated attacks. 
This gives a workable approach for verification circuits consisting only of unitaries, but our compiled circuits also make measurements and reveal the results to control future gates. We show that the honest implementation of the magic state-aided $T$ gadget produces measurement results which are independent of the input state, thus revealing nothing about it, and ensure that the measurement results are correctly reported via a Pauli twirling argument. See the technical sections for more details.

\section{Preliminaries}
\label{sec:preliminaries}

We fix notation and recall the probability bounds and quantum-information facts
used below. We then specify the error-correcting code and circuit-compilation
interfaces required by the construction.

\subsection{States, registers, and channels}

Quantum registers are finite-dimensional. We represent their states by density
operators; subnormalized states represent branches of an experiment, with trace
equal to the branch probability. A quantum channel is a completely positive,
trace-preserving (CPTP) map.
We write $\dyad\phi:=\ket\phi\bra\phi$ and use $I$ for the identity operator
on the indicated register.
An isometry $V$ acts on density operators by $\rho\mapsto V\rho V^\dagger$.
Operations on specified registers act as the identity on all other registers,
including any reference register entangled with the input.

For any protocol $\Pi$ and interactive adversary $\cA$, we write
$\langle\Pi,\cA\rangle(\cdot)$ for the joint state of all registers designated
as outputs by the protocol parties and the adversary after executing $\Pi$
against $\cA$ on the indicated inputs.

For $\pi\in\Sym_k$, we also write $\pi$ for the channel that permutes $k$
equal-dimensional tensor factors. Thus $\pi(A)$ denotes the image of an
operator $A$ under this channel, and $\pi^{-1}$ denotes the inverse channel.
We use the same notation for the corresponding permutation of a $k$-tuple of
classical values.

\begin{definition}[Trace distance]
\label{def:trace-distance}
The trace distance between possibly subnormalized states $\rho$ and $\sigma$ is
\[
    \frac12\|\rho-\sigma\|_1,
    \qquad \|A\|_1:=\Tr\sqrt{A^\dagger A}.
\]
\end{definition}

\paragraph{No-cloning.}
We use the following standard form of the no-cloning theorem
\cite{WoottersZurek82,nielsen-chuang}.
\begin{theorem}[No-cloning]
\label{thm:no-cloning}
Let $S$ be a Hilbert space with $\dim S\geq2$.
There is no CPTP map $\cF$ from states on $S$ to states on $S\otimes S$ such that
\[
    \cF(\dyad\phi)=\dyad\phi\otimes\dyad\phi
\]
for every unit vector $\ket\phi\in S$.
\end{theorem}
If $\dim S=1$, there is a unique density operator $\dyad\phi$ on $S$, and
the preparation channel $\cF(\rho):=\Tr(\rho)\dyad\phi^{\otimes2}$ clones it.
This existence statement does not imply that $\ket\phi$ can be prepared
efficiently from a description of a verifier for $S$.
A zero-dimensional space contains no normalized states.

\subsection{Probability bounds}

\begin{lemma}[Intersection bound]
\label{lem:interaction-bound}
For events $E_1,\ldots,E_n$ with $n\geq1$,
\[
    \Pr\left[\bigcap_{i=1}^n E_i\right]
    \geq \sum_{i=1}^n\Pr[E_i]-(n-1).
\]
\end{lemma}
\begin{proof}
Apply the union bound to the complements:
$\Pr[\bigcap_iE_i]=1-\Pr[\bigcup_iE_i^c]
\geq1-\sum_i(1-\Pr[E_i])$.
\end{proof}

We use the standard lower-tail Chernoff bound; see, for example,
\cite[Chapter~4]{MotwaniRaghavan95}.
\begin{lemma}[Chernoff bound]
\label{lem:chernoff}
Let $X_1,\ldots,X_n$ be mutually independent Bernoulli random variables,
not necessarily identically distributed. Set $X:=\sum_{i=1}^n X_i$ and
$\mu:=\E[X]$. For every $0<\delta<1$,
\[
    \Pr[X\leq(1-\delta)\mu]\leq e^{-\mu\delta^2/2}.
\]
\end{lemma}

\subsection{Gates and Pauli operators}

We define the Pauli $X$ gate, Pauli $Z$ gate, Hadamard gate $H$,
phase gate $P$, $\pi/8$ gate $T$ and $\CNOT$ gate as \[
X  = \begin{bmatrix}0&1\\1&0\end{bmatrix},~
Z = \begin{bmatrix}1&0\\0&-1\end{bmatrix},~
H = \frac{1}{\sqrt 2}\begin{bmatrix}1&1\\1&-1\end{bmatrix},~
P = \begin{bmatrix}1&0\\0&i\end{bmatrix},
\]
\[
T = \begin{bmatrix}1&0\\0&e^{i\frac{\pi}{4}}\end{bmatrix},~\text{and}~
\CNOT = \begin{bmatrix}1&0&0&0\\0&1&0&0\\0&0&0&1\\0&0&1&0\end{bmatrix}.
\]

The $\CNOT$ matrix uses the computational basis $\ket{00},\ket{01},
\ket{10},\ket{11}$, with the first qubit as control.
The gates $X,Z,H,P$, and $\CNOT$ generate the Clifford group up to global
phase; adding $T$ gives a universal gate set.

Throughout, Pauli operators and keys are taken modulo global phase.
We write $\PauliGroupOf{m}$ for the projective $m$-qubit Pauli group, whose
canonical representatives are
\[
    Q=X^xZ^z:=\bigotimes_{j=1}^m X^{x_j}Z^{z_j},
    \qquad x,z\in\{0,1\}^m.
\]
When expanding an operator in the Pauli basis, we use these fixed matrix
representatives and absorb global phases into the coefficients.
The Hamming weight $\Ham(Q)$ is the number of nonidentity tensor factors of $Q$.
We write $\OTP_Q(\rho):=Q\rho Q^\dagger$ for the corresponding Pauli channel.
For a uniform Pauli key, this channel is a quantum one-time pad:
\[
    \E_{Q\sample\PauliGroupOf{m}}[\OTP_Q^M(\rho_{MZ})]
    =\frac{I_M}{2^m}\otimes\rho_Z.
\]

\begin{definition}[Pauli restriction]
\label{def:pauli-restriction}
For a Pauli $Q=\bigotimes_{j\in J}Q_j$ on disjoint registers indexed by $J$
and a subset $\mathcal S\subseteq J$, write
\[
    Q|_{\mathcal S}:=\bigotimes_{j\in\mathcal S}Q_j.
\]
\end{definition}

\begin{lemma}[Pauli conjugation preserves weight]
\label{lem:conjugate-preserves-weight}
For any $n$-qubit Paulis $P$ and $Q$, $Q^\dagger P Q=\pm P$.
In particular, conjugation preserves the weight of each Pauli and leaves
$\Span\{P\in\PauliGroupOf{n}:\Ham(P)\leq w\}$ invariant for every
$0\leq w\leq n$.
\end{lemma}
\begin{proof}
Any two Paulis commute or anticommute, so $PQ=\pm QP$ and hence
$Q^\dagger P Q=\pm P$. By linearity, conjugation changes only the signs
of coefficients in any Pauli expansion, preserving its Pauli support.
\end{proof}

\subsection{Teleportation}

For $m$-qubit registers, let $\ket\Phi:=2^{-m/2}\sum_{x\in\{0,1\}^m}\ket x\ket x$ and $\ket{\Phi_P}:=(P\otimes I)\ket\Phi$ for Paulis $P$ taken modulo phase.
A \emph{Bell measurement} of two $m$-qubit registers is the measurement in the basis $\{\ket{\Phi_P}\}_P$, with outcome $P$; it acts qubit by qubit.
We use three standard facts.
First, let $(M,S)$ be in state $\ket\Phi$, and let $\xi_{\hat DZ}$ be an arbitrary state of a register $\hat D$ with the same dimensions as $S$, possibly entangled with another register $Z$.
Then Bell-measuring $(\hat D,M)$ gives
\begin{equation}
    \frac1{4^m}\sum_P\dyad P\otimes\OTP_P^{S}(\xi_{SZ}),
    \label{eq:sim-teleport}
\end{equation}
where $\xi_{SZ}$ denotes $\xi_{\hat DZ}$ with $\hat D$ relabelled as $S$.
In particular, the outcome is uniform and independent of $\xi$, and it acts as a uniform Pauli pad on $S$.
Second, an operation applied to $S$ before the Bell measurement acts on the teleported state (\cref{lem:delayed-teleportation}).
Third, rotating both inputs of a Bell measurement by a conjugate pair of Cliffords only relabels its outcome (\cref{lem:sim-bell-covariance}).

\begin{lemma}[Delayed teleportation]
\label{lem:delayed-teleportation}
Let $(M,S)$ and $\xi_{\hat DZ}$ be as in \cref{eq:sim-teleport}, where $Z$ may include any registers other than $\hat D$, $M$, and $S$.
Let $\mathcal A$ be an operation on $SZ$, possibly with classical outcomes.
Applying $\mathcal A$ and then Bell-measuring $(\hat D,M)$ gives
\[
    \frac1{4^m}\sum_P\dyad P\otimes\mathcal A\bigl(\OTP_P^{S}(\xi_{SZ})\bigr).
\]
That is, the result is the same as first teleporting $\xi$ into $S$ under a uniform Pauli pad $P$ and then applying $\mathcal A$ to the padded state.
In particular, discarding $P$ gives $\mathcal A\bigl(\frac{I_S}{2^m}\otimes\xi_Z\bigr)$: without the outcome, $S$ is maximally mixed and independent of $Z$, like a ciphertext under a uniform key.
\end{lemma}
\begin{proof}
$\mathcal A$ and the Bell measurement act on disjoint registers, so they commute.
Performing the Bell measurement first gives \cref{eq:sim-teleport}, and $\mathcal A$ is then applied to that state.
The last statement follows from $\frac1{4^m}\sum_P\OTP_P^S(\xi_{SZ})=\frac{I_S}{2^m}\otimes\xi_Z$.
\end{proof}

\Cref{lem:delayed-teleportation} is the principle behind gate teleportation~\cite{GottesmanChuang99}.
Operations applied to $S$ before the data is present are recorded in the joint state of $M$, $S$, and $Z$, and the Bell measurement later applies them to the data under the pad $P$.
The operation $\mathcal A$ may be an entire interaction, including adaptive measurements, as long as it acts on neither $\hat D$ nor $M$.

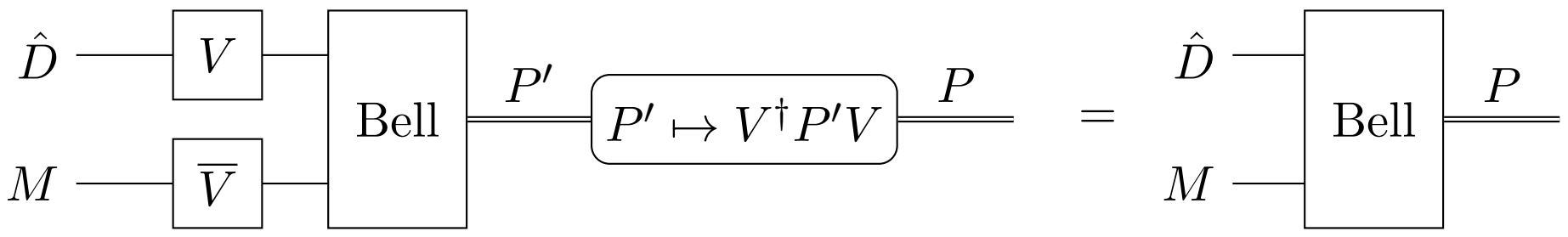
\begin{figure}[ht]
    \centering
    \begin{tikzpicture}[
        gate/.style={draw,fill=white,minimum size=1.8em,inner sep=2pt},
        bell/.style={draw,fill=white,minimum width=2.8em,minimum height=4.4em},
        relabel/.style={draw,fill=white,rounded corners,minimum height=1.8em,inner sep=3pt},
    ]
        % Procedure 1: rotate, measure, relabel.
        \draw (0,1) -- (2.5,1);
        \draw (0,0) -- (2.5,0);
        \node[left] at (0,1) {$\hat D$};
        \node[left] at (0,0) {$M$};
        \node[gate] at (1.1,1) {$V$};
        \node[gate] at (1.1,0) {$\overline V$};
        \node[bell] (b1) at (2.5,0.5) {Bell};
        \node[relabel] (r) at (5.2,0.5) {$P'\mapsto V^\dagger P'V$};
        \draw[double] (b1.east) -- node[above] {$P'$} (r.west);
        \draw[double] (r.east) -- node[above] {$P$} ++(0.9,0);
        \node at (7.95,0.5) {$=$};
        % Procedure 2: measure.
        \draw (9.0,1) -- (10.1,1);
        \draw (9.0,0) -- (10.1,0);
        \node[left] at (9.0,1) {$\hat D$};
        \node[left] at (9.0,0) {$M$};
        \node[bell] (b2) at (10.1,0.5) {Bell};
        \draw[double] (b2.east) -- node[above] {$P$} ++(0.9,0);
    \end{tikzpicture}
    \caption{Bell covariance (\cref{lem:sim-bell-covariance}).
    Left: apply the conjugate pair $V\otimes\overline V$, Bell-measure with outcome $P'$, and output $P:=V^\dagger P'V$.
    Right: Bell-measure directly and output the outcome $P$.
    Single lines are quantum registers and double lines are classical outcomes; both measured registers are discarded.}
    \label{fig:sim-bell-covariance}
\end{figure}

\begin{lemma}[Bell covariance]
\label{lem:sim-bell-covariance}
Let $V$ be an $m$-qubit Clifford and let $\overline V$ be its entrywise complex conjugate in the computational basis.
The following two procedures, shown in \cref{fig:sim-bell-covariance}, give the same outcome distribution and the same effect on all other registers.
\begin{enumerate}
    \item Apply $V$ to $\hat D$ and $\overline V$ to $M$, Bell-measure $(\hat D,M)$ with outcome $P'$, and output $P:=V^\dagger P'V$.
    \item Bell-measure $(\hat D,M)$ and output its outcome $P$.
\end{enumerate}
In both procedures, $\hat D$ and $M$ are discarded after the measurement.
\end{lemma}
\begin{proof}
By the transpose identity $(V\otimes I)\ket\Phi=(I\otimes V^{T})\ket\Phi$,
\[
    (V\otimes\overline V)\ket\Phi=(I\otimes\overline V V^{T})\ket\Phi=\ket\Phi,
\]
since $\overline VV^{T}=\overline{VV^\dagger}=I$.
Applying this to $V^\dagger$, whose conjugate is $V^{T}$, gives, up to a phase,
\[
    (V\otimes\overline V)^\dagger\ket{\Phi_{P'}}
    =(V^\dagger P'V\otimes I)(V^\dagger\otimes V^{T})\ket\Phi
    =\ket{\Phi_{V^\dagger P'V}}.
\]
Hence outcome $P'$ of procedure~1 corresponds to the functional $\bra{\Phi_{P'}}(V\otimes\overline V)=\bra{\Phi_{V^\dagger P'V}}$ on $(\hat D,M)$.
This is exactly outcome $P=V^\dagger P'V$ of procedure~2.
Because $V$ is Clifford, $V^\dagger P'V$ is again a Pauli, and $P'\mapsto V^\dagger P'V$ is a bijection of the Pauli group modulo phase.
\end{proof}

\subsection{Magic states}

The auxiliary \emph{magic states} used by the compiled circuits are
\[
    \ket{P} := P\ket{+} = \frac{\ket{0}+i\ket{1}}{\sqrt{2}},
    \qquad
    \ket{T} := T\ket{+} = \frac{\ket{0}+\omega\ket{1}}{\sqrt{2}},
    \qquad
    \omega := e^{i\pi/4}.
\]

\subsection{Pauli twirling}

\begin{lemma}[Pauli coefficients of a unitary]
    \label{lem:pauli-coefficients-unitary}
    Let $M$ be an $m$-qubit register and let $E$ be any quantum register.  If
    a unitary $U$ on $ME$ is written as
    \begin{equation*}
        U=\sum_{P\in\PauliGroupOf{m}}P\otimes A_P,
    \end{equation*}
    then
    \begin{equation*}
        \sum_{P\in\PauliGroupOf{m}}A_P^\dagger A_P=I_E.
    \end{equation*}
\end{lemma}
\begin{proof}
    Taking the normalized partial trace over $M$ of
    $U^\dagger U=I_M\otimes I_E$ and using orthogonality of the Pauli
    operators gives
    \begin{align*}
        I_E
        &=\frac{1}{2^m}\Tr_M(U^\dagger U)\\
        &=\sum_{P,Q}
        \frac{\Tr(P^\dagger Q)}{2^m}A_P^\dagger A_Q
        =\sum_P A_P^\dagger A_P.
    \end{align*}
\end{proof}

\begin{definition}[Pauli replacement]
    \label{def:pauli-replacement}
    Let $M$ be an $m$-qubit register, let $E$ be any quantum register, and
    let
    \[
        U=\sum_{P\in\PauliGroupOf{m}}P\otimes A_P
    \]
    be a unitary on $ME$.
    Its \emph{Pauli-replacement channel} is
    \[
        \mathcal W_U(\rho)
        :=\sum_{P\in\PauliGroupOf{m}}
        (P\otimes A_P)\rho(P\otimes A_P)^\dagger.
    \]
    \emph{Replacement label} $P$ denotes the branch with Kraus operator $P\otimes A_P$.
\end{definition}

\begin{lemma}[Physical realization of a Pauli replacement]
    \label{lem:physical-pauli-replacement}
    For every unitary $U$ as in \cref{def:pauli-replacement}, $\mathcal W_U$ is physically realizable, and hence is CPTP.
\end{lemma}
\begin{proof}
    Prepare an EPR pair $M'M''$ of the same dimension as $M$, apply $U$ to
    $M'E$, and Bell-measure $M'M''$ in the Pauli-labelled Bell basis.  On
    outcome $P$, the induced operation on $E$ is $A_P$, up to a global phase.
    Apply $P$ to $M$ and discard the outcome.  Thus the outcome-$P$ branch
    has Kraus operator $P\otimes A_P$, up to a global phase, and the resulting
    channel is $\mathcal W_U$.  All of these operations are physically
    realizable.  Equivalently, the measurement and discarding can be deferred
    by retaining the outcome in a private ancillary register on which all later
    operations act as the identity.
\end{proof}

\begin{lemma}[Pauli twirl]
\label{lem:pauli-twirl}
For $U$ and $\mathcal W_U$ as in \cref{def:pauli-replacement}, $\mathcal W_U$ commutes with every Pauli pad on $M$.
If $K$ is a uniform Pauli on $M$, then
\begin{equation}
    \E_K\left[\OTP_K^{-1}\circ\,\mathcal U\circ\OTP_K\right]=\mathcal W_U,
    \qquad \mathcal U(\rho):=U\rho U^\dagger.
    \label{eq:sim-twirl}
\end{equation}
\end{lemma}
\begin{proof}
Each Kraus operator of $\mathcal W_U$ has a Pauli factor on $M$, so its channel commutes with every Pauli pad.
For the displayed identity, write $K^\dagger PK=\chi_K(P)P$.
Character orthogonality gives $\E_K[\chi_K(P)\chi_K(P')]=1$ for $P=P'$ and $0$ otherwise, removing the cross terms in the Pauli expansion of $U$.
If a computational- or Hadamard-basis measurement follows, correcting its outcome with the corresponding $X$ or $Z$ key component equals decrypting before measurement.
Thus \cref{eq:sim-twirl} also applies with decryption replaced by outcome correction.
\end{proof}

\subsection{Quantum error correction}

\begin{definition}[Code interface and conventions]
\label{def:construction-qecc}
\label{def:qecc-conventions}
Let $\QECC$ be an $\llbracket\codelength,1,d_{\mathsf{code}}\rrbracket$
stabilizer code with $\codelength=\poly(\secparam)$ and
$d_{\mathsf{code}}\geq12\secparam+1$.
Its encoding isometry $\QEnc$ maps one logical qubit to a block of
$\codelength$ physical qubits. Its decoding channel $\QDec$ corrects the
linear span of Pauli errors of weight at most
\[
    t_{\mathsf{corr}}:=\left\lfloor\frac{d_{\mathsf{code}}-1}{2}\right\rfloor
    \geq6\secparam.
\]
On a $\logicalwidth$-qubit logical register, encoding and decoding act
blockwise as $\QEnc^{\otimes\logicalwidth}$ and
$\QDec^{\otimes\logicalwidth}$, with this correction guarantee on each block.
The encoder and decoder are efficient, and the code supplies the following
efficiently computable classical interfaces.

\begin{enumerate}
    \item \textbf{Transversal gates.}
    For every logical gate $G\in\{I,X,Z,H,\CNOT\}$ on specified wires,
    padded with identity to logical width $\logicalwidth$, the interface returns
    $\QTrans(G)=(G_1,\ldots,G_{\codelength})$.
    Each $G_i$ is a physical Clifford on the $i$th qubit of each block;
    for $G\in\{I,X,Z\}$, each $G_i$ is a Pauli. These gates satisfy
    \begin{equation}
        \left(\bigotimes_{i=1}^{\codelength}G_i\right)
        \QEnc^{\otimes\logicalwidth}
        =\QEnc^{\otimes\logicalwidth}G.
        \label{eq:construction-transversal-clifford}
    \end{equation}
    Tensor factors are grouped by physical coordinate in this identity.
    The \(G_i\) need not be identical.
    The compiler of \cref{sec:verification-compilation} eliminates \(P\) and \(T\) instructions, so no transversal interface for them is required.

    \item \textbf{Computational-basis measurement.}
    Measuring every physical qubit in the computational basis and applying
    \[
        \QDecZ:\{0,1\}^{\codelength}\longrightarrow\{0,1\}
    \]
    to the outcome string implements $\QDec$ followed by a logical
    computational-basis measurement on every correctable encoded state.
    This agreement includes the conditional states of all other registers.
\end{enumerate}
For each single-qubit Pauli $P$, fix a physical Pauli representative
$\overline P\in\PauliGroupOf{\codelength}$ such that, up to global phase,
\begin{equation}
    \overline P\circ\QEnc=\QEnc \circ P.
    \label{eq:encoded-pauli-representative}
\end{equation}
For $P=X,Z$, take $\overline P:=\bigotimes_i\QTrans(P)_i$;
the other representatives follow by multiplication.
For a physical pad $Q\in\PauliGroupOf{\logicalwidth\codelength}$, write
\[
    \mathsf{Enc}_{\QECC,Q}(\rho)
    :=Q\,\QEnc^{\otimes\logicalwidth}\rho
    (\QEnc^{\otimes\logicalwidth})^\dagger Q^\dagger.
\]
\end{definition}

\paragraph{Grouping physical registers.}
A physical-coordinate subscript on an encoded register or state symbol
selects the register containing that coordinate from every active block.
Thus $\tilde\rho_i$ denotes a $\logicalwidth$-qubit register, and
$\tilde\rho_{i,j}$ denotes its qubit on logical wire $j$.
These subscripts select registers without taking a partial trace;
correlations with all other registers are retained.
Likewise, we group physical Paulis as
\[
    Q=\bigotimes_{i=1}^{\codelength}Q_i,
    \qquad Q_i\in\PauliGroupOf{\logicalwidth}.
\]
Grouping by logical blocks instead only reorders tensor factors.

\paragraph{Instantiation.}
The $r$-fold concatenated Steane code has parameters
$\llbracket7^r,1,3^r\rrbracket$ and satisfies these interfaces
\cite[Sections~9.1, 11.3, and 11.4]{Gottesman2024}.
Choosing
\[
    r=\left\lceil\log_3(12\secparam+1)\right\rceil
\]
gives the required distance and polynomial block length.
One may choose $\overline X=X^{\otimes\codelength}$ and
$\overline Z=Z^{\otimes\codelength}$.
For the stated worst-case correction guarantee, use global minimum-weight
Pauli recovery. It can be computed efficiently by dynamic programming on the
concatenation tree: at each node, retain the minimum weight compatible with
the measured syndrome for each of the four logical Pauli classes, and combine
the seven child tables using the fixed Steane-code constraints.
The computational-basis decoder uses the analogous minimum-bit-flip-weight
computation. These choices correct all errors within the stated radius.

\section{Impossibility with a Classical Trusted Party}\label{sec:impossibility}

We present two impossibility results for fair exchange with a purely classical trusted party.
Both results consider \emph{fail-stop} adversaries, which follow the protocol until a pre-determined round and then stop sending messages.
We show that no fair exchange protocol exists even under this restricted adversary model when the trusted party is purely classical.
This restriction makes the impossibility result stronger.
The formal definition of fail-stop adversaries is given in \cref{sec:fail-stop-model}.

In our first impossibility result, in \Cref{sec:impossibility-reduction-alternating}, we reduce fair exchange to the BB84 basis guessing game,
which captures the no-cloning theorem as a cryptographic game.
In our second impossibility result, in \Cref{sec:impossible-unclonable-setting}, we reduce fair exchange to the security game of computationally unclonable states.
The two results are incomparable.
The first rules out fair exchange in the information-theoretic setting,
and it assumes that the accepting subspaces of the verification circuits have dimension at least two.
The second extends the impossibility to the computational setting,
and imposes no dimension restriction on the accepting subspaces.
However, the second result assumes the existence of computationally unclonable states, whereas the first requires no computational assumption.

\subsection{Communication Model and Fail-Stop Security}
\label{sec:fail-stop-model}

We use the following communication and adversary models for both impossibility reductions.
The exchange parties are $P_0$ and $P_1$, and $\classicalTrust$ is the classical trusted party, which remains honest throughout the execution.
All parties receive the security parameter $1^\secparam$ and classical descriptions of the projective verification procedures $\VerCircuit_0,\VerCircuit_1$, including any public labels specifying them.
As in \cref{sec:formal_model}, $S_b$ denotes the accepting subspace of $\VerCircuit_b$, and an input to $\VerCircuit_b$ is valid if it is supported on $S_b$.
The security notion below quantifies over valid pure inputs $\ket{\psi_b}\in S_b$; any dimension or unclonability assumptions on these inputs are stated in the respective results.
The exchange parties may perform quantum computation and exchange classical or quantum messages.
The trusted party has only classical internal state and sends and receives only classical messages.
We assume the existence of private, authenticated channels between each pair of parties.

% For each fixed choice of public inputs, the auxiliary initial state is independent of the supplied quantum input registers.
% Its prescribed preparation uses only the public inputs and independent randomness, without access to either input state or its generation workspace.
% The trusted party's share of this state is classical.

\begin{definition}[Alternating-round communication]
    \label{def:fail-stop-communication}
    Communication proceeds in synchronous rounds.
    The protocol specifies a public round bound $T\geq1$, polynomial in the security parameter $\secparam$ and the size of the public inputs, covering honest executions and executions with one fail-stop party.
    For each round $r\in\{1,\ldots,T\}$, define the scheduled exchange sender by
    \[
        S(r):=
        \begin{cases}
            P_0,&\text{if $r$ is odd},\\
            P_1,&\text{if $r$ is even},
        \end{cases}
    \]
    and let $\overline{S(r)}$ be the other exchange party.
    In other words, $P_0$ sends quantum messages to $P_1$ and classical messages to $\classicalTrust$ only in odd rounds, and $P_1$ sends quantum messages to $P_0$ and classical messages to $\classicalTrust$ only in even rounds.
    The trusted party $\classicalTrust$ sends classical messages to both $P_0$ and $P_1$ in every round.
    The scheduled message slots in round $r$ are exactly
    \[
        S(r)\longrightarrow\overline{S(r)},\qquad
        S(r)\longrightarrow\classicalTrust,\qquad
        \classicalTrust\longrightarrow P_0,\qquad
        \classicalTrust\longrightarrow P_1.
    \]
    A slot may carry an explicit empty payload if the protocol has no data to send.
    An empty payload is distinguishable from an omitted message.
    There is no outgoing slot for $\overline{S(r)}$, so its silence in round $r$ is prescribed behavior and is not interpreted as an omission.

    Each round consists of the following phases, in order.
    \begin{enumerate}
        % \item \textbf{Stopping.}
        % A corrupted party whose preselected stopping cut is $r-1$ stops before any current-round message generation or receipt, as specified in \cref{def:fail-stop-adversary}.

        \item \textbf{Message generation.}
        Each prescribed sender generates its outgoing messages and updates its retained local state using only its state at the end of round $r-1$ and fresh local randomness.
        All outgoing messages are generated before any current-round message is received.
        % In particular, the trusted party's round-$r$ messages cannot depend on the exchange party's round-$r$ message.

        \item \textbf{Delivery.}
        Every message sent in a scheduled slot is delivered to its designated recipient within the round.
        Sending a quantum register transfers that register to the recipient.
        At the end of the delivery phase, the recipient records $\abort$ for each omitted scheduled message.
        No omission is recorded for an unscheduled slot.

        \item \textbf{Local processing.}
        Each process following the protocol applies its prescribed local operation to its retained state and received messages, including any omission indicators.
        % The resulting state is its state at the end of round $r$.
        Both exchange parties may receive messages and perform local computation in every round, regardless of which party is scheduled to send.
    \end{enumerate}
    Without loss of generality, all honest processes terminate at the end of round $T$.
    A process whose prescribed computation finishes earlier sends empty padding messages in its remaining scheduled slots.
\end{definition}

\begin{definition}[Pre-determined Fail-Stop Adversary]
    \label{def:fail-stop-adversary}
    In this section, a \emph{pre-determined fail-stop} adversary selects one exchange party to corrupt and a stopping cut $t\in\{0,\ldots,T\}$ before execution begins.
    A cut $t$ is the end of $t$ completed rounds of \cref{def:fail-stop-communication}, after all their messages have been delivered and processed.
    The cut may be fixed or randomly sampled.
    Conditional on the public inputs, its selection is independent of the supplied quantum inputs, the auxiliary initialization, and the protocol randomness.

    The adversary follows the prescribed protocol on its supplied input through cut $t$.
    Then, it permanently stops sending messages at the beginning of round $t+1$.
    % , before any message generation or receipt in that round.
    % Thus, it is non-rushing and does not adapt its stopping cut to the execution.
    Cut $0$ means stopping before communication, and cut $T$ leaves the completed honest execution intact.
    Once it stops, it sends no further messages to either its counterpart or the trusted party, including any scheduled padding messages.
    % Stopping produces no separate notification to the other processes.
    % The adversary cannot suppress messages sent by other processes.
\end{definition}

Since we only consider pre-determined fail-stop adversaries, restricting attention to the alternating-round schedule of \cref{def:fail-stop-communication} is without loss of generality.
Given any protocol in which both exchange parties may send messages in every round, we obtain an alternating-round protocol by requiring $P_1$ to send empty padding messages in odd rounds and by computing its even-round messages without using the messages received in the preceding odd round.
Since the adversary fixes its stopping cut before execution, it cannot choose the cut adaptively based on the other party's messages.
Hence, the alternating-round protocol and the original protocol admit the same fail-stop adversaries.

\paragraph{Information-theoretic and computational settings.}
In the information-theoretic setting, we impose no computational restrictions on the parties, the auxiliary preparation, or the adversary.
In the computational setting, the exchange parties and the auxiliary preparation algorithm are \qpt, the purely classical trusted party is \ppt, and the adversary is non-uniform \qpt.
The auxiliary preparation algorithm receives only the public inputs and uses independent randomness.
Both settings use the communication schedule and stopping behavior defined above.
A strategy that follows an efficient exchange party and stops at a fixed cut, or at a cut sampled efficiently before execution, is itself efficient; a fixed cut can be hardwired into a non-uniform adversary using $O(\log(T+1))$ bits.
In particular, stopping before communication and stopping at a uniformly sampled cut, as used in the reductions below, are admissible in both settings.

% The following definition gives a general negligible-error valid-state guarantee and a perfect variant that additionally requires exact-state resilience.
% The BB84 reduction in \cref{sec:impossibility-reduction-alternating} uses the perfect variant, while the unclonable-state reduction in \cref{sec:impossible-unclonable-setting} uses the general guarantee.
% The adversary class and computational restrictions are specified in the setting under consideration.
\Aravind{Should this be fairness against fail-stop adversaries?}
\begin{definition}[Security Against Fail-Stop Adversaries]
    \label{def:perfect-fail-stop-security}
    Fix a family of public verifier pairs $(\VerCircuit_0,\VerCircuit_1)$.
    The communication model, the auxiliary initialization, and the computational restrictions are those of \cref{sec:fail-stop-model} in the setting under consideration.
    A quantum fair exchange protocol is \emph{secure against fail-stop adversaries} if the following conditions hold uniformly over all public verification pairs in the family and all valid pure inputs $\ket{\psi_b}\in S_b$ for $b\in\{0,1\}$.
    \begin{itemize}
        \item \textbf{Completeness.}
        There is a negligible function $\varepsilon_{\mathsf{cmp}}$ such that, if all parties follow the prescribed protocol, both exchange parties terminate by round $T$ and
        \[
            \Pr[d_0=d_1=\acc]
            \geq 1-\varepsilon_{\mathsf{cmp}}(\secparam).
        \]

        \item \textbf{Valid-state preservation.}
        For each $b\in\{0,1\}$ and every pre-determined fail-stop adversary $\cA$ of \cref{def:fail-stop-adversary} controlling $P_{1-b}$, the honest party $P_b$ terminates by round $T$.
        Moreover, there is a negligible function $\varepsilon_{\mathsf{val}}$ such that, with probability at least $1-\varepsilon_{\mathsf{val}}(\secparam)$, the honest party $P_b$ either accepts and outputs a state supported on $S_{1-b}$ or rejects and outputs a state supported on $S_b$.
        Here the output state is conditioned on the measurement outcomes.

    \end{itemize}
    The probabilities are over the protocol randomness, including any party or verification randomness.
    % Each error bound must hold uniformly over the indicated public verification pairs and valid pure inputs.

    The protocol is \emph{perfectly secure against fail-stop adversaries} if both error bounds can be taken to be zero and it additionally satisfies \emph{exact-state resilience}:
    for every $b\in\{0,1\}$ and every pre-determined fail-stop adversary controlling $P_{1-b}$, with probability $1$, the honest party $P_b$ either rejects and outputs $\ket{\psi_b}$ or accepts and outputs $\ket{\psi_{1-b}}$.
    % In particular, taking the adversary that never stops before termination gives exact delivery of the counterpart's input in an honest execution.
\end{definition}

% \Codex{The impossibility reduction currently gives a separate scheduler the power to suppress messages from either party, whereas the definition above only lets the corrupted party stop sending its own messages.
% Either incorporate that scheduler into the communication model and security definition, or rewrite the fork as an admissible corrupted-party strategy.
% Any separate composition claim requires its own justification.}

\subsection{Reduction to BB84 Basis Guessing}
\label{sec:impossibility-reduction-alternating}
We will now show how the formal argument works.
\subsubsection{The BB84 Basis Guessing Game}
\label{sec:bb84-basis-guessing}
We first define the BB84 basis guessing game,
which is the central tool of our impossibility reduction.
A \emph{BB84 state} is one of
$\set{\ket{0},\ket{1},\ket{+},\ket{-}}$.
We write it as
\[
    \ket{\phi}=H^\theta X^x\ket{0},
    \qquad \theta,x\in\{0,1\},
\]
where $\theta$ specifies the basis and $x$ specifies the bit
within that basis.

The game turns a hypothetical cloning procedure into a contradiction.
A single uniformly random BB84 state reveals no information
about its basis bit $\theta$, whereas two copies of the same
state allow $\theta$ to be guessed with probability $3/4$.
For the reduction, we formulate a parallel game in which
the adversary receives several independent BB84 states
and chooses which basis bit to guess.
We show that this choice does not improve its success
probability beyond $1/2$.

\begin{algorithm}{The parallel BB84 basis guessing game}
    \label{alg:bb84-basis-guessing}
    Parameter: an integer $n\geq 1$.
    \begin{enumerate}
        \item The challenger samples
        $x,\theta\gets\{0,1\}^n$ independently and uniformly.

        \item For each $i\in[n]$, the challenger prepares
        a register $Q_i$ in state
        $\ket{\phi_i}=H^{\theta_i}X^{x_i}\ket{0}$.
        It sends $Q_1,\ldots,Q_n$ to the adversary.

        \item The adversary sends an index $j\in[n]$ and a guess
        $\theta_j^*\in\{0,1\}$ to the challenger.
    \end{enumerate}
    The adversary wins if $\theta_j^*=\theta_j$ and loses otherwise.
\end{algorithm}

\begin{theorem}
    \label{thm:bb84-basis-guessing-security}
    For every integer $n\geq 1$ and every adversary $\cA$,
    the probability that $\cA$ wins the parallel BB84
    basis guessing game is at most $\frac12$.
\end{theorem}
\begin{proof}
    Let $Q=Q_1\cdots Q_n$.
    For every fixed basis string $\theta\in\{0,1\}^n$,
    averaging over $x$ gives the adversary the state
    \begin{align*}
        \rho_Q^{(\theta)}
        &=
        \bigotimes_{i=1}^n
        \left(
            \frac12\sum_{x_i\in\{0,1\}}
            H^{\theta_i}X^{x_i}\dyad{0}X^{x_i}H^{\theta_i}
        \right) \\
        &=\left(\frac{I_2}{2}\right)^{\otimes n}.
    \end{align*}
    Thus the adversary's input is independent of $\theta$,
    and so is its output pair $(j,\theta_j^*)$.
    Conditioned on any such output pair, $\theta_j$ remains
    a uniform bit.
    Hence the adversary guesses it correctly with
    probability exactly $\frac12$, even when it chooses $j$
    after jointly processing all received registers.
\end{proof}

We next show that two copies of the same BB84 state allow
its basis to be guessed with probability $3/4$.
This probability holds for every choice of $\theta$ and $x$,
so the guesser can be applied to whichever challenge state
the reduction succeeds in cloning.

\begin{algorithm}{Guessing a BB84 basis from two copies: $\cA_{cloned}$}
    \label{alg:bb84-basis-guesser}
    Input: two qubit registers $Q_1,Q_2$ in state
    $\ket{\phi}_{Q_1}\otimes\ket{\phi}_{Q_2}$,
    where $\ket{\phi}=H^\theta X^x\ket{0}$
    for unknown $\theta,x\in\{0,1\}$.
    \begin{enumerate}
        \item Sample $d\gets\{0,1\}$ uniformly.

        \item Measure both registers in the computational
        basis if $d=0$, and in the Hadamard basis if $d=1$.
        Let $y_1,y_2\in\{0,1\}$ be the outcomes.

        \item If $y_1=y_2$, output $\theta^*:=d$.
        Otherwise, output $\theta^*:=1-d$.
        % \Hao{I changed it to output $d$ and $1-d$ instead of $0$ and $1$.}
    \end{enumerate}
\end{algorithm}

\begin{theorem}
    \label{thm:bb84-basis-guesser-correct}
    For every $\theta,x\in\{0,1\}$,
    \Cref{alg:bb84-basis-guesser} outputs $\theta$
    with probability $\frac34$.
\end{theorem}
\begin{proof}
    If $d=\theta$, both measurement outcomes equal $x$,
    so the algorithm outputs $\theta$ with probability $1$.
    If $d\neq\theta$, the outcomes are independent uniform bits.
    In this case, the algorithm outputs $\theta$
    correctly when the outcomes differ, which occurs with probability $\frac12$.
    Since $d$ is uniform,
    \[
        \Pr[\theta^*=\theta]
        =\frac12\cdot 1+\frac12\cdot\frac12
        =\frac34.
    \]
\end{proof}

\subsubsection{From Perfect Security to Basis Guessing}
\label{sec:BB84-reduction}
We show that a single joint stopping experiment suffices to obtain a BB84 basis-guessing advantage of at least $1/(8T)$, where $T$ is the protocol's round bound.

\begin{theorem}
    \label{thm:fair-exchange-impossible-alternating}
    Let $\VerCircuit_0,\VerCircuit_1$ be projective verification procedures whose accepting subspaces $S_0,S_1$ both have dimension at least two.
    No protocol in the communication model of \cref{def:fail-stop-communication} is perfectly secure against fail-stop adversaries for $(\VerCircuit_0,\VerCircuit_1)$.
\end{theorem}

The rest of \cref{sec:BB84-reduction} is devoted to proving \cref{thm:fair-exchange-impossible-alternating}.
We prove the theorem by constructing an adversary for the parallel BB84 basis guessing game with two challenge states.
The reduction runs the exchange protocol internally,
copies the trusted party's classical state.
It then runs two separate continuations of the remaining rounds, each with one exchange party and its own trusted-party instance.
We show that their output flags disagree with non-negligible probability, allowing the reduction to decode two copies of one challenge state and obtain a basis-guessing advantage.

\paragraph{Encoded challenge inputs.}
Choose orthonormal states $\ket{e_{0,0}},\ket{e_{0,1}}\in S_0$ and $\ket{e_{1,0}},\ket{e_{1,1}}\in S_1$.
For $\pty\in\{0,1\}$, define the isometry $E_\pty$ by
\[
    E_\pty\bigl(\alpha\ket{0}+\beta\ket{1}\bigr)
    :=\alpha\ket{e_{\pty,0}}+\beta\ket{e_{\pty,1}}.
\]
Such isometries exist because both accepting subspaces have dimension at least two.
Each $E_\pty$ can be implemented by appending zero-initialized ancillary qubits and applying a unitary $U_\pty$.
Let $D_\pty$ be the decoding channel that applies $U_\pty^\dagger$ and discards the ancillary registers.
On the image of $E_\pty$, this recovers the original qubit and returns the ancillary registers to their initial zero state.
The encodings and decodings are fixed independently of the challenges.

The reduction receives two independent uniformly random BB84 states $\ket{\phi_1}$ and $\ket{\phi_2}$, whose bit and basis labels are hidden.
It supplies $P_0$ and $P_1$ with the valid pure inputs
\[
    \ket{\psi_0}:=E_0\ket{\phi_1},\qquad
    \ket{\psi_1}:=E_1\ket{\phi_2},
\]
respectively, and initializes the protocol's auxiliary registers as prescribed.

\paragraph{Stopping executions.}
For $\pty\in\{0,1\}$, write $\overline{\pty}:=1-\pty$ for the other party's index.
For a cut $t\in\{0,\ldots,T\}$, define $\mathsf{Stop}(\pty,t)$ as the execution on the encoded challenge inputs in which $P_{\overline{\pty}}$ is controlled by the pre-determined fail-stop adversary of \cref{def:fail-stop-adversary} with cut $t$, while $P_\pty$ and the trusted party follow the protocol until termination.
For $t=T$, this is simply the completed honest execution with its outputs retained.
Write $(f_\pty,\sigma_\pty)$ for $P_\pty$'s decision and quantum output, and set
\[
    p_\pty(t):=\Pr_{\mathsf{Stop}(\pty,t)}[f_\pty=\acc].
\]
The probability averages over the independent BB84 challenges and the execution randomness.
For every fixed pair of challenge states, this is an execution against an admissible pre-determined fail-stop adversary with a fixed cut, so exact-state resilience applies to $P_\pty$'s output.

\begin{lemma}[Endpoint probabilities]
    \label{lem:stopping-endpoints-alternating}
    Under perfect security against fail-stop adversaries,
    \[
        p_0(0)=p_1(0)=0,\qquad p_0(T)=p_1(T)=1.
    \]
\end{lemma}
\begin{proof}
    Fix $P_0$'s input and consider $\mathsf{Stop}(0,0)$.
    $P_1$ sends no messages, and the auxiliary initial state is independent of its input.
    Thus $P_0$'s decision and quantum-output marginal are independent of $P_1$'s input, even though $P_0$ and the trusted party may continue exchanging messages.
    If $P_0$ accepted with positive probability, exact-state resilience would require its output, conditioned on acceptance, to equal $P_1$'s input.
    Taking $P_1$'s input to be $E_1\ket{0}$ or $E_1\ket{1}$ would require the same conditional output to equal two orthogonal pure states.
    Therefore $P_0$ never accepts, and averaging over its challenge input gives $p_0(0)=0$.
    Exchanging the roles of $P_0$ and $P_1$ proves $p_1(0)=0$.
    At cut $T$, both parties have completed an honest execution, so perfect completeness gives $p_0(T)=p_1(T)=1$.
\end{proof}

\begin{lemma}[Stopping across an inactive round]
    \label{lem:stopping-identities-alternating}
    For every $r\in\{1,\ldots,T\}$,
    \[
        \begin{aligned}
            p_0(r)&=p_0(r-1)&&\text{if $r$ is odd},\\
            p_1(r)&=p_1(r-1)&&\text{if $r$ is even}.
        \end{aligned}
    \]
\end{lemma}
\begin{proof}
    Recall that $p_\pty(t)$ is $P_\pty$'s acceptance probability upon termination.
    The parameter $t$ specifies the counterpart's stopping cut and is not supplied to $P_\pty$ or the trusted party.
    Both processes continue according to their prescribed round counters until termination.

    Fix the challenge inputs and suppose $r$ is odd.
    We show that $\mathsf{Stop}(0,r-1)$ and $\mathsf{Stop}(0,r)$ are perfectly indistinguishable to $P_0$ and the trusted party, even jointly.
    The executions share the same honest prefix through round $r-1$, so their joint local state, including their round counters, is identical at that point.

    In $\mathsf{Stop}(0,r-1)$, $P_1$ stops before round $r$; in $\mathsf{Stop}(0,r)$, it follows that round and then stops.
    Since $P_1$ has no outgoing slot in round $r$, neither $P_0$ nor the trusted party receives a message or an omission indicator from it during that round in either execution.
    Both processes apply the same prescribed round-$r$ operations to the same joint state.
    $P_1$'s local processing in the second execution cannot change their joint reduced state, even if its registers are entangled with $P_0$'s.
    Thus, $\mathsf{Stop}(0,r-1)$ and $\mathsf{Stop}(0,r)$ are perfectly indistinguishable to $P_0$ and the trusted party, so $p_0(r)=p_0(r-1)$.

    When $r$ is even, $P_0$ has no outgoing slot in round $r$.
    Exchanging the roles of $P_0$ and $P_1$ shows that
    $\mathsf{Stop}(1,r-1)$ and $\mathsf{Stop}(1,r)$ are perfectly indistinguishable to $P_1$ and the trusted party, giving $p_1(r)=p_1(r-1)$.
\end{proof}

\paragraph{A joint stopping experiment.}
For a fixed cut $t$, the following reduction produces both parties' outputs jointly.
Its two continuations each use one exchange party's quantum registers and one copy of the trusted party's classical state.
The experiment runs entirely inside the BB84 adversary; its relation to fail-stop security follows from the marginal equalities proved below.

\begin{algorithm}{BB84 basis-guessing reduction $\cR_{\mathrm{alt}}(t)$}
    \label{alg:impossibility-reduction-alternating}
    \noindent Parameter: a cut $t\in\{0,\ldots,T\}$.\\
    Inputs: two independent BB84 challenge states $\ket{\phi_1},\ket{\phi_2}$.
    \begin{enumerate}
        \item Initialize $P_0$ with $E_0\ket{\phi_1}$ and $P_1$ with $E_1\ket{\phi_2}$.
        Run $P_0$, $P_1$, and $\classicalTrust$ honestly through cut $t$.

        \item Copy the complete classical state of $\classicalTrust$ into two instances $\classicalTrust_0$ and $\classicalTrust_1$.
        This includes all retained records and previously sampled randomness.
        Each instance subsequently follows the trusted party's prescribed algorithm, sampling any fresh randomness independently of the other instance.

        \item For rounds $r=t+1,\ldots,T$, run the following two continuations, each with the phases and parity schedule of \cref{def:fail-stop-communication}.
        For each $\pty\in\{0,1\}$:
        \begin{itemize}
            \item Run $P_\pty$ and $\classicalTrust_\pty$ honestly and deliver all messages between them in their scheduled slots.
            \item Whenever $P_{\overline{\pty}}$ has a scheduled outgoing slot to $P_\pty$ or $\classicalTrust_\pty$, supply the omission indicator $\abort$ at the end of delivery.
            % In rounds where $\overline P$ is not scheduled to send, supply no omission indicator from it.
            \item Discard messages generated by $P_\pty$ or $\classicalTrust_\pty$ for the absent party $P_{\overline{\pty}}$.
            Deliver no message between the two continuations.
        \end{itemize}
        Retain each party's recorded decision and quantum output, denoted $(f_0,\sigma_0)$ and $(f_1,\sigma_1)$.

        \item Produce an index $j\in\{1,2\}$ and a basis guess $\theta^*$ as follows.
        \begin{itemize}
            \item If $f_0=f_1$, sample a fresh uniform bit $\theta^*$ and output $(1,\theta^*)$.
            \item If $f_0=\acc$ and $f_1=\rej$, apply $D_1$ to each quantum output register.
            Run $\cA_{cloned}$ from \cref{alg:bb84-basis-guesser} on the decoded registers and output $(2,\theta^*)$, where $\theta^*$ is its answer.
            \item If $f_0=\rej$ and $f_1=\acc$, apply $D_0$ to each quantum output register.
            Run $\cA_{cloned}$ on the decoded registers and output $(1,\theta^*)$.
        \end{itemize}
    \end{enumerate}
\end{algorithm}

\begin{lemma}[Advantage from an acceptance gap]
    \label{lem:impossibility-reduction-alternating}
    Suppose the protocol is perfectly secure against fail-stop adversaries in the communication model of \cref{def:fail-stop-communication}.
    For every cut $t$, let $\delta_t:=\Pr_{\cR_{\mathrm{alt}}(t)}[f_0\ne f_1]$.
    Then
    \[
        \Pr[\cR_{\mathrm{alt}}(t)\text{ wins}]
        =\frac12+\frac{\delta_t}{4}
        \geq\frac12+\frac{\abs{p_0(t)-p_1(t)}}4.
    \]
\end{lemma}
\begin{proof}
    Fix the challenge inputs.
    At cut $t$, let $M_0,M_1$ contain the exchange parties' complete local registers, including any recorded outputs, and let $C$ be the trusted party's complete classical state register.
    All messages through round $t$ have already been delivered and processed.
    Since $C$ is classical, their joint state has the form
    \[
        \rho_{M_0 M_1 C}
        =\sum_c q_c\rho^c_{M_0 M_1}\otimes\dyad{c}_C.
    \]
    Copying $C$ produces the physically realizable state
    \[
        \sum_c q_c\rho^c_{M_0 M_1}
        \otimes\dyad{c}_{C_0}\otimes\dyad{c}_{C_1}.
    \]
    For each $\pty\in\{0,1\}$, the marginal on $M_\pty C_\pty$ is exactly the marginal on $P_\pty$ and the trusted party at cut $t$ of $\mathsf{Stop}(\pty,t)$.
    From that point onward, the maps applied to $M_\pty C_\pty$ implement precisely the continuation of that stopping execution.
    Discarding messages addressed to the absent party has the same effect on this marginal as delivering them to a party that sends nothing further.
    The maps in the other continuation act on disjoint registers, so they cannot change this marginal.
    Hence, before decoding and guessing, the decision and quantum-output marginal of $P_\pty$ in $\cR_{\mathrm{alt}}(t)$ agrees with its output in $\mathsf{Stop}(\pty,t)$ for every fixed pair of challenge inputs.
    In particular, after averaging over those inputs,
    \[
        \Pr_{\cR_{\mathrm{alt}}(t)}[f_\pty=\acc]=p_\pty(t),
        \qquad \pty\in\{0,1\}.
    \]

    All probabilities in the next calculation refer to this single joint experiment.
    We have
    \[
        p_0(t)-p_1(t)
        =\Pr[f_0=\acc,f_1=\rej]-\Pr[f_0=\rej,f_1=\acc]
    \]
    and
    \[
        \delta_t :=\Pr_{\cR_{\mathrm{alt}}(t)}[f_0\ne f_1]
        =\Pr[f_0=\acc,f_1=\rej]+\Pr[f_0=\rej,f_1=\acc].
    \]
    Since $x + y \geq |x-y|$ for all nonnegative $x,y$, we obtain $\delta_t\geq\abs{p_0(t)-p_1(t)}$.

    Fix the challenge inputs and condition on a flag pair of positive probability with $f_0\ne f_1$.
    We have shown that each party $P_\pty$'s decision and quantum output have exactly the same joint state as in $\mathsf{Stop}(\pty,t)$.
    Exact-state resilience therefore guarantees that, conditioned on its own decision, $P_\pty$ outputs $\ket{\psi_\pty}$ on rejection and $\ket{\psi_{\overline{\pty}}}$ on acceptance.
    Conditioning additionally on the other party's decision cannot change this pure output state;
    otherwise, averaging over that other decision would express a pure state as a mixture of different states.
    If $f_0=\acc$ and $f_1=\rej$, both quantum-output marginals thus equal $\dyad{\psi_1}$.
    Since both marginals are pure, their joint state is
    \[
        \dyad{\psi_1}\otimes\dyad{\psi_1}.
    \]
    Decoding yields two copies of $\ket{\phi_2}$.
    If $f_0=\rej$ and $f_1=\acc$, the same reasoning yields two copies of $\ket{\phi_1}$.
    By \cref{thm:bb84-basis-guesser-correct}, the reduction guesses the selected basis bit correctly with probability $3/4$ on either mismatch, for every fixed pair of challenge inputs.
    This guarantee survives averaging over the inputs and the selected index.
    On matching flags, the fresh uniform guess succeeds with probability $1/2$.
    Consequently,
    \[
        \Pr[\cR_{\mathrm{alt}}(t)\text{ wins}]
        =\delta_t\frac34+(1-\delta_t)\frac12
        =\frac12+\frac{\delta_t}{4},
    \]
    which proves the lemma.
\end{proof}

\begin{proof}[Proof of \cref{thm:fair-exchange-impossible-alternating}]
    Suppose such a perfectly secure protocol exists.
    By \cref{lem:stopping-endpoints-alternating},
    \[
        \sum_{r=1}^T\bigl(p_0(r)-p_0(r-1)\bigr)
        =p_0(T)-p_0(0)=1.
    \]
    Hence some round $r$ satisfies $p_0(r)-p_0(r-1)\geq1/T$.
    By \cref{lem:stopping-identities-alternating}, this round must be even, and $p_1(r)=p_1(r-1)$.
    Set $d(t):=p_0(t)-p_1(t)$.
    Then
    \[
        d(r)-d(r-1)=p_0(r)-p_0(r-1)\geq\frac1T,
    \]
    so the triangle inequality gives
    \[
        \max\{\abs{d(r-1)},\abs{d(r)}\}\geq\frac1{2T}.
    \]
    Choose $t^*\in\{r-1,r\}$ attaining this bound.
    This cut depends only on the protocol, the fixed encodings, and the challenge distribution, so it can be fixed before the challenge states are received.
    By \cref{lem:impossibility-reduction-alternating}, $\cR_{\mathrm{alt}}(t^*)$ wins the parallel BB84 basis guessing game with probability at least
    \[
        \frac12+\frac1{8T}>\frac12.
    \]
    This contradicts \cref{thm:bb84-basis-guessing-security} with $n=2$.
    Therefore, no perfectly secure protocol exists.
\end{proof}

\subsection{Reduction to Unclonable States}
\label{sec:impossible-unclonable-setting}
% Original sketch and reference notes, retained for context.
%
% In the previous subsection, we proved that no perfectly secure fair exchange protocol exists for any pair of projective verification procedures with accepting subspaces of dimension at least two.
% In this section, we define unclonable states which relies on computational assumptions.
% Then, we show that if unclonable states exist, then no perfectly secure fair exchange protocol exists for any pair of projective verification procedures with any accepting subspaces.
% Formally, it also holds for dimension one accepting subspaces, which is not covered by the previous subsection.
%
% \subsubsection{Unclonable States}
%
% https://eprint.iacr.org/2023/1538.pdf page 13, use this definition
%
% This three paper defines unclonable states.
%
% Quantum money: https://arxiv.org/pdf/1711.02276  page 13-14, refer
%
% Use this paper as cross reference
%
% QMA vs clonableQMA: https://arxiv.org/pdf/2410.11827
%
% This paper discuss the existence of unclonable states from the complexity POV
%
% \subsubsection{Reduction to Unclonable States}
% The crux of the joint stopping experiment is that if the two parties disagree on their flags, then each party's output is the other party's input. This means that if the two parties disagree, then we can use the two parties' outputs to clone the input state.
%
% This will violate the unclonable property of the input state. Therefore, if unclonable states exist, then no perfectly secure fair exchange protocol exists for any pair of projective verification procedures with any accepting subspaces.

The BB84 reduction in \cref{sec:impossibility-reduction-alternating} uses exact-state recovery and two-dimensional accepting subspaces to obtain two copies of an unknown embedded BB84 state.
We now use computational unclonability to obtain an impossibility result from valid-state preservation alone.
The argument requires neither exact-state recovery nor an accepting subspace of dimension at least two.

\subsubsection{Unclonable States}

We use the labeled quantum-money mini-scheme interface of~\cite[Section~3.3]{TCC:GoyMalRai24}, calling the resulting objects \emph{unclonable states}.

\begin{definition}[Unclonable states]
    \label{def:unclonable-states}
    A family of unclonable states consists of \qpt algorithms $(\mathsf{Gen},\mathsf{Ver})$.
    The sampler $\mathsf{Gen}(1^\secparam)$ returns a pure quantum state $\ket{\psi}$ and a classical label $\ell$, both of polynomial size.
    Verification $(v,\sigma)\gets\mathsf{Ver}(\rho,\ell)$ returns a decision $v\in\{\acc,\rej\}$ and a residual state $\sigma$.
    We require the following properties.
    \begin{itemize}
        \item \textbf{Correctness and nondisturbance.}
        For $(\ket{\psi},\ell)\gets\mathsf{Gen}(1^\secparam)$ and $(v,\sigma)\gets\mathsf{Ver}(\dyad{\psi},\ell)$, there is a negligible function $\eta$ such that
        \[
            \Pr[v=\acc]\geq1-\eta(\secparam),
            \qquad
            \E\bigl[\bra{\psi}\sigma\ket{\psi}\bigr]\geq1-\eta(\secparam).
        \]
        Both averages include generation and verification randomness.

        \item \textbf{Unclonability.}
        Every non-uniform \qpt adversary $\cA$ has negligible winning probability in this game:
        \begin{enumerate}
            \item Sample $(\ket{\psi},\ell)\gets\mathsf{Gen}(1^\secparam)$ and give $(1^\secparam,\ell,\ket{\psi})$ to $\cA$.
            \item Receive a bipartite state $\tau_{Q_0Q_1}$ from $\cA$.
            \item Apply $\mathsf{Ver}(\cdot,\ell)$ separately to $Q_0$ and $Q_1$; $\cA$ wins exactly when both tests accept.
        \end{enumerate}
        The registers $Q_0,Q_1$ may be entangled.
        An abort or malformed output loses.
    \end{itemize}
\end{definition}

In public-key quantum money, $\ell$ is the banknote's serial number; unclonability prevents a holder from turning one banknote into two that verify under that number~\cite{JC:Zhandry21}.
The winning condition concerns verification, so the two outputs need not be identical to the supplied state or to each other.
It also does not require security against an adversary that chooses the challenge state or receives the sampler's private workspace.

% Unclonability has also been studied for quantum proofs and advice.
% Chatterjee, Kundu, and Podder establish, in the quantum-oracle model, languages requiring unclonable quantum proofs and a separation between $\QMA$ and $\mathsf{cloneableQMA}$~\cite{STOC:ChaKunPod25}.
% Those complexity-theoretic results concern a different setting; the assumption used here is the efficiently sampled, publicly verifiable family in \cref{def:unclonable-states}.

\subsubsection{From Valid-State Preservation to Cloning}

For this reduction, assume that $\mathsf{Ver}(\cdot,\ell)$ implements the projective measurement $\{\Pi_\ell,I-\Pi_\ell\}$ and returns the corresponding post-measurement state, as in \cref{sec:formal_model}.
Write $S_\ell:=\Img(\Pi_\ell)$.
% This is an additional restriction on the verification algorithm, not part of the general definition above.
The public inputs to the exchange are labels $\ell_0,\ell_1$, specifying $\VerCircuit_b=\mathsf{Ver}(\cdot,\ell_b)$ for $b\in\{0,1\}$.

\begin{theorem}[Impossibility for unclonable states]
    \label{thm:fair-exchange-impossible-unclonable}
    Let $(\mathsf{Gen},\mathsf{Ver})$ satisfy \cref{def:unclonable-states}, with projective verification as above.
    Consider the computational setting of \cref{sec:fail-stop-model} with the communication schedule of \cref{def:fail-stop-communication}, and let the round bound $T=T(\secparam)\geq1$ be polynomial and public.
    No protocol in this setting is secure against fail-stop adversaries in the sense of \cref{def:perfect-fail-stop-security} for the family of public verification pairs specified by labels $\ell_0,\ell_1$ in the support of $\mathsf{Gen}$.
    No lower bound on the dimension of $S_\ell$ is required.
\end{theorem}

% \Hao{Defining $\mathsf{Check}_b$ is not needed. Just use $\VerCircuit$}

\paragraph{The unclonability game and the reduction.}
We construct an adversary for the game in \cref{def:unclonable-states}.
The challenger samples $(\ket{\psi},\ell)\gets\mathsf{Gen}(1^\secparam)$ and gives the adversary $(1^\secparam,\ell)$ and one register in state $\ket{\psi}$, without the generator's private workspace.
The adversary returns two registers, which may be entangled.
The challenger applies $\mathsf{Ver}(\cdot,\ell)$ to each register, and the adversary wins exactly when both tests accept.

Fix a hypothetical secure exchange protocol $\Pi$ satisfying the theorem's assumptions.
\Cref{alg:unclonable-reduction} uses $\Pi$ to attack this game.
% The challenge is placed in a random party's input slot, and the analysis bounds the probability of disagreement with two outputs accepted under the rejecting party's label.

\begin{algorithm}{Unclonability adversary $\cR_{\mathrm{uc}}$ using $\Pi$}
    \label{alg:unclonable-reduction}
    \noindent Input: $(1^\secparam,\ell)$ and the challenger's register $Q$ in state $\ket{\psi}$.
    \begin{enumerate}
        \item Sample $j\in\{0,1\}$ and $t\in\{0,\ldots,T\}$ independently and uniformly.
        Set $Q_j:=Q$ and $\ell_j:=\ell$.
        Independently run $\mathsf{Gen}(1^\secparam)$ to obtain the other input register $Q_{\overline j}$ and its label $\ell_{\overline j}$.

        \item Supply $Q_\pty$ to party $P_\pty$ for each $\pty\in\{0,1\}$ and give both parties and $\classicalTrust$ the public labels.
        Prepare the prescribed auxiliary state from the public inputs and run $\Pi$ honestly through cut $t$.

        \item Copy $\classicalTrust$'s complete classical state into $\classicalTrust_0$ and $\classicalTrust_1$.
        Run two disjoint honest continuations of rounds $t+1,\ldots,T$, one with $P_0$ and $\classicalTrust_0$, and the other with $P_1$ and $\classicalTrust_1$, sampling fresh randomness independently.
        Use the message handling of step 3 of \cref{alg:impossibility-reduction-alternating}: supply omission indicators in the absent party's scheduled slots and discard messages addressed to it.
        Retain the decisions and quantum outputs $(f_0,\sigma_0)$ and $(f_1,\sigma_1)$.

        \item If $f_j=\rej$ and $f_{\overline j}=\acc$, return both quantum-output registers to the challenger.
        Otherwise, abort; missing or malformed outputs also cause an abort.
    \end{enumerate}
\end{algorithm}

% Only the challenger performs the final output tests.
% The simulated parties and auxiliary preparation receive only their prescribed inputs, with no indication of the challenge position $j$.

% \paragraph{Input distribution and virtual verification.}
The challenger generates $(\ket{\psi},\ell)$, and the reduction independently generates the other labeled input.
After assigning the challenge to $P_j$, let $\mathcal D_\secparam$ denote the joint distribution of the labeled inputs supplied to $P_0$ and $P_1$.
% Since both inputs are independent outputs of $\mathsf{Gen}(1^\secparam)$, this distribution is the same for $j=0$ and $j=1$.
% Sample $(\ket{\psi_P},\ell_P)\gets\mathsf{Gen}(1^\secparam)$ independently for $P\in\{0,1\}$.
% Write $\mathcal D_\secparam$ for the distribution of
% \[
%     \bigl((\ell_0,\ket{\psi_0}),(\ell_1,\ket{\psi_1})\bigr),
% \]
and let $\rho$ be the corresponding joint state of the classical labels and input registers.
% \Cref{alg:unclonable-reduction} supplies these generated states directly to the exchange.

For the analysis, consider virtually verifying each input with $\mathsf{Ver}(\cdot,\ell_\pty)$ and conditioning on both tests accepting.
Let $\rho_{\mathrm{valid}}$ be the resulting joint state, including the labels; each input in this ensemble is a valid pure state.
Since $\mathsf{Gen}(1^\secparam)$ may output a state that fails verification with probability $\eta(\secparam)$, 
correctness gives joint acceptance probability $p\geq1-2\eta(\secparam)$.
A purification of $\rho$ and its normalized accepting projection have overlap $\sqrt p$, so tracing out the purifying register gives
\begin{equation}
    \frac12\norm{\rho-\rho_{\mathrm{valid}}}_1
    \leq\sqrt{1-p}\leq\sqrt{2\eta(\secparam)}.
    \label{eq:unclonable-input-distance}
\end{equation}
% Auxiliary preparation from public inputs, protocol execution, and final verification cannot increase this trace distance.
Thus, we assume the reduction starts with valid inputs $\rho_{\mathrm{valid}}$, and
any event probability changes by at most $\sqrt{2\eta(\secparam)}$, which is negligible.

Reuse $\mathsf{Stop}(\pty,t)$, $(f_\pty,\sigma_\pty)$, and $p_\pty(t)$ from \cref{sec:impossibility-reduction-alternating}, now averaging over $\mathcal D_\secparam$ and execution randomness.
All simulations end at round $T$.
Write $d(t):=p_0(t)-p_1(t)$.
For a fixed cut $t$, the \emph{joint stopping experiment} is steps 2--3 of \cref{alg:unclonable-reduction} on inputs from $\mathcal D_\secparam$, before step 4; let $\delta_t:=\Pr[f_0\ne f_1]$ in this experiment.

If $f_0 = \acc$, $P_0$ should conceptually get a state in $S_{\ell_1}$,
and if $f_0 = \rej$, it should get a state in $S_{\ell_0}$.
The valid-state preservation in \cref{def:perfect-fail-stop-security} ensures that
this guarantee only fails with probability at most $\varepsilon_{\mathsf{val}}(\secparam)$.
Let $\mathsf{VerFail}_0$ be the event that $P_0$'s output is not in the correct subspace, and define $\mathsf{VerFail}_1$ analogously.
Together with the input distance bound in \cref{eq:unclonable-input-distance},
the actual generated inputs satisfy
\[
    \Pr[\mathsf{VerFail}_\pty=\rej]
    \leq\varepsilon_{\mathsf{val}}(\secparam)+\sqrt{2\eta(\secparam)}
    =\negl(\secparam).
\]
This total failure bound averages over the generated labels and inputs and the output flag; its negligible error may depend on the fixed adversary.
% This is a total error bound, averaged over the exchange flag.
% The preservation-error symbols used below denote the definition's bound for the respective fixed stopping adversaries.
% By the uniformity requirement in \cref{def:perfect-fail-stop-security}, each bound holds over all admitted public labels and valid pure inputs.
% The proof uses only this verification bound and completeness.

\begin{lemma}[Endpoint probabilities]
    \label{lem:unclonable-stopping-endpoints}
    For each $\pty\in\{0,1\}$,
    \[
        p_\pty(0)\leq\negl(\secparam),\qquad
        p_\pty(T)\geq1-\negl(\secparam).
    \]
\end{lemma}
\begin{proof}
    The proof is similar to that of \cref{lem:stopping-endpoints-alternating}, 
    but takes into account the negligible errors from completeness, valid-state preservation, and correctness.
    Completeness on valid inputs and \cref{eq:unclonable-input-distance} give
    $p_\pty(T)\geq1-\varepsilon_{\mathsf{cmp}}(\secparam)-\sqrt{2\eta(\secparam)}$.

    At cut $0$, the public label may reveal information about the absent input, so we use unclonability to bound acceptance.
    For the sake of contradiction, suppose $p_0(0)$ is non-negligible.
    An unclonable adversary receives $(\ell,\ket{\psi})$, sets $\ell_1:=\ell$, and retains the challenge register.
    It independently generates $P_0$'s labeled input and simulates $P_0$ and $\classicalTrust$ in $\mathsf{Stop}(0,0)$.
    Auxiliary preparation uses only public inputs, and all outgoing messages to $P_1$ are discarded, so this simulation does not consume the challenge register.
    If $P_0$ accepts, the adversary returns its output and the retained challenge; otherwise, it aborts.

    Before conditioning on $P_0$'s flag, its selected output test rejects with negligible probability by the verification bound above, and the retained challenge is rejected under $\ell_1$ with probability at most $\eta(\secparam)$ by correctness.
    On $P_0$'s acceptance, both tests use $\VerCircuit_1$.
    A union bound therefore gives this \qpt adversary winning probability at least $p_0(0)-\negl(\secparam)$, which is non-negligible by assumption.
    Thus, unclonability implies $p_0(0)\leq\negl(\secparam)$.
    Interchanging the parties gives the bound for $p_1(0)$.
\end{proof}

% \Hao{Notation $g$ should be removed.}

\begin{lemma}[Disagreement at a random cut]
    \label{lem:unclonable-random-cut}
    In the joint stopping experiment with $t$ chosen independently and uniformly from $\{0,\ldots,T\}$,
    \begin{equation}
        \Pr[f_0\ne f_1]
        =\frac{1}{T+1}\sum_{t=0}^{T}\delta_t
        \geq\frac{1}{T+1}-\negl(\secparam).
        \label{eq:unclonable-random-cut}
    \end{equation}
\end{lemma}
\begin{proof}
    By the same argument as \cref{lem:stopping-identities-alternating}, $p_0(r)=p_0(r-1)$ for odd $r$, and $p_1(r)=p_1(r-1)$ for even $r$.
    That argument uses only the communication schedule and no-signalling, so no exact-state guarantee is needed.
    Thus, by \cref{lem:unclonable-stopping-endpoints}, we have \[
    1-\negl(\secparam) \leq p_0(T)-p_0(0)
        =\sum_{\substack{1\le r\le T\\r\text{ even}}}
        \bigl(p_0(r)-p_0(r-1)\bigr).
    \]
    Recall that we define $d(r):=p_0(r)-p_1(r)$.
    For even $r$, $p_1(r)=p_1(r-1)$, so $d(r)-d(r-1)=p_0(r)-p_0(r-1)$.
    Combining these identities gives
    \begin{align}
        1-\negl(\secparam)
        \leq p_0(T)-p_0(0)
        =\sum_{\substack{1\leq r\leq T\\r\text{ is even}}}
            \bigl(d(r)-d(r-1)\bigr)
        \leq\sum_{t=0}^{T}\abs{d(t)}.
        \label{eq:unclonable-total-gap}
    \end{align}
    The last inequality uses that the pairs $(r-1,r)$ for even $r$ are disjoint.

    By the same marginal argument as in the proof of \cref{lem:impossibility-reduction-alternating}, each party's decision and quantum-output marginal in the joint experiment equals that in $\mathsf{Stop}(\pty,t)$, for every fixed pair of labels and inputs.
    This argument uses only classical TTP state copying and disjoint continuations, without exact-state resilience.
    Consequently, $\delta_t\geq\abs{p_0(t)-p_1(t)}=\abs{d(t)}$, as in that proof.
    Averaging over $t$ and applying \cref{eq:unclonable-total-gap} proves the claim.
\end{proof}

\begin{lemma}[Disagreement and successful verification]
    \label{lem:unclonable-double-validity}
    In the reduction experiment, it holds that
    \begin{equation}
        \Pr[f_0\ne f_1 \wedge \mathsf{VerFail}_0=\mathsf{VerFail}_1=\acc]
        \geq\frac{1}{T+1}-\negl(\secparam).
        \label{eq:unclonable-double-validity}
    \end{equation}
    % On this event, both outputs verify under the rejecting party's label.
\end{lemma}
\begin{proof}
    For each $\pty\in\{0,1\}$, consider a \qpt fail-stop adversary controlling $P_{\overline{\pty}}$ that samples a stopping cut before execution.
    By the argument in the proof of \cref{lem:unclonable-random-cut}, for every fixed cut $t$, the joint state of $P_\pty$'s decision and quantum-output registers in the joint stopping experiment equals its output state in $\mathsf{Stop}(\pty,t)$.
    Averaging over the sampled cut gives the stated agreement up to negligible sampling error.
    The verification bound therefore gives $\Pr[\mathsf{VerFail}_\pty=\rej]\leq\negl(\secparam)$ for $\pty\in\{0,1\}$.
    The two output tests act on disjoint registers and define a joint experiment even when the outputs are entangled.
    Applying the union bound before conditioning on disagreement,
    \[
        \Pr[f_0\ne f_1 \wedge \mathsf{VerFail}_0=\mathsf{VerFail}_1=\acc]
        \geq\Pr[f_0\ne f_1]-\Pr[\mathsf{VerFail}_0=\rej]-\Pr[\mathsf{VerFail}_1=\rej].
    \]
    \Cref{lem:unclonable-random-cut} gives the stated bound.
\end{proof}

\begin{proof}[Proof of \cref{thm:fair-exchange-impossible-unclonable}]
    Suppose such a secure protocol exists and consider \cref{alg:unclonable-reduction}.
    The adversary is \qpt: uniform cut sampling, auxiliary preparation, copying the TTP's classical memory, 
    and the polynomial number of simulated rounds are efficient.

    The challenge and the locally generated input are independent samples from $\mathsf{Gen}$.
    For either value of $j \in \{0,1\}$, their ordered labels and states have distribution $\mathcal D_\secparam$.
    The simulated parties and auxiliary preparation receive only their prescribed inputs, so $j$ is independent of the joint stopping experiment, including its output tests.
    Thus, on the event in \cref{lem:unclonable-double-validity}, $P_j$ is the rejecting party with probability $1/2$.
    In this case the adversary returns both outputs, and the challenger's tests are precisely those in that lemma, since $\ell_j=\ell$.
    Absorbing the negligible cut-sampling error gives
    \[
        \Pr[\cR_{\mathrm{uc}}\text{ wins}]
        \geq\frac{1}{2(T+1)}-\negl(\secparam).
    \]
    This is non-negligible because $T$ is polynomially bounded, contradicting \cref{def:unclonable-states}.
\end{proof}

\section{Formal Model for Quantum Fair Exchange}\label{sec:formal_model}

\cref{sec:impossibility} established lower bounds for a purely classical trusted party
by examining the honest party's output when the other party follows
the protocol and then stops sending messages.
We now formalize quantum fair exchange between two parties $P_0$ and $P_1$
with the assistance of a trusted third party $\trusted$ against arbitrary malicious
behavior.
A malicious party may submit a different input, retain quantum side
information, or deviate during verification and delivery.
The definition must therefore specify both the states delivered to
the parties and their correlations with the adversary's retained
information. 

\subsection{Inputs and Verification}
We will let all three parties receive the security parameter $1^\secparam$
and classical descriptions of two projective verification procedures
$\VerCircuit_0$ and $\VerCircuit_1$ as common input.
For each $b\in\{0,1\}$, $\VerCircuit_b$ verifies the input supplied
by $P_b$.
Initially, $P_b$ holds a quantum input register $I_b$ whose reduced
state is denoted by $\rho_b$.
The two input registers may be entangled with each other and with
the adversary's auxiliary workspace.

Let $\Pi_b$ be the accepting projector of $\VerCircuit_b$, and
let $S_b$ denote the subspace onto which $\Pi_b$ projects.
The procedure $\VerCircuit_b$ performs the measurement
$\{\Pi_b,I-\Pi_b\}$ and returns its outcome together with the
corresponding post-measurement state.
Specifically, write $\Pi_{b,\acc}:=\Pi_b$ and
$\Pi_{b,\rej}:=I-\Pi_b$.
On input $\rho$, outcome $f\in\{\acc,\rej\}$ occurs with
probability $p_f=\Tr(\Pi_{b,f}\rho)$ and, whenever $p_f>0$,
the returned state is
\[
    \sigma=\frac{\Pi_{b,f}\rho\Pi_{b,f}}{p_f}.
\]
We write $(f,\sigma)\gets\VerCircuit_b(\rho)$ for this operation.
We call an input to $\VerCircuit_b$ \emph{valid} if it is supported
on $S_b$.
Verification accepts a valid input with certainty and preserves
its correlations with the other input and the adversary's workspace.

At termination, each honest party $P_b$ outputs $(d_b,\sigma_b)$,
where $d_b\in\{\acc,\rej\}$ records acceptance or rejection of
the exchange and $\sigma_b$ is its quantum output state.
The exchange decision is distinct from the outcome of verifying
an individual input.
In particular, an input may pass verification even when the
exchange is rejected.
The ideal functionality below specifies which state is delivered
in each case.

We call the pair $(\VerCircuit_0,\VerCircuit_1)$ \emph{nontrivial} if $\dim(S_0),\dim(S_1)\geq2$.
This condition allows a qubit to be embedded in each accepting subspace, as required by the BB84 reduction in \cref{sec:impossibility-reduction-alternating}.
If either accepting subspace is one-dimensional, its verifier has a unique valid state, but this state need not be efficiently preparable.
The unclonable-state reduction in \cref{sec:impossible-unclonable-setting} imposes no such dimension restriction.

\subsection{Simulation-based security}
\label{sec:fair-exchange-def}

We give a stand-alone simulation-based definition of quantum fair
exchange by comparing a real protocol execution with an ideal
execution involving the functionality $\Ffair$ defined below.

\paragraph{Security setting.}
We consider static malicious corruption of at most one exchange
party: the adversary chooses which party to corrupt before the
execution begins.
The trusted party $\trusted$ remains honest throughout the execution.
For $h\in\{0,1\}$, let $P_h$ denote the honest party and let $\adv$
control $P_{1-h}$.
Security is required for both choices of $h$.
The corrupted party may deviate arbitrarily from the prescribed
protocol.

The execution starts from an arbitrary joint state
\[
    \rho_{I_0 I_1 E},
\]
where $I_0$ and $I_1$ are the parties' input registers and $E$ is
the adversary's auxiliary register.
The dimensions of $I_0$ and $I_1$ are determined by the public
verification procedures.
The honest party receives $I_h$, and the adversary receives
$I_{1-h}E$.
The security comparison includes the joint output of the honest
party and the adversary.

Security is required for every such joint state, including
entangled inputs and honest inputs that may fail verification.

\paragraph{Communication.}
All three parties communicate over private, authenticated
classical and quantum channels.
Communication proceeds in synchronous rounds.
In each round, $P_h$ and $\trusted$ first generate their outgoing
messages from their respective local states at the end of the
preceding round and send them.
The adversary is rushing: it receives the messages addressed
to $P_{1-h}$ in that round before choosing the corrupted party's
outgoing messages.
Messages sent during a round are delivered by the end of that round.

The adversary may send arbitrary messages on behalf of the
corrupted party or omit its messages.
It cannot read, modify, or suppress messages exchanged between
$P_h$ and $\trusted$.
The absence of an expected message is detected at the end of
the round.

\paragraph{Real world.}
In the real experiment, $P_h$ and $\trusted$ execute the protocol
$\Pi$, while $\adv$ controls $P_{1-h}$, starting from the joint
state $\rho_{I_0 I_1 E}$ specified above.
The protocol specifies a polynomial bound on the number of rounds,
determined by the security parameter and public parameters,
within which $P_h$ and $\trusted$ terminate for every input state
and adversarial strategy.

Let $O_h$ contain the honest party's decision $d_h$ and quantum
output state $\sigma_h$.
After the protocol execution, the adversary may apply an arbitrary
final quantum operation to its retained registers, and produce an output register $O_{\adv}$.
This output may include its remaining quantum workspace and
classical transcript.

We define
\[
    \REAL_{\Pi,\adv}^{h}
    \of{\secparam,\rho_{I_0 I_1 E}}
\]
to be the resulting joint state on $O_h O_{\adv}$.
All other registers, including the trusted party's private memory
and the honest party's remaining workspace, are traced out.

\paragraph{Ideal world.}
The ideal experiment starts from the same joint state
$\rho_{I_0 I_1 E}$.
The honest party $P_h$ forwards $I_h$ to $\Ffair$, while
a simulator $\Sim$ receives $I_{1-h}E$ and interacts with
$\Ffair$ through the corrupted party's interface.
The functionality specifies the desired exchange behavior
and performs the verification measurements itself.

\begin{figure}[h!]
\centering
\begin{mdframed}
\begin{center}
    \textbf{Ideal world of quantum fair exchange}
\end{center}

\noindent \textbf{Public parameters:}
The security parameter $1^\secparam$, verification procedures
$\VerCircuit_0,\VerCircuit_1$, and honest-party index $h$.

\begin{enumerate}
    \item The honest party $P_h$ sends its input register $I_h$
    to $\Ffair$.
    The functionality applies $\VerCircuit_h$ to $I_h$,
    records the verification outcome $f_h$, and retains
    the post-measurement register $J_h$.
    It keeps $f_h$ internal.

    \item The simulator $\Sim$ sends either $\abort$ or
    a quantum register $J_{1-h}$ to $\Ffair$.
    The submitted register has the input dimension prescribed
    by $\VerCircuit_{1-h}$ and may be entangled with other registers.
    The functionality treats a missing or malformed submission as $\abort$.

    If $\Sim$ sends $\abort$, $\Ffair$ sends $(\rej,J_h)$
    to $P_h$ and halts without sending an output to $\Sim$.
    Otherwise, the execution continues.

    \item The functionality $\Ffair$ applies
    $\VerCircuit_{1-h}$ to $J_{1-h}$, records the verification outcome $f_{1-h}$, and retains
    the post-measurement register under the same label $J_{1-h}$.

    \item If $f_h=f_{1-h}=\acc$, $\Ffair$ sends
    $(\acc,J_{1-h})$ to $P_h$ and $(\acc,J_h)$ to $\Sim$.
    Otherwise, $\Ffair$ sends $(\rej,J_h)$ to $P_h$
    and $(\rej,J_{1-h})$ to $\Sim$.
\end{enumerate}

All quantum transmissions transfer the indicated registers
together with their correlations with the remaining registers.
\end{mdframed}
\caption{Ideal-world execution of quantum fair exchange.}
\label{fig:main_functionality}
\end{figure}

The honest party outputs the decision and quantum state
received from $\Ffair$ in register $O_h$.
The simulator may apply an arbitrary final quantum operation
to its retained registers, including any output received from
$\Ffair$, and produces a register $O_{\adv}$ with the same
output interface as in the real experiment.

We define
\[
    \IDEAL_{\Sim}^{h}
    \of{\secparam,\rho_{I_0 I_1 E}}
\]
to be the resulting joint state on $O_h O_{\adv}$.
All other registers, including the functionality's internal
registers and the simulator's remaining workspace, are traced out.

\begin{definition}[Secure quantum fair exchange]
\label{dfn:secure-quantum-fair-exchange}
Let $\Pi$ be a quantum fair-exchange protocol with respect to
$(\VerCircuit_0,\VerCircuit_1)$ in the model described above.
We say that $\Pi$ is \emph{information-theoretically secure}
if the following conditions hold.

\begin{itemize}
    \item \textbf{Correctness.}
    % For every joint input state whose marginal $\rho_b$
    % is supported on $S_b$ for each $b\in\{0,1\}$, if all
    % parties follow $\Pi$, both exchange parties accept with overwhelming probability.
    % Their joint quantum output, is negligibly close to the state
    % obtained by delivering $I_0$ to $P_1$ and $I_1$ to $P_0$.
    There exists a negligible function $\varepsilon$ such that,
    for every initial joint state $\rho_{I_0 I_1 E}$, the following holds when all parties follow $\Pi$.
    Let $p_{\acc}$ be the probability that applying $\VerCircuit_0$ to $I_0$ and $\VerCircuit_1$ to $I_1$ yields $\acc$ for both.
    Then both parties accept with probability at least $p_{\acc}-\varepsilon(\secparam)$.
    Conditioned on acceptance, the joint state of the two quantum outputs and $E$
    equals the residual state of $\VerCircuit_0\otimes\VerCircuit_1$ applied to $\rho_{I_0 I_1 E}$, post-selected on both verifications accepting,
    with $P_0$ holding the residual of $I_1$ and $P_1$ holding the residual of $I_0$.
    
    % \Justin{Alt alt:
    % If
    % \[
    %     \Pr[\Ver_b(\rho_b) \text{ accepts}] = 1-\negl
    % \]
    % for both $b \in \{0,1\}$, then both exchange parties accept with overwhelming probability. Moreover, the joint quantum output in an accepting execution is the residual state of $\Ver_2(\rho_2) \otimes \Ver_1(\rho_1)$, post-selected on both verifications passing.
    % }

    \item \textbf{Simulation security.}
    For every $h\in\{0,1\}$ and every non-uniform quantum
    adversary $\adv$ controlling $P_{1-h}$, there exist
    a non-uniform quantum simulator $\Sim$ and a negligible
    function $\varepsilon$ such that, for every $\secparam$
    and every initial joint state
    $\rho=\rho_{I_0 I_1 E}$,
    \begin{equation}
    \label{eq:IT-secure}
        \frac12
        \norm{
            \REAL_{\Pi,\adv}^{h}\of{\secparam,\rho}
            -
            \IDEAL_{\Sim}^{h}\of{\secparam,\rho}
        }_1
        \leq \varepsilon(\secparam),
    \end{equation}
    where $\norm{\cdot}_1$ denotes the trace norm.
    The simulator's running time is polynomial in the
    adversary's running time, the security parameter,
    and the size of the public parameters.
    % The simulator and the error bound may depend on
    % $\adv$ and $h$, but must work for all initial joint states.
    \Hao{The polynomial-overhead requirement ensures that the information-theoretic notion implies this computational variant.}
\end{itemize}
\end{definition}

We say that $\Pi$ is \emph{computationally secure} if it
satisfies correctness and the following simulation
condition.
For every $h\in\{0,1\}$ and every non-uniform \qpt adversary
$\adv$, there exists a non-uniform \qpt simulator $\Sim$
such that, for every family of initial joint states
$\{\rho_\secparam\}_{\secparam\in\bbN}$ of the prescribed dimensions,
\[
    \set{
        \REAL_{\Pi,\adv}^{h}\of{\secparam,\rho_\secparam}
    }_{\secparam\in\bbN}
    \comp
    \set{
        \IDEAL_{\Sim}^{h}\of{\secparam,\rho_\secparam}
    }_{\secparam\in\bbN}.
\]
Computational indistinguishability is against non-uniform
\qpt distinguishers acting jointly on $O_h O_{\adv}$.

\section{Fair Exchange with a Trusted Party with Quantum Storage}
\label{sec:construction}

We now present the our fair exchange protocol.
\TODO{rewrite an actual preamble to provide a better overview.}
% The online phase has three stages.
% First, each party teleports its input into an encrypted $\QECC$ codeword held by the trusted party.
% Second, the parties evaluate the two public verification circuits while checking fresh traps after every gate.
% Finally, the trusted party releases the two post-verification states only if both circuits accept; otherwise, it returns each retained post-verification state to its original owner.
% Throughout these stages, the construction maintains a single encrypted copy of the logical state, with the $\trustQStorage$ releasing only the physical registers needed for the current round.
% A trap failure may be detected only after the current physical coordinate has been returned or measured, so the protocol does not rewind that coordinate.
% Instead, it changes the active role assignment for the remaining computation.
% Any disturbance to an already processed coordinate is handled by the QEC analysis.

\subsection{Trusted party with quantum storage}
\label{sec:trusted-quantum-storage}
In this section, we let the trusted party $\trusted$ be a classical trusted party with quantum storage, denoted $\trustQStorage$,
that performs classical computation and has access to quantum memory,
but performs no quantum computation.
It may receive quantum registers from either exchange party, retain them, and
send selected registers to either party in an order of its choosing.
Which registers it sends, in what order, and to whom may depend on
its classical state and on the classical messages it has received.
It performs no quantum state preparation, measurement, or other transformation
of the stored states.

$P_0$ and $P_1$ hold quantum input registers $I_0$ and $I_1$ of widths
$\ell_0$ and $\ell_1$, respectively.
These inputs may be jointly entangled with each other and with the adversary's workspace.
At most one exchange party is corrupted, corruption is static, and
$\trustQStorage$ is always honest.
All parties communicate over private, authenticated classical and quantum
channels in synchronous rounds.
A response to a request is due by the end of the round following the request,
and its absence is detected at that deadline.
Within a round, the \emph{rushing} adversary may choose its response after receiving every
message addressed to it in that round.

\paragraph{Resources available before the protocol starts.}
We assume that, before the protocol starts, $\trustQStorage$ already holds the
following prescribed logical inventory, trustedly prepared:
\begin{enumerate}
    \item One EPR pair
    \[
        \ket{\Phi^+}:=\frac{\ket{00}+\ket{11}}{\sqrt2}
    \]
    for every exchange-input qubit, with both halves encoded under $\QECC$.
    $\trustQStorage$ initially retains both encoded halves.

    \item Encoded workspace states and encoded copies of $\ket P=P\ket+$ and $\ket T=T\ket+$, as required by the public verification circuits.

    \item Fresh, independently Pauli-padded, unencoded $\ket0$ and $\ket+$ trap qubits for the gate-evaluation and measurement protocols, and independently Pauli-padded $\ket0$ replacement qubits for the missing-register rule.
\end{enumerate}
% The inventory size is polynomial in the security parameter and the public circuit sizes.
% Each resource is allocated to a single initialization, teleportation, circuit instruction, or trap test.
% The protocol accesses these resources by selecting the corresponding registers and updating their classical key records.

The construction below and its security analysis in \cref{sec:sim-proof} use this trusted inventory.

\paragraph{Registers and keys.}
Paulis are taken modulo global phase, so an $a$-qubit Pauli is $Q=X^xZ^z$ with $x,z\in\{0,1\}^a$.
We write $\OTP_Q(\rho):=Q\rho Q^\dagger$ and
$\mathsf{Enc}_{\QECC,Q}(\rho):=\OTP_Q\bigl(\QEnc^{\otimes\logicalwidth}\rho\,\QEnc^{\dagger\otimes\logicalwidth}\bigr)$
for the Pauli-padded encoding of an $\logicalwidth$-qubit state, where $Q\in\PauliGroupOf{\logicalwidth\codelength}$ is a physical pad.
Applying an isometry to a density operator denotes its induced channel.

We group the physical registers by coordinate: $\tilde\rho_i$ denotes the $\logicalwidth$-qubit register containing coordinate $i$ from every active block, and $\tilde\rho_{i,j}$ denotes its qubit on logical wire $j$.
These subscripts select registers, not reduced density operators; all operations preserve their correlations with the undisplayed registers.
We similarly write $Q=\bigotimes_i Q_i$, where $Q_i=\bigotimes_{j=1}^{\logicalwidth} Q_{i,j}$ and $Q_{i,j}=X^{x_{i,j}}Z^{z_{i,j}}$.
Grouping by logical blocks instead amounts only to reordering tensor factors.
For $\pi\in\Sym_k$, $\pi$ denotes the permutation of $k$ equal-sized quantum registers or the corresponding tuple of classical strings.
Fresh pads are sampled independently, and every resource is allocated at most once.

\begin{definition}[Identification and replacement]
\label{def:identification}
In any subprotocol of the fair-exchange construction, the $\trustQStorage$ \emph{identifies} a party as cheating if it permanently removes that party from further interaction and assigns all active roles for the remainder of the construction to the other party.
The first identification is final: subsequent failed checks do not change which party has been identified.
\end{definition}

\Needspace{26\baselineskip}
\subsection{Verification-circuit compilation}
\label{sec:verification-compilation}

Our protocol supports any verification circuit which has a polynomial-sized implementation in the universal gate set \(\set{X,Z,H,P,T,\CNOT}\). 
To implement such a circuit, our protocol first compiles it into an implementation using  a more limited gate set that is compatible with our protocol.
% which uses only 1) classically-controlled gates from the set $\set{X, Z, H, \CNOT}$, 2) computational basis measurements, and 3) magic states.
% 
% \begin{definition}[Supported verification circuit]
\label{def:supported-circuit}
% A supported verifier on \(n\) qubits has an exact implementation over \(\set{X,Z,H,P,T,\CNOT}\), with zero-initialized workspace, followed by computational-basis measurements of all non-output wires and classical processing.
The compiled circuit retains \(n\) quantum output qubits and implements the outcome-\(f\) map \(\rho\mapsto\Pi_f\rho\Pi_f\) from \cref{sec:formal_model}, including on inputs entangled with a reference.

The compiler produces a circuit on the input, zero-initialized workspace, and prescribed \(\ket P,\ket T\) auxiliary states.
It identifies the measurements introduced by compilation, which we call the \emph{added measurements}.
The compiled circuit consists of two types of instructions:
\begin{itemize}
    \item \textbf{Classically-Controlled Unitary instruction.} Apply a gate from \(\set{I,X,Z,H,\CNOT}\) to specified wires, controlled on a classical bit.\footnote{We use the Steane code, which implements each gate $G \in \{X, Z, H, \mathrm{CNOT}\}$ transversally: the logical gate $G$ is realized by applying $G$ to every physical qubit. We exclude the phase gate $P$ from our gate set because each trap must be one of $\ket{0}, \ket{1}, \ket{+}, \ket{-}$, and $P$ maps $\ket{\pm}$ outside this set. In contrast, every gate in $\{X, Z, H, \mathrm{CNOT}\}$ maps traps to traps. For example, $H$ swaps $\ket{0} \leftrightarrow \ket{+}$ and $\ket{1} \leftrightarrow \ket{-}$. For CNOT, this holds because corresponding traps in the two blocks are prepared in the same basis. Hence, $\trustQStorage$ can track the traps by updating its key classically, without touching the quantum state. See \cref{sec:evaluation}.}
    % A classical control may replace the gate by \(I\); each control is a Boolean function of preceding added measurement outcomes.
    \item \textbf{Measurement instruction.} Measure a specified wire in the computational basis, record its outcome, and remove that wire from subsequent instructions.
\end{itemize}
The circuit description fixes distinct wire labels, the initial and output wire orders, and every instruction's position and target wires, including slots whose controlled gate is \(I\).
Every non-output wire is measured.
The measurements other than the added measurements supply the original verifier's decision.
% \end{definition}

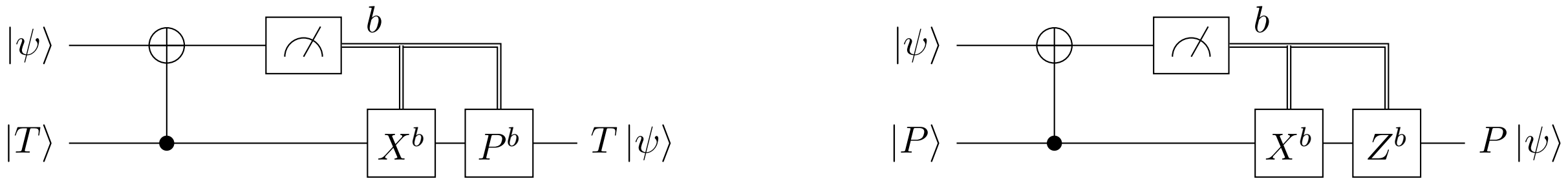
\begin{figure}[htbp]
    \centering
    \begin{minipage}{0.45\textwidth}
        \centering
        \begin{tikzpicture}[
            gate/.style={draw,fill=white,minimum size=1.8em,inner sep=2pt},
            meter/.style={draw,fill=white,minimum width=2em,minimum height=1.5em},
        ]
            \draw (0,1) -- (2.4,1);
            \draw (0,0) -- (5.2,0);
            \node[left] at (0,1) {$\ket{\psi}$};
            \node[left] at (0,0) {$\ket{T}$};
            \node[right] at (5.2,0) {$T\ket{\psi}$};
            % CNOT: control on M, target on D
            \filldraw (1,0) circle (2pt);
            \draw (1,0) -- (1,1.18);
            \draw (1,1) circle (0.18);
            \draw (0.82,1) -- (1.18,1);
            % measurement on D
            \node[meter] (m) at (2.4,1) {};
            \draw ([yshift=-0.3em]m.center) ++(-0.5em,0) arc (180:0:0.5em);
            \draw ([yshift=-0.3em]m.center) -- ++(0.45em,0.8em);
            % classical control
            \draw[double] (m.east) -- (4.4,1) -- (4.4,0.32);
            \draw[double] (3.4,1) -- (3.4,0.32);
            \node[gate] at (3.4,0) {$X^b$};
            \node[gate] at (4.4,0) {$P^b$};
            \node[above right] at (2.9,1) {$b$};
        \end{tikzpicture}
    \end{minipage}
    \hfill
    \begin{minipage}{0.45\textwidth}
        \centering
        \begin{tikzpicture}[
            gate/.style={draw,fill=white,minimum size=1.8em,inner sep=2pt},
            meter/.style={draw,fill=white,minimum width=2em,minimum height=1.5em},
        ]
            \draw (0,1) -- (2.4,1);
            \draw (0,0) -- (5.2,0);
            \node[left] at (0,1) {$\ket{\psi}$};
            \node[left] at (0,0) {$\ket{P}$};
            \node[right] at (5.2,0) {$P\ket{\psi}$};
            % CNOT: control on M, target on D
            \filldraw (1,0) circle (2pt);
            \draw (1,0) -- (1,1.18);
            \draw (1,1) circle (0.18);
            \draw (0.82,1) -- (1.18,1);
            % measurement on D
            \node[meter] (m) at (2.4,1) {};
            \draw ([yshift=-0.3em]m.center) ++(-0.5em,0) arc (180:0:0.5em);
            \draw ([yshift=-0.3em]m.center) -- ++(0.45em,0.8em);
            % classical control
            \draw[double] (m.east) -- (4.4,1) -- (4.4,0.32);
            \draw[double] (3.4,1) -- (3.4,0.32);
            \node[gate] at (3.4,0) {$X^b$};
            \node[gate] at (4.4,0) {$Z^b$};
            \node[above right] at (2.9,1) {$b$};
        \end{tikzpicture}
    \end{minipage}
    \caption{Realizing a $T$ gate from the magic state $\ket{T}$ (left) and a $P$ gate from the magic state $\ket{P}$ (right).
    The top wire is the data qubit $D$, which is measured, and the bottom wire is the magic-state register $M$, which carries the output.
    Double lines carry the classical measurement outcome $b$, and the corrections are applied only when $b=1$.}
    \label{fig:magic-state-injection}
\end{figure}

\begin{figure}[htbp]
    \centering
    \begin{tikzpicture}[
        line width=0.55pt,double distance=0.7pt,
        gate/.style={draw,fill=white,minimum width=2.2em,minimum height=2em,inner sep=3pt},
        meter/.style={draw,fill=white,minimum width=2em,minimum height=1.5em},
    ]
        \draw (0,2.4) -- (1.9,2.4);
        \draw (0,1.2) -- (8,1.2);
        \draw (0,0) -- (5.6,0);
        \node[left] at (0,2.4) {\(\ket\psi\)};
        \node[left] at (0,1.2) {\(\ket T\)};
        \node[left] at (0,0) {\(\ket P\)};
        \node[right] at (8,1.2) {\(T\ket\psi\)};
        % The first CNOT moves the data to the T-state wire.
        \filldraw (0.8,1.2) circle (2pt);
        \draw (0.8,1.2) -- (0.8,2.58);
        \draw (0.8,2.4) circle (0.18);
        \draw (0.62,2.4) -- (0.98,2.4);
        \node[meter] (mb) at (1.9,2.4) {};
        \draw ([yshift=-0.3em]mb.center) ++(-0.5em,0) arc (180:0:0.5em);
        \draw ([yshift=-0.3em]mb.center) -- ++(0.45em,0.8em);
        \node[gate] (xb) at (3,1.2) {\(X^b\)};
        % This two-wire gate has its control on the middle wire.
        \node[gate,minimum width=1.3cm,minimum height=1.8cm] (cb) at (4.4,0.6) {\(\CNOT^b\)};
        \node[meter] (mu) at (5.6,0) {};
        \draw ([yshift=-0.3em]mu.center) ++(-0.5em,0) arc (180:0:0.5em);
        \draw ([yshift=-0.3em]mu.center) -- ++(0.45em,0.8em);
        \node[gate] (zbu) at (7,1.2) {\(Z^{bu}\)};
        \draw[double] (mb.east) -- (7,2.4) -- (zbu.north);
        \draw[double] (3,2.4) -- (xb.north);
        \draw[double] (4.4,2.4) -- (cb.north);
        \node[above] at (2.5,2.4) {\(b\)};
        \draw[double] (mu.east) -- (7,0) -- (zbu.south);
        \node[below] at (6.3,0) {\(u\)};
        \draw[densely dotted,thick] (3.55,-0.5) rectangle (7.6,1.9);
    \end{tikzpicture}
    \caption{Complete \(T\)-gate implementation.
    Both measurements are in the computational basis.
    In \(\CNOT^b\), the middle wire controls the bottom wire when \(b=1\); when \(b=0\), the gate is \(I\) and the bottom wire is still measured.
    The dotted box implements the phase correction \(P^b\).}
    \label{fig:compiled-t-gate}
\end{figure}
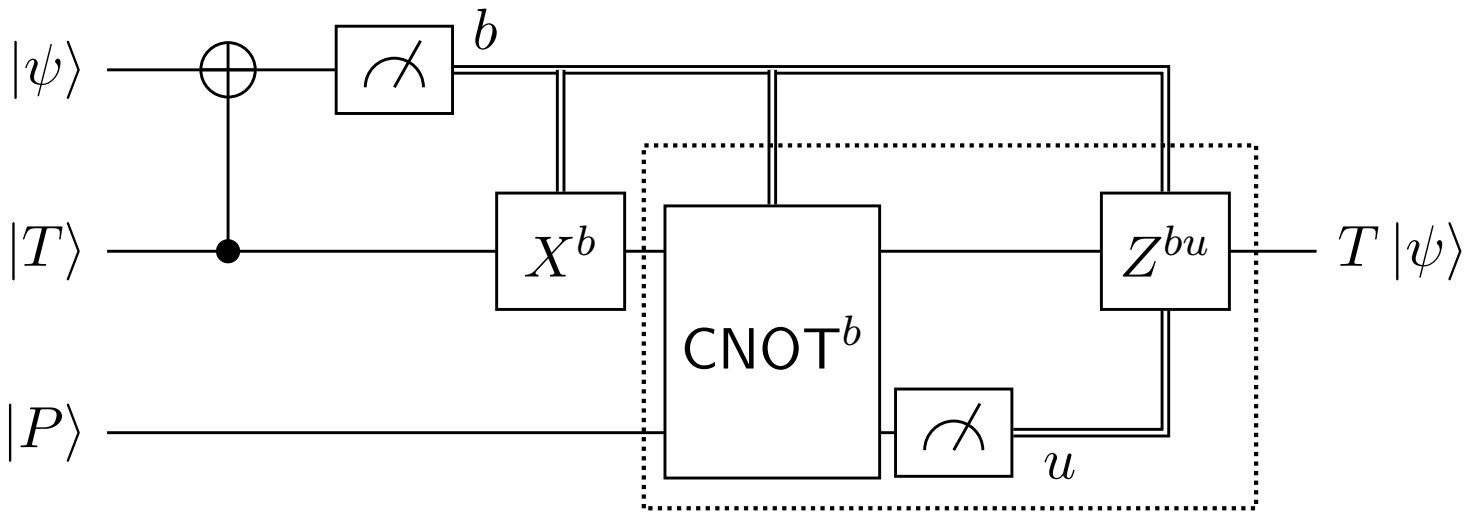

\paragraph{Compiler construction.}
Compile each \(P\) gate using the right-hand circuit of \cref{fig:magic-state-injection} and each \(T\) gate using \cref{fig:compiled-t-gate}.
Given one copy of $\ket{T}$, a $T$ gate on a data qubit $D$ can be realized using only a $\CNOT$ gate, a computational-basis measurement, and a classically controlled Clifford correction, following the gate-teleportation circuit of Gottesman and Chuang~\cite{GottesmanChuang99}; see also~\cite[Sec.~10.6.2]{nielsen-chuang}.
The $T$- and $P$-injection circuits are depicted in \cref{fig:magic-state-injection}.
Although $P$ is itself Clifford, the $P$ magic state lets us realize $P$ with only a $\CNOT$ gate and a Pauli correction, which is useful when the available Clifford interface is restricted.
In both circuits the measured bit $b$ is uniformly random and independent of the input, as the following lemma makes precise.

\begin{lemma}[Magic-state injection]
\label{lem:magic-state-injection}
Let $(G,\ket G,C)\in\{(T,\ket T,PX),(P,\ket P,ZX)\}$.
Let $\rho_{DZ}$ be any joint state of a data qubit $D$ and a reference
register $Z$, and initialize a qubit $M$ to $\ket G$.
Apply $\CNOT_{M\to D}$, measure $D$ in the computational basis with outcome
$b\in\{0,1\}$, and apply $C^b$ to $M$.
The output on $MZD$ is
\[
    (G_M\otimes I_Z)\rho_{MZ}(G_M^\dagger\otimes I_Z)
    \otimes\frac{I_D}{2},
\]
where $\rho_{MZ}$ is $\rho_{DZ}$ with $D$ relabelled as $M$.
Thus the circuit applies $G$ to the data, moves it to $M$, and leaves
in $D$ a uniform bit independent of the quantum output and $Z$.
\end{lemma}
\begin{proof}
Write $\ket G=(\ket0+\gamma\ket1)/\sqrt2$, where $\gamma=\omega$ for
$G=T$ and $\gamma=i$ for $G=P$.
The outcome-$b$ operator from $D$ to $M$, including the correction, is
\[
    K_b:=C^b(\bra b_D\otimes I_M)\CNOT_{M\to D}
    (I_D\otimes\ket G_M).
\]
Identifying the computational bases of $D$ and $M$ gives
\[
    K_0=\frac1{\sqrt2}\operatorname{diag}(1,\gamma)=\frac G{\sqrt2},
    \qquad
    K_1=\frac\gamma{\sqrt2}CX\operatorname{diag}(1,\gamma^{-1})
       =\frac{\gamma G}{\sqrt2}.
\]
The last equality follows from
$PX\,X\operatorname{diag}(1,\omega^{-1})=T$ and
$ZX\,X\operatorname{diag}(1,-i)=P$.
Consequently, each outcome has probability $1/2$ and induces the same
channel $G(\cdot)G^\dagger$, also on inputs entangled with $Z$.
Summing the two branches, with the measured register $D$ left in
$\ket b$, proves the claim.
The correction $ZX$ is equivalent to $XZ$ up to global phase.
\end{proof}

For the phase gates used in preprocessing, use the phase-correction portion of \cref{fig:compiled-t-gate} with its control fixed to \(1\), retaining the data wire.
For inverse phase gates, first write \(P^\dagger=ZP\).

\begin{lemma}[Uniformity of added measurement outcomes]
\label{lem:sim-injection}
Run a compiled verifier \(\VerCircuit_\pty\) on an arbitrary input \(\rho_I\) and its prescribed workspace and magic states \(\omega_\pty\).
Let \(r_\pty\) be the number of added measurements.
Record their outcomes in \(B\) and the decision in \(F\), and relabel the quantum output as \(I\).
The joint output factors as
\[
    \underbrace{\left(\frac{1}{2^{r_\pty}}
        \sum_{\mathbf b\in\{0,1\}^{r_\pty}}\dyad{\mathbf b}_B\right)}_{\text{independent uniform measurement bits}}
    \otimes
    \underbrace{\left(\sum_{f\in\{\acc,\rej\}}\dyad f_F\otimes\Pi_{\pty,f}\rho_I\Pi_{\pty,f}\right)}_{\text{verification decision and quantum output}}.
\]
The same identity holds jointly with any reference register, and all classical controls are functions of \(B\).
\end{lemma}
\begin{proof}
The phase-correction portion of \cref{fig:compiled-t-gate}, with control \(c\) and outcome \(u\), induces the data-wire operator
\[
    Z^{cu}(I\otimes\bra u)\CNOT_{D\to M}^{\,c}(I\otimes\ket P)
    =\frac{i^u}{\sqrt2}P^c.
\]
This follows by evaluating the two computational-basis projections.
The first CNOT, measurement \(b\), and \(X^b\) induce \(2^{-1/2}\omega^bP^{-b}T\), by the calculation in \cref{lem:magic-state-injection}.
Thus the complete \(T\) circuit has outcome-\((b,u)\) operator \(2^{-1}i^u\omega^bT\).
Each pair has probability \(1/4\) and applies \(T\), independently of the input and any reference.
Similarly, the \(P\) circuit has outcome-\(b\) operator \(2^{-1/2}i^bP\) by \cref{lem:magic-state-injection}.

For every fixed sequence of added measurement outcomes, composing these operators gives the uncompiled unitary times a phase and \(2^{-r_\pty/2}\).
Its final measurements and classical processing implement \(\rho\mapsto\Pi_{\pty,f}\rho\Pi_{\pty,f}\) by \cref{def:supported-circuit}.
Hence the added outcomes are uniform and independent of the decision and quantum output, also jointly with a reference.
The only classical controls introduced by compilation depend on these outcomes.
\end{proof}

\subsection{Input Encoding}
\label{sec:input-commitment}

The input-encoding subprotocol is the entry point of the construction: it moves the input of one party, the \emph{sender}, into the custody of $\trustQStorage$, where it is held as a $\QECC$-encoded codeword under a uniform Pauli pad whose key only $\trustQStorage$ knows.
It is run once with $P_0$ as the sender and once with $P_1$ as the sender.
The sender does not transmit the state directly.
Instead, $\trustQStorage$ supplies encoded EPR halves from the preprocessing resource, the sender teleports the input through them,
and $\trustQStorage$ absorbs the teleportation Pauli corrections into its retained keys.

% \Cref{lem:input-commitment} in \cref{sec:sim-proof} shows that this subprotocol perfectly realizes an ideal input-encoding functionality $\Fic$.
We use the QECC and Pauli-padded encoding conventions of \cref{def:qecc-conventions}.

The following protocol consumes the encoded EPR pairs supplied by the initial resource assumption.
The sender removes the encryption and encoding from the halves it receives, while $\trustQStorage$ retains the other halves and updates their Pauli keys classically.
The key update uses the physical representatives fixed in \cref{eq:encoded-pauli-representative}.

\begin{protocol}{Input encoding from preprocessed EPR pairs}
\label{algorithm:input-commitment}

\noindent\textbf{Inputs and resources:}
The sender holds an arbitrary $\numinputs$-qubit state $\rho$.
$\trustQStorage$ holds $\numinputs$ unused, independently prepared encoded EPR pairs.
For each $i\in[\numinputs]$, the pair occupies registers
$(\widetilde L_i,\widetilde R\loPh{i}{*})$ and has state\footnote{It is also possible to directly use a half-encoded EPR pair, instead of encoding both halves then require that the sender decode one half. We use a fully encoded EPR pair since it may be easier to prepare during preprocessing, and makes minimal difference in the proof.}
\[
    \left(
        F_i\otimes Q\loPhLa{i}{*}{\mathsf{init}}
    \right)
    (\QEnc\otimes\QEnc)\ket{\Phi^+}.
\]
% \Justin{Why prepare this instead of a half-encoded pair
% \[
% \left(
%         I\otimes Q\loPhLa{i}{*}{\mathsf{init}}
%     \right)
%     (I\otimes\QEnc)\ket{\Phi^+}?
% \]}
The pads $F_i,Q\loPhLa{i}{*}{\mathsf{init}}
\in\PauliGroupOf{\codelength}$ are independent and uniform, and $\trustQStorage$ holds their keys privately.
These resources are independent of the sender's input and all auxiliary registers.

\medskip
\noindent\textbf{Protocol:}
\begin{enumerate}
    \item \textbf{Supply the EPR halves.}
    $\trustQStorage$ sends
    $(\widetilde L_i,F_i)_{i\in[\numinputs]}$ to the sender.
    It retains
    $(\widetilde R\loPh{i}{*},
      Q\loPhLa{i}{*}{\mathsf{init}})_{i\in[\numinputs]}$.
    % The pairs are not allocated to any subsequent invocation.

    \item \textbf{Decode and teleport.}
    For each $i\in[\numinputs]$, the sender applies $F_i^\dagger$ to $\widetilde L_i$ and then applies $\QDec$, obtaining a qubit register $L_i$.
    It Bell-measures the $i$th input qubit together with $L_i$.
    Let $P_i\in\{I,X,Z,XZ\}$ denote the resulting teleportation Pauli.
    The sender sends $(P_i)_{i\in[\numinputs]}$ to $\trustQStorage$.
    At the response deadline, $\trustQStorage$ sets $P_i:=I$ for every missing label.

    \item \textbf{Update the retained keys.}
    For every $i\in[\numinputs]$, $\trustQStorage$ sets
    \[
        Q\loPhLa{i}{*}{0}
        :=
        Q\loPhLa{i}{*}{\mathsf{init}}\,\overline{P_i}.
    \]
    It returns
    \[
        \left(
            \left(\widetilde R\loPh{i}{*}\right)_{i\in[\numinputs]},
            \left(Q\loPhLa{i}{*}{0}\right)_{i\in[\numinputs]}
        \right)
    \]
    to the calling protocol, retaining custody of the quantum registers and their keys.
\end{enumerate}
\end{protocol}

% \begin{remark}
% At this layer, ``honestly formed'' means honestly error-correction encoded and Pauli encrypted.
% A fixed public QECC together with a Pauli one-time pad is not by itself a standalone quantum authentication code; integrity in the construction below is supplied by the trap-checked evaluation and the code's error correction.
% If an authenticated encoding is used instead, $\Fic$ has the same interface with $\mathsf{Enc}_{\QECC,Q}$ replaced by that encoding.
% \end{remark}

\subsection{Trap-Checked Delegated Evaluation}

\subsubsection{Trap-checked evaluation for Pauli, Hadamard, and CNOT gates}
\label{sec:evaluation}
$\trustQStorage$ cannot apply quantum operations directly, 
so the gate is delegated to one exchange party, the evaluator, while the other serves as checker.
Two deviations have to be controlled: the evaluator may corrupt what it is given, and the checker may misreport what it sees.

If we give the evaluator the whole ciphertext, it could discard it and leave nothing recoverable once it is caught.
Therefore, the gate is applied in $\codelength$ rounds instead, releasing one physical coordinate from every $\QECC$ codeword per round, so that the damage an undetected evaluator can do stays within the correction radius of $\QECC$.
In each round the released coordinate travels together with a $\ket0$-trap and a $\ket+$-trap, all Pauli-padded and randomly permuted.
The evaluator cannot tell data from trap, so it must apply the gate to all three registers, and any deviation that disturbs the data disturbs a trap with constant probability.

Because $\trustQStorage$ cannot measure the returned traps, the checker measures them.
To keep the checker honest, each returned trap is paired, in a secret order, with a fresh trap that never reached the evaluator.
$\trustQStorage$ knows what the fresh trap should yield, so a false report is caught.
If the fresh check trap fails, the checker is identified as cheating immediately.
Otherwise, if another trap fails, both the evaluator and the checker are suspected, and the suspicion counter of the evaluator is incremented.
The evaluator is only identified after $\secparam$ strikes,
since it is unlikely that $\secparam$ independent trap failures all come from the evaluator.
Throughout, $\trustQStorage$ only selects and orders stored qubits and updates Pauli keys classically.

For a Pauli $W=X^xZ^z$, we write $\mathrm{x}(W):=x$ and $\mathrm{z}(W):=z$.
The complete gate-evaluation protocol is given in \Cref{alg:eval-clifford}.

\begin{protocol}{Pauli, Hadamard, and CNOT evaluation $\PiGate$}
\label{alg:eval-clifford}

\noindent\textbf{Parties:}
Evaluator, checker, and trusted third party $\trustQStorage$.
Identification follows \cref{def:identification}.

\medskip
\noindent\textbf{Public parameters:}
Security parameter $1^\secparam$, logical width $\logicalwidth$, and a QECC as defined in \cref{def:construction-qecc}.
% For the gates supported below, every coordinate operation is either a tensor product of Pauli operators, a Hadamard gate $H_j$, or a gate $\CNOT_{c\to t}$, with identity on the remaining wires.

% Original interface note, resolved by def:construction-qecc.
% \Codex{The interface in \Cref{def:qecc-conventions} must additionally require every coordinate operation $G_i$ to be a Clifford.
% Otherwise $G_i^\dagger R_{0,i}G_i$ and $G_i^\dagger R_{+,i}G_i$ need not be Paulis, and the trap expectations and Pauli-key update below are not well defined.}

\medskip
\noindent\textbf{Inputs:}
\begin{itemize}
    \item $\trustQStorage$ holds an $\logicalwidth\codelength$-qubit register $\tilde\rho$ and its current pad
    \[
        Q=\bigotimes_{i=1}^{\codelength}Q_i,
        \qquad Q_i\in\PauliGroupOf{\logicalwidth}.
    \]
    In an honest execution, $\tilde\rho=\OTP_Q(\QEnc^{\otimes\logicalwidth}(\rho))$ for the current logical state $\rho$.

    \item A public logical gate $G\in\set{I,X,Z,H,\CNOT}$ on specified wires, padded with identity to the current logical width.
    % Write $\QTrans(G)=(G_1,\ldots,G_{\codelength})$.

    \item The evaluator's mutable suspicion counter $\counter$, supplied by the calling protocol and not reset by this subprotocol.
\end{itemize}

\medskip
\noindent\textbf{Preprocessed traps:}
$\trustQStorage$ holds a supply of single-qubit registers in states $F\ket0$ and $F\ket+$.
Each qubit has an independent uniform pad $F\in\PauliGroupOf{1}$, whose key and underlying basis state $\trustQStorage$ records privately.
% Every trap qubit is used at most once.
% Resource selection depends on the prescribed gate and wire positions, without inspecting the pad values.

\medskip
\noindent\textbf{Protocol:}
\begin{enumerate}
    \item For each physical coordinate $i\in[\codelength]$, perform the following steps.
    Write $U:=G_i$ and let $D$ be the $\logicalwidth$-qubit data register $\tilde\rho_i$.
    All temporary notation below is local to this iteration, and all fresh pads and permutations are mutually independent.

    \begin{enumerate}
        \item \textbf{Send to the evaluator.}
        $\trustQStorage$ assembles two fresh $\logicalwidth$-qubit trap registers from its preprocessed qubits:
        \[
            T_0=K_0\ket{0^{\logicalwidth}},
            \qquad
            T_+=K_+\ket{+^{\logicalwidth}},
        \]
        where $K_0,K_+\in\PauliGroupOf{\logicalwidth}$.

        It samples $\pi_E\sample\Sym_3$ and $R\sample\PauliGroupOf{3\logicalwidth}$, and sends the ordered registers $\pi_E(D,T_0,T_+)$ together with the classical description of $R$ to the evaluator.
        $\trustQStorage$ records the pad:
        \[
            R_D\otimes R_0\otimes R_+
            :=\pi_E^{-1}(R).
        \]

        \item \textbf{Evaluate and return.}
        The evaluator applies $U$ to each of the three registers, then applies $R$ in the transmitted order, and returns all three registers to $\trustQStorage$.
        $\trustQStorage$ undoes $\pi_E$ and denotes the returned data and trap registers by $D',T_0',T_+'$, respectively.

        \item \textbf{Assemble fresh checker traps.}
        $\trustQStorage$ prepares the trap registers $S_0,S_+$ along with their pads $F_0,F_+$, as follows.
            \begin{itemize}
                \item 
                 If $U$ is a Pauli or a CNOT, every qubit of $S_0$ is selected from the padded $\ket0$ supply, and every qubit of $S_+$ from the padded $\ket+$ supply.
                Thus
                \[
                    S_0=F_0\ket{0^{\logicalwidth}},
                    \qquad
                    S_+=F_+\ket{+^{\logicalwidth}}.
                \]
                \item 
                If $U=H_j$, $\trustQStorage$ exchanges these basis choices on wire $j$:
                $S_0$ uses a padded $\ket+$ on that wire, and $S_+$ uses a padded $\ket0$.
                All other wires use their original basis choices.
                Thus
                \[
                    S_0=F_0H_j\ket{0^{\logicalwidth}},
                    \qquad
                    S_+=F_+H_j\ket{+^{\logicalwidth}}.
                \]
                These registers are assembled only by selecting and ordering stored qubits; $\trustQStorage$ applies no quantum gate.
            \end{itemize}

        For $b\in\{0,+\}$, $\trustQStorage$ computes the effective key
        \[
            L_b:=
            \begin{cases}
                U^\dagger F_b,
                    & U\in\PauliGroupOf{\logicalwidth},\\
                U^\dagger F_bU,
                    & U=H_j
                      \text{ or }U=\CNOT_{c\to t}.
            \end{cases}
        \]
        Each $L_b$ is a uniform Pauli, and the assembled register satisfies
        \[
            S_b=UL_b\ket{b^{\logicalwidth}}
        \]
        up to global phase.
        For CNOT, this identity uses
        $U\ket{0^{\logicalwidth}}=\ket{0^{\logicalwidth}}$
        and
        $U\ket{+^{\logicalwidth}}=\ket{+^{\logicalwidth}}$.

        \item \textbf{Send to the checker.}
        $\trustQStorage$ samples $\pi_0,\pi_+\sample\Sym_2$ and sends the two ordered pairs
        \[
            \pi_0(T_0',S_0),
            \qquad
            \pi_+(T_+',S_+)
        \]
        to the checker.
        It keeps the pair permutations and all trap-pad keys private.

        \item \textbf{Measure and check.}
        The checker applies $U^\dagger$ to each register in both pairs.
        It measures the first pair in the computational basis and the second in the Hadamard basis, obtaining $2\logicalwidth$-bit strings $m_0,m_+$ in transmitted order.
        It sends both strings to $\trustQStorage$.

        $\trustQStorage$ computes
        \[
        \begin{aligned}
            (e_{0,E},e_{0,C})
            &:=\pi_0^{-1}(m_0)
            \oplus
            \bigl(\mathrm{x}(U^\dagger R_0UK_0),
                  \mathrm{x}(L_0)\bigr),\\
            (e_{+,E},e_{+,C})
            &:=\pi_+^{-1}(m_+)
            \oplus
            \bigl(\mathrm{z}(U^\dagger R_+UK_+),
                  \mathrm{z}(L_+)\bigr).
        \end{aligned}
        \]

        The components $e_{0,E},e_{+,E}$ test the returned evaluator traps.
        The components $e_{0,C},e_{+,C}$ test the fresh checker traps, which never passed through the evaluator.
        In an honest execution, applying $U^\dagger$ to the fresh traps gives $L_0\ket{0^{\logicalwidth}}$ and $L_+\ket{+^{\logicalwidth}}$, so their expected outcomes are exactly $\mathrm{x}(L_0)$ and $\mathrm{z}(L_+)$.
        % The independent pads and secret pair permutations conceal which register in each pair is fresh.

        If either $e_{0,C}$ or $e_{+,C}$ is nonzero, $\trustQStorage$ identifies the checker.
        Otherwise, if either $e_{0,E}$ or $e_{+,E}$ is nonzero, it increments $\counter$ and identifies the evaluator when $\counter\geq\secparam$.

        \item \textbf{Retain data and update the key.}
        $\trustQStorage$ retains $D'$ as the output register for coordinate $i$ and sets
        \[
            Q_i^{\mathsf{new}}
            :=R_DUQ_iU^\dagger.
        \]
        % Identification does not repeat the current coordinate; subsequent iterations use the updated role assignment.
    \end{enumerate}

    \item $\trustQStorage$ returns to the calling protocol the joint retained data register $\tilde\sigma$ and its pad
    \[
        Q^{\mathsf{new}}
        :=\bigotimes_{i=1}^{\codelength}Q_i^{\mathsf{new}}.
    \]
\end{enumerate}
\end{protocol}

\Codex{Proof update for the compact notation in \cref{alg:eval-clifford}.

At physical coordinate $i$, the correspondence with the expanded proof notation is
\[
\begin{aligned}
    U&=G_i,
    &K_0&=X^{x_i'}Z^{s_i'},
    &K_+&=X^{r_i'}Z^{z_i'},\\
    \pi_0&=\pi_{V_0,i},
    &L_0&=X^{x_i''}Z^{s_i''},
    &L_+&=X^{r_i''}Z^{z_i''},
    \qquad \pi_+=\pi_{V_+,i}.
\end{aligned}
\]
Sampling the four pads uniformly from the full Pauli group preserves the original joint distribution.
Moreover,
\[
\begin{aligned}
    \mathrm{x}(U^\dagger R_0 U K_0)
    &=u_{0,i}\oplus x_i',\\
    \mathrm{z}(U^\dagger R_+ U K_+)
    &=v_{+,i}\oplus z_i'.
\end{aligned}
\]
Since $\pi^{-1}(m\oplus\pi(a,b))=\pi^{-1}(m)\oplus(a,b)$, the revised error strings satisfy
\[
\begin{aligned}
    (e_{0,E},e_{0,C})
    &=\pi_{V_0,i}^{-1}(\delta_{0,i})
      =(t_{E,i},t_{C,i}),\\
    (e_{+,E},e_{+,C})
    &=\pi_{V_+,i}^{-1}(\delta_{+,i})
      =(u_{E,i},u_{C,i}).
\end{aligned}
\]
These identities hold for every reported outcome, including dishonest reports.
Thus the checker-action proof may retain $\delta_{0,i},\delta_{+,i}$ as intermediate proof variables.
The identification tests, counter updates, and data-key update are unchanged.

The pad-uniformity argument uses the requirement in \cref{def:construction-qecc} that every $G_i$ is Clifford.
Consequently, conjugation by $G_i$ bijectively relabels the Pauli group, as required by the existing key-space arguments.

To account for preprocessing, allocate independent trap resources for each invocation, coordinate, and possible gate choice.
Keep unused resources private, use each at most once, and select resources according to the prescribed gate without inspecting their pad values.
Conditioned on the execution history before a resource is selected, its pad remains uniform and independent of that history.
Preparing the selected resource immediately before use therefore gives the same joint state on the protocol registers and adversarial workspace as preparing it in advance.
The local proof arguments can use this deferred preparation.

If the pad-uniformity invariant includes the entire private inventory, initialize it with the unused trap registers and their effective Pauli pads as well.
For a checker trap $U L_b\ket{b^{\logicalwidth}}$, the effective pad is $U L_b U^\dagger$, acting on the fixed state $U\ket{b^{\logicalwidth}}$.
Unused resources remain independent factors until selected.
This accounts for the preparation schedule without changing the local twirling arguments or their bounds.
}

\subsubsection{Trap-checked measurement}
Each invocation of $\PiMeas$ implements a computational-basis measurement of one logical wire $j$, as specified by the current circuit instruction.
That wire is encoded in the $\codelength$ physical qubits $(\tilde\rho_{i,j})_{i\in[\codelength]}$.
The protocol measures all these qubits and classically decodes their corrected outcomes using $\QDecZ$.
Thus it consumes the entire codeword for wire $j$.
The other encoded wires remain with $\trustQStorage$ for subsequent circuit instructions; measuring them as well would change the prescribed computation.

As in $\PiGate$, $\trustQStorage$ releases one physical qubit at a time, hidden beside a fresh Pauli-padded $\ket0$ trap in a secret random order.
The evaluator measures both qubits in the computational basis and returns their outcomes.
$\trustQStorage$ corrects the outcomes using its retained pads, checks the trap, and records the data outcome.
A $\ket+$ trap is unnecessary: its computational-basis outcome would be uniformly random and hence could not be checked.
Since the reports are classical, $\trustQStorage$ checks them itself, so there is no checker role; the other party acts only if the evaluator is identified, taking over the remaining coordinates according to \cref{def:identification}.
After processing all coordinates, $\trustQStorage$ returns the decoded logical outcome together with the remaining encoded registers and their keys.
The protocol is given in \Cref{alg:meas}.

\begin{protocol}{Measure $\PiMeas$}
\label{alg:meas}

\noindent\textbf{Parties:}
Evaluator and trusted third party $\trustQStorage$.
Identification follows \cref{def:identification}.

\medskip
\noindent\textbf{Public parameters:}
Security parameter $1^\secparam$, logical width $\logicalwidth$, and a QECC as defined in \cref{def:construction-qecc}.

\medskip
\noindent\textbf{Inputs:}
\begin{itemize}
    \item $\trustQStorage$ holds an $\logicalwidth\codelength$-qubit register $\tilde\rho$ and its current pad
    \[
        Q=\bigotimes_{i=1}^{\codelength}Q_i,
        \qquad
        Q_i=\bigotimes_{h=1}^{\logicalwidth}Q_{i,h},
        \qquad Q_{i,h}\in\PauliGroupOf{1}.
    \]
    In an honest execution, $\tilde\rho=\OTP_Q(\QEnc^{\otimes\logicalwidth}(\rho))$ for the current logical state $\rho$.
    \item A public logical-wire index $j\in[\logicalwidth]$ to be measured in the computational basis.
\end{itemize}

\medskip
\noindent\textbf{Protocol:}
\begin{enumerate}
    \item For the specified logical wire $j$, iterate over all physical coordinates $i\in[\codelength]$.
    Let $D$ be the register containing the $i$-th physical qubit $\tilde\rho_{i,j}$ of that wire.
    All temporary notation below is local to this iteration.

    \begin{enumerate}
        \item \textbf{Send to the evaluator.}
        $\trustQStorage$ takes a fresh preprocessed trap qubit $T_0$ in state $K_0\ket0$, where $K_0\in\PauliGroupOf{1}$.
        It samples $\pi_E\sample\Sym_2$ and sends the ordered pair $\pi_E(D,T_0)$ to the evaluator.
        % It retains all other data qubits.

        \item \textbf{Measure.}
        The evaluator measures both qubits in the computational basis and sends the two-bit outcome string $m$ to $\trustQStorage$ in transmitted order.

        \item \textbf{Correct and check.}
        $\trustQStorage$ computes
        \[
            (y_i,e_0)
            :=\pi_E^{-1}(m)
            \oplus
            \bigl(\mathrm{x}(Q_{i,j}),\mathrm{x}(K_0)\bigr).
        \]
        The first component is the corrected data outcome; the second is the trap error bit.
        If $e_0\ne0$, $\trustQStorage$ identifies the evaluator.

        \item \textbf{Update the key.}
        $\trustQStorage$ removes the measured-wire factor from the current pad, leaving
        \[
            Q_i^{\setminus j}
            :=\bigotimes_{\substack{h\in[\logicalwidth]\\h\ne j}}Q_{i,h},
        \]
        with the remaining factors in their original order.
    \end{enumerate}

    \item \textbf{Decode and return.}
    $\trustQStorage$ computes
    \[
        y:=\QDecZ\bigl((y_i)_{i\in[\codelength]}\bigr),
        \qquad
        Q^{\setminus j}
        :=\bigotimes_{i=1}^{\codelength}Q_i^{\setminus j}.
    \]
    Let $\tilde\rho^{\setminus j}$ denote the joint retained register of $(\logicalwidth-1)\codelength$ qubits, with the remaining logical wires in their original relative order.
    $\trustQStorage$ returns $(y,\tilde\rho^{\setminus j},Q^{\setminus j})$ to the calling protocol.
\end{enumerate}
\end{protocol}

\paragraph{Missing responses.}
In \cref{alg:eval-clifford,alg:meas}, 
$\trustQStorage$ treats quantum responses as ordered lists of qubit slots of the prescribed length.
It discards excess slots and replaces missing slots with qubits drawn from the reserved supply of independently Pauli-padded $\ket0$ states.
Missing or malformed classical outcome strings are replaced by all-zero strings of the prescribed length.
These substitutions occur at the response deadline; late responses are ignored.
The protocol then continues with its prescribed checks and key updates.
Thus omissions are treated as arbitrary corruptions of the corresponding registers or reports and included in the fault accounting for the current physical coordinate.
\Hao{For missing response, can CTQS directly identity that party?}

\Codex{Proof update for the compact notation in \cref{alg:meas}.

At physical coordinate $i$, the notation correspondence is
\[
    K_0=T_{0,i}=X^{x_i'}Z^{s_i'},
    \qquad
    \pi_E=\pi_{E,i},
    \qquad
    m=\tilde m_i.
\]
Here $T_{0,i}$ denotes the trap pad in the expanded notation, whereas $T_0$ denotes the trap register in the revised protocol.

Writing $(\tilde y_i,\tilde c_i):=\pi_{E,i}^{-1}(\tilde m_i)$, the revised correction gives
\[
    y_i=\tilde y_i\oplus x_{i,j},
    \qquad
    e_0=\tilde c_i\oplus x_i'.
\]
Thus $e_0\ne0$ is exactly the original condition $\tilde c_i\ne x_i'$.
These identities hold for every reported two-bit string, including dishonest reports.
The decoded outcome, identification decision, retained quantum register, and remaining pad are unchanged.

In the uniform-pad argument of \cref{lem:sim-pad}, the message register $N$ consists of the protocol's data qubit $D$ and fresh trap $T_0$.
Their pads are $Q_{i,j}$ and $K_0$, respectively, so the message pad is
\[
    L=\pi_E(Q_{i,j}\otimes K_0).
\]
For fixed $\pi_E$, this is the same bijective relabelling of the data and trap pads as before.

For the measurement case of \cref{thm:sim-twirl-transfer}, write $\mathrm{x}(L)$ for the two-bit $X$ component of $L$.
The revised outcome correction satisfies
\[
    (y_i,e_0)
    =\pi_E^{-1}\bigl(m\oplus\mathrm{x}(L)\bigr).
\]
It is therefore the same measurement decryption followed by the inverse permutation.
The trap test and classical decoding remain common postprocessing in the two hybrids.

The preprocessing argument must retain the assumption that each $K_0$ is uniform over the full single-qubit Pauli group, independent of the inputs and other resource keys, and used only once.
Unused trap resources remain private until selected, so their preparation may be deferred until use in the analysis, as in the proof note for $\PiGate$.
}

\subsection{One-sided verification}
$\PiOne$ verifies one side of the exchange: it runs that side's public circuit on the ciphertext held by $\trustQStorage$ and returns a decision bit.
The sender $S$ owns the state under test, and the verifier $V$ is the counterparty.
Each unitary instruction goes through $\PiGate$ twice: $V$ evaluates the prescribed gate with $S$ checking, then $S$ evaluates the identity gate with $V$ checking.
The second pass only swaps the roles, so that both parties face trap tests as evaluator and, since at most one is corrupted, the honest pass re-encrypts each data coordinate before the corrupted party sees it again.
Strikes are recorded per party, in $\counter_S$ and $\counter_V$.
Measurements are delegated to $V$ through $\PiMeas$ without a second pass.
Only the classical controls are broadcast; all other measurement outcomes and the decision remain private to \(\trustQStorage\) until the final release decision.
% $\trustQStorage$ carries the ciphertext and key from one instruction to the next without ever decrypting, and releases nothing: 
The decision and the updated state go back to the calling protocol.

% The circuit assigns distinct labels to its initial wires and specifies their initial order and the order of its quantum outputs.
% Its instructions already specify which wire labels survive each measurement.
% All wires other than the designated quantum outputs are measured before the circuit terminates.

\begin{protocol}{One-sided verification $\PiOne$}
\label{alg:pi-circuit}

\noindent\textbf{Parties:}
Sender $S$, verifier $V$, and trusted third party $\trustQStorage$.
Identification follows \cref{def:identification}.

\medskip
\noindent\textbf{Public parameters:}
Security parameter $1^\secparam$, supported verification circuit $C$ as in \cref{def:supported-circuit},
and a QECC as defined in \cref{def:construction-qecc}.

\medskip
\noindent\textbf{Inputs:}
\begin{itemize}
    \item $\trustQStorage$ holds an $\logicalwidth_0\codelength$-qubit register $\tilde\rho_0$ and its current pad
    \[
        Q_0=\bigotimes_{i=1}^{\codelength}Q_{0,i},
        \qquad Q_{0,i}\in\PauliGroupOf{\logicalwidth_0}.
    \]
    In an honest execution,
    \[
        \tilde\rho_0
        =\OTP_{Q_0}
        \bigl(\QEnc^{\otimes\logicalwidth_0}(\rho_0)\bigr),
    \]
    where $\rho_0$ includes the input, prescribed workspace, and all $P$ and $T$ magic-state wires.

    \item $\trustQStorage$ holds sufficient fresh preprocessed traps for all invocations of $\PiGate$ and $\PiMeas$ in the expanded circuit.
\end{itemize}

\medskip
\noindent\textbf{Protocol:}
\begin{enumerate}
    \item \textbf{Initialize.}
    $\trustQStorage$ uses $(\tilde\rho_0,Q_0)$ as its current ciphertext and key $(\tilde\rho,Q)$ and sets $\logicalwidth:=\logicalwidth_0$.
    It records the ordered list $\mathcal W$ of current wire labels, initially in the order specified by $C$.
    It initializes $\counter_S=\counter_V=0$.
    %  and the classical registers of $C$.
    Any identification already in force remains in effect.

    \item \textbf{Evaluate the circuit.}
    Process each instruction in $C$ in order as follows.
    Before each subprotocol call, locate the named wires in $\mathcal W$ to obtain their current indices.
    Each call uses the current logical width $\logicalwidth$ and the current ciphertext and key $(\tilde\rho,Q)$.

    \begin{enumerate}
        \item \textbf{Unitary instruction.}
        For an unconditional gate $G$, set $G':=G$.
        For a gate $G$ controlled by a classical bit $b$ allowed by \cref{def:supported-circuit}, $\trustQStorage$ reads and broadcasts $b$, then sets $G':=I$ if $b=0$ and $G':=G$ if $b=1$.
        Pad $G'$ with identity on all other current wires.

        Perform the following calls in order, replacing $(\tilde\rho,Q)$ with the returned ciphertext and key after each call.
        \begin{enumerate}
            \item Run $\PiGate$ with $V$ as evaluator, $S$ as checker, gate $G'$, and counter $\counter_V$.
            \item Run $\PiGate$ with $S$ as evaluator, $V$ as checker, the identity gate, and counter $\counter_S$.
        \end{enumerate}
        Any identification during the first call applies to the second call and all subsequent instructions.
        % The width $\logicalwidth$ and wire list $\mathcal W$ are unchanged.

        \item \textbf{Measurement instruction.}
        Let $\ell$ be the label of the wire to be measured, let $j$ be its current position in $\mathcal W$, and let $b$ be the designated classical output register.
        Run $\PiMeas$ with $V$ as evaluator, ciphertext and key $(\tilde\rho,Q)$, and wire index $j$.

        Store the returned outcome in $b$ and replace $(\tilde\rho,Q)$ with the returned ciphertext and key.
        Delete $\ell$ from $\mathcal W$, preserving the relative order of the other labels, and set $\logicalwidth:=\logicalwidth-1$.
        Subsequent instructions use the surviving wire labels specified by the compiled circuit.
    \end{enumerate}

    \item \textbf{Record the verification outcome.}
    $\trustQStorage$ reads the designated decision bit $f\in\{\acc,\rej\}$.
    The outcome $f$ does not itself trigger identification.

    \item \textbf{Return the output.}
    The surviving wires are exactly the $\logicalwidth_{\mathsf{out}}$ quantum outputs specified by $C$.
    % $\trustQStorage$ reorders these registers and their pad factors into the prescribed quantum output order.
    % $\trustQStorage$ reorders the retained logical-wire registers into the prescribed output order and applies the same reordering to the corresponding Pauli-key factors.
    $\trustQStorage$ returns $(f,\tilde\rho,Q)$ internally to the calling protocol.
    % It retains the ciphertext and key until the calling protocol specifies their use or release.
    The ciphertext contains $\logicalwidth_{\mathsf{out}}\codelength$ qubits, so
    $Q\in\PauliGroupOf{\logicalwidth_{\mathsf{out}}\codelength}$.
\end{enumerate}
\end{protocol}

\subsection{Put Everything Together: Quantum Fair exchange}
The full exchange protocol, given in \Cref{alg:fair-exchange-rewrite}, composes the subprotocols above in three stages.
First, $P_0$ and $P_1$ each run input encoding, after which $\trustQStorage$ holds one Pauli-padded $\QECC$ encoding of each input under keys that only it knows.
Second, $\PiOne$ verifies $P_0$'s input with $P_1$ as verifier and then $P_1$'s input with $P_0$ as verifier; $\trustQStorage$ retains both decision bits and both post-verification ciphertexts.
Third, only after both verifications finish does $\trustQStorage$ release anything, following the rule of $\Ffair$: if both inputs are accepted, it swaps the ciphertexts; otherwise, it returns each ciphertext to its owner.
Every ciphertext is released together with its key, and the recipient decodes it locally.

\begin{protocol}{Fair exchange}
\label{alg:fair-exchange-rewrite}

\noindent\textbf{Parties:}
$P_0$, $P_1$, and trusted third party $\trustQStorage$.
Identification follows \cref{def:identification}.

\medskip
\noindent\textbf{Public parameters:}
Security parameter $1^\secparam$, input widths $\ell_0,\ell_1$, and a QECC as defined in \cref{def:construction-qecc}.

\medskip
\noindent\textbf{Inputs:}
\begin{itemize}
    \item $P_0$ holds an $\ell_0$-qubit input register $I_0$ and $P_1$ holds a $\ell_1$-qubit input register $I_1$.

    \item Public verification circuits $\VerCircuit_0,\VerCircuit_1$, already compiled in the supported form of \cref{def:supported-circuit}.
    For $\pty\in\{0,1\}$, let $\logicalwidth_{\pty,0}$ and $\logicalwidth_{\pty,\mathsf{out}}$ be the initial and quantum output widths of $\VerCircuit_\pty$.
    Let $g_\pty$ and $m_\pty$ count its unitary and measurement instructions.

    \item Public descriptions of input-independent auxiliary states $\omega_0,\omega_1$, including the workspace and magic states required by the circuits.
    Their widths are $\logicalwidth_{0,0}-\ell_0$ and $\logicalwidth_{1,0}-\ell_1$, respectively.
    $\trustQStorage$ holds their preprocessed, encoded states under independent uniform Pauli pads, together with the corresponding keys and the remaining preprocessing resources.
\end{itemize}

\medskip
\noindent\textbf{Protocol:}
\begin{enumerate}
    \item \textbf{Encode the inputs.}
    $P_0$ and then $P_1$, each as the sender, run the input encoding protocol (\cref{algorithm:input-commitment}) with $\trustQStorage$ on their respective input registers $I_0$ and $I_1$.
    % By \cref{lem:input-commitment}, this subprotocol exactly realizes the ideal interface $\Fic$.
    For each $\pty\in\{0,1\}$, $\trustQStorage$ obtains the encrypted input register and key
    \[
        (\tilde\rho_\pty^{\mathsf{in}},Q_\pty^{\mathsf{in}}).
    \]

    \item \textbf{Append the auxiliaries.}
    For each $\pty\in\{0,1\}$, $\trustQStorage$ appends the preprocessed, independently padded encoding of $\omega_\pty$ to $\tilde\rho_\pty^{\mathsf{in}}$.
    Denote the combined $\logicalwidth_{\pty,0}\codelength$-qubit register and its pad by
    \[
        (\tilde\rho_{\pty,0},Q_{\pty,0}).
    \]

    \item \textbf{Verify $P_0$'s input.}
    Run $\PiOne$ on $\VerCircuit_0$ with $P_0$ as sender, $P_1$ as verifier, and ciphertext and key $(\tilde\rho_{0,0},Q_{0,0})$.
    $\trustQStorage$ retains the returned triple
    \[
        (f_0,\tilde\rho_{0,\mathsf{out}},Q_{0,\mathsf{out}}).
    \]

    \item \textbf{Verify $P_1$'s input.}
    Regardless of $f_0$, run $\PiOne$ on $\VerCircuit_1$ with $P_1$ as sender, $P_0$ as verifier, and ciphertext and key $(\tilde\rho_{1,0},Q_{1,0})$.
    $\trustQStorage$ retains the returned triple
    \[
        (f_1,\tilde\rho_{1,\mathsf{out}},Q_{1,\mathsf{out}}).
    \]
    Any identification from the first invocation remains in effect during the second.

    \item \textbf{Release and decode.}
    After both verification invocations complete, $\trustQStorage$ releases the retained outputs as follows.
    \begin{enumerate}
        \item If neither party is identified and $f_0=f_1=\acc$,
        send $(\acc,\tilde\rho_{1,\mathsf{out}},Q_{1,\mathsf{out}})$ to $P_0$ and $(\acc,\tilde\rho_{0,\mathsf{out}},Q_{0,\mathsf{out}})$ to $P_1$.
        $P_0$ outputs $(\acc,\rho_{1,\mathsf{out}})$ and $P_1$ outputs $(\acc,\rho_{0,\mathsf{out}})$.

        \item If neither party is identified and at least one of $f_0,f_1$ equals $\rej$,
        send $(\rej,\tilde\rho_{0,\mathsf{out}},Q_{0,\mathsf{out}})$ to $P_0$ and $(\rej,\tilde\rho_{1,\mathsf{out}},Q_{1,\mathsf{out}})$ to $P_1$.
        $P_0$ outputs $(\rej,\rho_{0,\mathsf{out}})$ and $P_1$ outputs $(\rej,\rho_{1,\mathsf{out}})$.

        \item Otherwise, let $P_\pty$ be the party that has not been identified.
        Send $(\rej,\tilde\rho_{\pty,\mathsf{out}},Q_{\pty,\mathsf{out}})$ to $P_\pty$, which outputs $(\rej,\rho_{\pty,\mathsf{out}})$.
        The identified party receives no output.
    \end{enumerate}
	% \item \textbf{Release and decode.}
    % After both verification invocations complete, $\trustQStorage$ releases the retained outputs as follows.
    % \begin{enumerate}
    %     \item If neither party has been identified, send $(\tilde\rho_{1,\mathsf{out}},Q_{1,\mathsf{out}})$ to $P_0$ and $(\tilde\rho_{0,\mathsf{out}},Q_{0,\mathsf{out}})$ to $P_1$.
    %     $P_0$ outputs $(\acc,\rho_{1,\mathsf{out}})$ and $P_1$ outputs $(\acc,\rho_{0,\mathsf{out}})$.

    %     \item Otherwise, let $P$ be the party that has not been identified.
    %     Return $(\tilde\rho_{P,\mathsf{out}},Q_{P,\mathsf{out}})$ to $P$, which outputs $(\rej,\rho_{P,\mathsf{out}})$.
    % \end{enumerate}
    In each case, the recipient of $P_\pty$'s ciphertext computes the indicated output state locally:
    \[
        \rho_{\pty,\mathsf{out}}
        :=\QDec^{\otimes\logicalwidth_{\pty,\mathsf{out}}}
        \left(
            \OTP_{Q_{\pty,\mathsf{out}}}^{-1}
            (\tilde\rho_{\pty,\mathsf{out}})
        \right).
    \]
\end{enumerate}
\end{protocol}

\begin{lemma}[Perfect correctness]
\label{lem:sim-correctness}
Under the resource assumption of \cref{sec:trusted-quantum-storage}, \cref{alg:fair-exchange-rewrite} satisfies the perfect-correctness clause of \cref{dfn:secure-quantum-fair-exchange}.
\end{lemma}
\begin{proof}
By correctness of the building blocks, honest execution accepts and exchanges valid inputs exactly.
\end{proof}

\paragraph{Round bound and default outputs.}
The public round bound
\[
    T_{\mathsf{FE}}:=10+10\codelength(g_0+g_1+m_0+m_1)
\]
allows four rounds per physical-coordinate gate evaluation, two per physical-coordinate measurement, both input-encoding invocations, and final delivery.
After identification the same instruction slots are assigned to the remaining party.
Every honest party terminates by this bound.
If an honest party receives no final delivery because it was identified, it outputs $(\rej,\dyad{0^{n_\pty}})$ at that deadline, where $n_0=\ell_0$ and $n_1=\ell_1$.
This convention defines the real output even on false-identification branches; it does not assert that their probability is negligible.
\Hao{We should recall the readers what $\ell_0$ and $\ell_1$ are.}

\Codex{Proof update for the revised presentation of \cref{alg:fair-exchange-rewrite}.

The rewrite preserves the register and key names
$(\tilde\rho_\pty^{\mathsf{in}},Q_\pty^{\mathsf{in}})$,
$(\tilde\rho_{\pty,0},Q_{\pty,0})$, and
$(\tilde\rho_{\pty,\mathsf{out}},Q_{\pty,\mathsf{out}})$.
They denote, respectively, the encoded input, the input with encoded auxiliaries appended, and the retained output of one-sided verification.
The subscript $\pty$ always identifies the original input owner, not the eventual recipient.

The auxiliary-appending step is unchanged.
For an honestly encoded input, the proof may still use the marginal identity
\[
    \tilde\rho_{\pty,0}
    =
    \OTP_{Q_{\pty,0}}
    \bigl(\QEnc^{\otimes\logicalwidth_{\pty,0}}(\rho_\pty\otimes\omega_\pty)\bigr).
\]
For jointly entangled inputs, apply the corresponding local channels to the full joint state of the inputs and adversarial workspace.
The notation $\rho_0,\rho_1$ denotes marginals and does not assert that the inputs form a product state.

The two invocations of $\PiOne$ retain their original order and sender/verifier assignments.
Identification persists across both invocations, and release occurs only after both complete.
Thus the rewrite introduces no change to the verification schedule or the release condition.

The release map is unchanged: if neither party has been identified, $P_0$ receives $P_1$'s retained output and $P_1$ receives $P_0$'s.
Otherwise, only the unidentified party receives its own retained output.
The single decoding formula indexed by $\pty$ combines the previous three occurrences of the same local operation.
In particular, $\rho_{\pty,\mathsf{out}}$ denotes the decoded post-verification state; it need not equal the original input $\rho_\pty$.

For terminal hybrid arguments, retain the joint state of both output registers, their keys, the identification status, and the adversarial workspace.
Equality of these joint states is preserved by the same release map and subsequent recipient processing.
Equality of the output marginals alone is insufficient.
These are presentation and bookkeeping updates; the existing correctness argument uses the same encoding, verification, routing, and decoding operations.
}

\Codex{Update to the proof notes for \cref{alg:pi-circuit,alg:fair-exchange-rewrite}.
The earlier statements that $f=\rej$ identifies the sender and that the release condition and release map are unchanged are superseded by this revision.
Verification outcomes are now retained separately from the identification status.
The terminal joint state must include $f_0,f_1$ as well as both retained output registers, their keys, the identification status, and the adversarial workspace.
The final routing applies the revised release map to this joint state.
This is a change to the protocol's behavior, not merely a notational update.}

\section{Simulation Security of the Construction}
\label{sec:sim-proof}

This section proves that \cref{alg:fair-exchange-rewrite} satisfies simulation security.
% Perfect correctness is established in \cref{lem:sim-correctness}.
We begin by describing the simulator and then prove security through a sequence of hybrid experiments.

\label{sec:sim-overview}
\paragraph{Proof Overview.}
Fix an adversary $\adv$ corrupting $P_c$, and let $h:=1-c$.
The simulator plays the roles of $\trustQStorage$ and $P_h$ while running $\adv$ internally.
It first extracts the corrupted party's input during input encoding.
It then runs both verifications using halves of EPR pairs, retaining the other halves for teleportation at the end.
During verification, it applies the conjugate Clifford gates to the retained halves and keeps track of the re-encryptions.
For the intermediate measurements which determine the classically-controlled gates (see \cref{sec:verification-compilation}), it substitutes an independent uniform bit and computes the public controls from these bits.
The trap checks proceed as in the real protocol.

After both verifications, the simulator sends the extracted input to $\Ffair$, or sends $\abort$ if a party was identified.
In the former case, $\Ffair$ returns the decision and the state that the corrupted party should receive.
The simulator encodes this state and teleports it through the retained EPR halves for the appropriate verification.

To justify the simulator, we will move the teleportation to the final delivery one measurement at a time.
The difficulty is that decoding a measurement outcome requires the key determined by teleportation.
At each measurement, we first replace the decoded value by the corresponding value from a noiseless computation.
This allows us to delay teleportation past that measurement.

\begin{theorem}[Simulation security]
\label{thm:sim-security}
Under the model and trusted-resource assumptions of \cref{sec:trusted-quantum-storage}, and for a code satisfying \cref{def:construction-qecc}, the simulator of \cref{alg:sim-simulator} satisfies the simulation-security clause of \cref{dfn:secure-quantum-fair-exchange}.
\end{theorem}

\paragraph{Protocol notation.}
Within the \(\pty\)-verification, we use the construction's current ciphertext register and pad \((\tilde\rho,Q)\), initialized from \((\tilde\rho_{\pty,0},Q_{\pty,0})\).
Every inherited call receives this current pair; its returned ciphertext and key are used by the next call, as in \cref{alg:pi-circuit}.
The output registers and their key are retained as \((\tilde\rho_{\pty,\mathsf{out}},Q_{\pty,\mathsf{out}})\), as in \cref{alg:fair-exchange-rewrite}.
When a hybrid retains key factors for consumed wires, keep them unchanged with the retained blocks. In comparisons involving these blocks, \(Q\) includes their retained factors; only active-wire factors enter subsequent calls, and only output-wire factors enter \(Q_{\pty,\mathsf{out}}\).
In a delayed-teleportation hybrid, set \(Q_{\pty,0}:=I\) and follow the same key updates, omitting data-report corrections until teleportation.
Multiply the Bell outcome into the current key \(Q\), or into \(Q_{\pty,\mathsf{out}}\) if verification has finished, before using that key for correction or delivery.

\subsection{The simulator}
\label{sec:sim-simulator}

\begin{protocol}{Simulator $\Sim^{\adv}$ for a corrupted party $\adv$ playing the role of $P_c$}
\label{alg:sim-simulator}

The simulator receives the public parameters, the corrupted party's input $I_c$, and its auxiliary register $E$.
It runs $\adv$ on $I_cE$ and interacts with $\Ffair$ through the corrupted party's interface.
It simulates $\trustQStorage$ and $P_h$ in $\PiFair$ as follows, using the protocol's scheduling and default-message rules throughout.

\begin{enumerate}
    \item \textbf{Input Encoding.}
    Run the two input-encoding invocations in protocol order.
    The honest party's invocation sends no message to $\adv$.
    For the corrupted party's invocation, proceed as follows.
    \begin{enumerate}
        \item For each $i\in[\ell_c]$, prepare an EPR pair $(L_i,D_i)$ and sample an independent uniform $F_i\in\PauliGroupOf{\codelength}$.
        Apply $\QEnc$ and then $F_i$ to $L_i$, obtaining $\widetilde L_i$.
        Send $(\widetilde L_i,F_i)_{i\in[\ell_c]}$ to $\adv$ and retain $(D_i)_{i\in[\ell_c]}$.

        \item Receive the reported teleportation labels $P_i\in\{I,X,Z,XZ\}$.
        % At the response deadline, set $P_i:=I$ for each missing or malformed label.
        Apply $P_i^\dagger$ to each $D_i$.
        Denote their joint register by $D_c$ and retain it untouched until Step~3.
    \end{enumerate}
    For each $\pty\in\{0,1\}$, prepare $\logicalwidth_{\pty,0}\codelength$ EPR pairs in registers $(M_\pty,\tilde\rho_{\pty,0})$.
    Set $Q_{\pty,0}:=I$.

    \item \textbf{Verification.}
    Run $\PiOne$ first for $\VerCircuit_0$ and then for $\VerCircuit_1$, with ciphertext registers $\tilde\rho_{\pty,0}$ and initial key $Q_{\pty,0}$.
    Follow the real protocol, with the following changes.
    \begin{enumerate}
        \item At physical coordinate \(i\) of $\PiGate$, let $U$ be the prescribed Clifford after resolving its public controls, and let $R_D$ be the recorded data re-encryption Pauli.
        Apply $U^*$ to the corresponding qubits of $M_\pty$, where $U^*$ is the entrywise complex conjugate of $U$ in the computational basis.
        Use the protocol's data-key update
        \[
            Q_i^{\mathsf{new}}:=R_DUQ_iU^\dagger.
        \]
        Perform this update in the identity passes as well.

        \item In each invocation of $\PiMeas$, correct and check the trap reports as prescribed, but omit correction and decoding of the data reports.
        After all physical reports have been processed, use an independent uniform bit as the logical outcome if this is an added measurement specified by the compiler.
        Compute the public controls from these bits.
        For the other measurements, record no logical outcome.

        When the invocation removes the measured wire from $\tilde\rho$, discard the corresponding block of $M_\pty$ and remove its Pauli factors from $Q$.
        Keep the remaining blocks in the same wire order as in $\PiOne$.

        \item Omit the verification flags $f_0,f_1$.
    \end{enumerate}
    Complete both verifications with the prescribed role reassignment after identification.

    \item \textbf{Ideal Functionality Interaction.}
    If a party was identified, send $\abort$ to $\Ffair$ and proceed to Step~5.
    Otherwise, send $D_c$ to $\Ffair$ and receive $(d,J)$.

    \item \textbf{Delivery.}
    Set $\pty:=h$ if $d=\acc$, and $\pty:=c$ if $d=\rej$.
    Encode $J$ using $\QEnc^{\otimes\logicalwidth_{\pty,\mathsf{out}}}$ and teleport it by Bell-measuring the encoded register with $M_\pty$.
    Let $P$ be the resulting teleportation Pauli.
    Update the current key record by
    \[
        Q_{\pty,\mathsf{out}}\leftarrow Q_{\pty,\mathsf{out}}P,
    \]
    and send \((d,\tilde\rho_{\pty,\mathsf{out}},Q_{\pty,\mathsf{out}})\) to \(\adv\).

    \item \textbf{Output.}
    Run $\adv$'s final channel and output its register $O_{\adv}$.
    Discard the simulator's remaining registers.
\end{enumerate}
\end{protocol}

The simulator runs $\adv$ once and otherwise performs a polynomial number of operations in the security parameter and the public circuit sizes.
Next, we show indistinguishability of the real and ideal joint outputs through a sequence of hybrid experiments.
The first hybrid is the real execution, and the last is the ideal execution with the simulator above.

% \subsection{Security proof}
% \label{sec:sim-main}
% \label{sec:sim-hybrids}

% \begin{theorem}[Simulation security]
% \label{thm:sim-security}
% Under the model and trusted-resource assumptions of \cref{sec:trusted-quantum-storage}, and for a code satisfying \cref{def:construction-qecc}, the simulator of \cref{alg:sim-simulator} satisfies the simulation-security clause of \cref{dfn:secure-quantum-fair-exchange}.
% \end{theorem}

Fix an honest-party index \(h\in\{0,1\}\), an adversary \(\adv\) corrupting \(P_c\) with \(c=1-h\), and an arbitrary initial joint state \(\rho_{I_0I_1E}\).
Each hybrid \(\Hyb\) denotes the joint final state on \(O_hO_{\adv}\), after the adversary's final channel and with all other registers traced out.
Unless specified otherwise, each hybrid inherits all operations from its predecessor.

We set Hybrid 0 to be the real execution using our protocol \(\PiFair\) from \cref{alg:fair-exchange-rewrite}:
\begin{equation}
    \Hyb_0:=\REAL^{h}_{\PiFair,\adv}(\secparam,\rho).
    \label{eq:sim-h0-overview}
\end{equation}
% We use an equivalent ordering of the classical processing in each \(\PiMeas\) invocation: \(\trustQStorage\) postpones correction of the data reports until all physical reports for that logical measurement have arrived.
% The corrected data reports are used only by \(\QDecZ\) at the end of the invocation, and trap checks use their own pads, so this reordering preserves the joint output exactly.

\subsection{Hybrid Specifications}

We group the hybrids into two specifications for ease of comparison.
The first concerns input extraction and delayed teleportation; the second concerns ideal verification and release.
Hybrid 3 appears in both to connect the two groups.

Hybrids 1 and 2 expose the input during input encoding, before placing its encoding in the ciphertext register \(\tilde\rho_{\pty,0}\).
Hybrid 1 prepares this register by direct encoding and padding, while Hybrid 2 teleports the encoded input into it.
Hybrid 3 delays teleportation until after verification, in preparation for replacing the protocol's implementation of verification by ideal verification.

\Needspace{12\baselineskip}
% \Hao{My main question about the following algorithm is ``who is the subject of the algorithm?''
% The real world, ie, Hyb0, is written in the 3rd party perspective, describing how two exchange parties and CTQS operate. I expect that Hyb 1 is similar to that.}
\begin{algorithm}{Hybrids 1--3: Input Extraction and Delaying Dependence on the Input}
\label{alg:sim-initial-hybrids-updated}

\noindent\textbf{Input:}
The joint state \(\rho_{I_0I_1E}\), with \(\adv\) controlling \(P_c\) and holding \(I_cE\).
The experiment plays \(\trustQStorage\) and \(P_h\), following the protocol's scheduling, default-message rules, and role reassignment after identification.

\begin{enumerate}
    \item \textbf{Input encoding.}
    Extract \(D_c\) as in the Input Encoding phase of \cref{alg:sim-simulator}.
    Prepare
    \[
        \hat D_h:=\QEnc^{\otimes\logicalwidth_{h,0}}(I_h\otimes\omega_h),
        \qquad
        \hat D_c:=\QEnc^{\otimes\logicalwidth_{c,0}}(D_c\otimes\omega_c),
    \]
    where $\omega_h$ and $\omega_c$ are the auxiliary state for a verification circuit.
    For each \(\pty\in\{0,1\}\), proceed as follows.
    \begin{itemize}
        \item \hybridbranch{Hybrid 1.}
        Sample an independent uniform Pauli \(Q_{\pty,0}\), apply it to \(\hat D_\pty\), and rename the resulting ciphertext \(\tilde\rho_{\pty,0}\).
        Retain \(Q_{\pty,0}\) as its key.

        \item \hybridbranch{Hybrids 2 and 3.}
        Prepare \(\logicalwidth_{\pty,0}\codelength\) EPR pairs \((M_\pty,\tilde\rho_{\pty,0})\) and use \(\tilde\rho_{\pty,0}\) as the verification ciphertext.
        \begin{itemize}
            \item \hybridbranch{Hybrid 2.}
            Immediately teleport \(\hat D_\pty\) into \(\tilde\rho_{\pty,0}\) by Bell-measuring \((\hat D_\pty,M_\pty)\), and retain the teleportation Pauli as the ciphertext key \(Q_{\pty,0}\).
            For the honest input and prescribed auxiliaries, this is an equivalent preparation by \cref{eq:sim-teleport}.

            \item \hybridbranch{Hybrid 3.}
            Retain \(\hat D_\pty,M_\pty\) for teleportation after both verifications.
            Set \(Q_{\pty,0}:=I\).
        \end{itemize}
    \end{itemize}

    \item \textbf{Verification.}
    Run both compiled verifications through \(\PiOne\) in protocol order, with inputs \((\tilde\rho_{\pty,0},Q_{\pty,0})\), retaining all trap checks, counters, and identifications.

    \hybridbranch{Hybrids 1 and 2.}
    Follow \(\PiOne\), updating the full ciphertext key as prescribed; in Hybrid 2, this key already includes the teleportation Pauli.
    At each logical measurement, correct and decode the data reports and use the resulting value for the circuit's subsequent controls and verification flag.

    \hybridbranch{Hybrid 3.}
    The following steps describe the individual gate evaluations within each invocation of \(\PiOne\).
    \begin{itemize}
        \item \textbf{Unitary instructions.}
        At physical coordinate \(i\) of \(\PiGate\), let \(U\) be the prescribed Clifford with its public controls resolved and \(R_D\) the recorded data re-encryption Pauli.
        Apply \(U^*\) to the corresponding qubits of \(M_\pty\), apply \(U\) to the corresponding qubits of \(\hat D_\pty\), and update
        \[
            Q_i^{\mathsf{new}}:=R_DUQ_iU^\dagger.
        \]
        Include the identity passes.
        All gates act as the identity on previously consumed wires.

        \item \textbf{Measurement instructions.}
        Run \(\PiMeas\), processing all physical reports and defaults and checking the traps, but omit correction and decoding of data reports.
        After the reports have been processed, measure the corresponding block of \(\hat D_\pty\) in the computational basis and apply \(\QDecZ\) to its outcome string.
        Use this logical value for the circuit's subsequent controls and verification flag.
        Retain the measured block, its partner in \(M_\pty\), and the corresponding factors of \(Q\) for teleportation after both verifications.
    \end{itemize}
    Complete both verifications, including after identification.

    \hybridbranch{Hybrid 3.}
    After both verifications, for each \(\pty\in\{0,1\}\), teleport \(\hat D_\pty\) through \(M_\pty\) by Bell-measuring all blocks of \((\hat D_\pty,M_\pty)\).
    Discard the outcomes on consumed wires.
    Let \(P\) be the teleportation Pauli on the output blocks and set
    \[
        Q_{\pty,\mathsf{out}}\leftarrow Q_{\pty,\mathsf{out}} P.
    \]
\end{enumerate}
Continue with release, delivery, and output as in \cref{alg:fair-exchange-rewrite}.
\end{algorithm}

Hybrid 4 replaces the data-side computation by ideal verification and samples the added measurement outcomes independently.
Hybrid 5 gives the honest party its verified output directly, and Hybrid 6 replaces the false-identification branches by the ideal output rule.
We repeat Hybrid 3 below to make these changes easy to compare.

\Needspace{12\baselineskip}
\begin{algorithm}{Hybrids 3--6: Ideal Verification and Release}
\label{alg:sim-final-hybrids-updated}

\noindent\textbf{Input:}
The joint state \(\rho_{I_0I_1E}\), with \(\adv\) controlling \(P_c\) and holding \(I_cE\).
The experiment plays \(\trustQStorage\) and \(P_h\), following the protocol's scheduling, default-message rules, and role reassignment after identification.

\begin{enumerate}
    \item \textbf{Input encoding.}
    Extract \(D_c\) as in the Input Encoding phase of \cref{alg:sim-simulator}.
    Prepare the data-side registers as follows.
    \begin{itemize}
        \item \hybridbranch{Hybrid 3.}
        Append the prescribed auxiliaries \(\omega_h,\omega_c\) to \(I_h,D_c\), respectively, and encode each logical wire using \(\QEnc\), obtaining the registers \(\hat D_h,\hat D_c\).

        \item \hybridbranch{Hybrids 4, 5, and 6.}
        Apply the verification instruments of \cref{sec:formal_model} to obtain
        \[
            (f_h,J_h)\gets\VerCircuit_h(I_h),
            \qquad
            (f_c,J_c)\gets\VerCircuit_c(D_c).
        \]
        For each \(\pty\in\{0,1\}\), encode \(J_\pty\) blockwise using \(\QEnc\), obtaining only the output blocks \(\hat D_\pty\).
        Discard the instruments' unused workspace and measurement records, retaining the flags \(f_0,f_1\).
        Leave \(\hat D_0,\hat D_1\) untouched during verification.
    \end{itemize}
    For each \(\pty\in\{0,1\}\), prepare \(\logicalwidth_{\pty,0}\codelength\) EPR pairs \((M_\pty,\tilde\rho_{\pty,0})\) and use \(\tilde\rho_{\pty,0}\) as the verification ciphertext.
    Retain \(\hat D_\pty,M_\pty\) for release and set \(Q_{\pty,0}:=I\).

    \item \textbf{Verification.}
    Run both compiled verifications through \(\PiOne\) in protocol order, with inputs \((\tilde\rho_{\pty,0},Q_{\pty,0})\), retaining all trap checks, counters, and identifications.

    The following steps describe the individual gate evaluations within each invocation of \(\PiOne\).
    \begin{itemize}
        \item \textbf{Unitary instructions.}
        At physical coordinate \(i\) of \(\PiGate\), let \(U\) be the prescribed Clifford with its public controls resolved and \(R_D\) the recorded data re-encryption Pauli.
        Apply \(U^*\) to the corresponding qubits of \(M_\pty\) and update
        \[
            Q_i^{\mathsf{new}}:=R_DUQ_iU^\dagger.
        \]
        Include the identity passes.
        All gates act as the identity on previously consumed wires.

        \hybridbranch{Hybrid 3.}
        Also apply \(U\) to the corresponding qubits of \(\hat D_\pty\).

        \item \textbf{Measurement instructions.}
        Run \(\PiMeas\), processing all physical reports and defaults and checking the traps, but omit correction and decoding of data reports.
        After the reports have been processed, proceed as follows.
        \begin{itemize}
            \item \hybridbranch{Hybrid 3.}
            Measure the corresponding block of \(\hat D_\pty\) in the computational basis and apply \(\QDecZ\) to its outcome string.
            Use this logical value for the circuit's subsequent controls and verification flag.
            Retain the measured block, its partner in \(M_\pty\), and the corresponding factors of \(Q\) for teleportation at release.

            \item \hybridbranch{Hybrids 4, 5, and 6.}
            For an added measurement specified by the compiler, sample an independent uniform bit and compute public controls from these bits.
            Record no logical value at other measurements, and use the already computed \(f_\pty\) as the verification flag.
            When the invocation removes the wire from \(\tilde\rho\), discard its block of \(M_\pty\) and remove its factors from \(Q\).
            Keep surviving blocks in the circuit's wire order.
        \end{itemize}
    \end{itemize}
    Complete both verifications, including after identification.

    \item \textbf{Determine the release.}

    \hybridbranch{Hybrid 6, if \(P_h\) was identified.}
    Noiselessly decode \(\hat D_h\) to recover \(J_h\), set \(O_h:=(\rej,J_h)\), give \(\adv\) no final delivery, and proceed to the Output step.

    \hybridbranch{All other cases.}
    Determine the decision \(d\) and recipients from \((f_0,f_1)\) and the identification record according to \cref{alg:fair-exchange-rewrite}.
    Retain \(P_h\)'s prescribed default output if it was identified.

    \item \textbf{Delivery.}
    For each selected output of the \(\pty\)-verification, proceed as follows.
    \begin{itemize}
        \item \hybridbranch{Hybrids 5 and 6, recipient \(P_h\).}
        Noiselessly decode \(\hat D_\pty\) to recover \(J_\pty\), set \(O_h:=(d,J_\pty)\), and discard \((M_\pty,\tilde\rho_{\pty,\mathsf{out}})\) without teleportation or key computation.

        \item \hybridbranch{All other deliveries.}
        \begin{itemize}
            \item \hybridbranch{Hybrid 3.}
            Teleport \(\hat D_\pty\) through \(M_\pty\) by Bell-measuring all blocks of \((\hat D_\pty,M_\pty)\).
            Discard the outcomes on consumed wires.

            \item \hybridbranch{Hybrids 4, 5, and 6.}
            Teleport \(\hat D_\pty\) through the surviving \(M_\pty\) by Bell-measuring these registers.
        \end{itemize}
        Let \(P\) be the teleportation Pauli on the output blocks and set
        \[
            Q_{\pty,\mathsf{out}}\leftarrow Q_{\pty,\mathsf{out}} P.
        \]
        Deliver \((d,\tilde\rho_{\pty,\mathsf{out}},Q_{\pty,\mathsf{out}})\) to the recipient.

        \hybridbranch{Recipient \(P_h\).}
        Unpad with \(Q_{\pty,\mathsf{out}}\) and apply \(\QDec^{\otimes\logicalwidth_{\pty,\mathsf{out}}}\) to obtain the output state.
    \end{itemize}

    \item \textbf{Output.}
    Run \(\adv\)'s final channel and output the joint state on \(O_hO_{\adv}\).
    Discard all remaining registers, including those for unselected deliveries.
\end{enumerate}
\end{algorithm}

\subsection{\texorpdfstring{\(\Hyb_1\)}{Hyb1}: Input Extraction}
\label{sec:sim-h1}
\(\Hyb_1\) changes the two input-encoding invocations to directly expose the teleported inputs before encoding them.
\begin{itemize}
    \item For the honest sender, directly encode their input register \(I_h\) and pad each block with an independent uniform Pauli.
    \item For the corrupted sender, proceed as follows.
    \begin{enumerate}
        \item[(a)] For each \(i\in[\ell_c]\), prepare an EPR pair \((L_i,D_i)\) and sample an independent uniform \(F_i\in\PauliGroupOf{\codelength}\).
        Apply \(\QEnc\) and then \(F_i\) to \(L_i\), obtaining \(\widetilde L_i\).
        Send \((\widetilde L_i,F_i)_{i\in[\ell_c]}\) to \(\adv\) and retain \((D_i)_{i\in[\ell_c]}\).

        \item[(b)] Receive the reported teleportation labels \(P_i\in\{I,X,Z,XZ\}\).
        Apply \(P_i^\dagger\) to each \(D_i\).
        % Denote their joint register by \(D_c\).

        \item[(c)] \label{step:sim-hyb1-encoding}
        Encode each extracted data register $D_i$ using $\QEnc$ and a uniformly random Pauli $\left(Q\loPhLa{i}{*}{0}\right)_{i\in[\numinputs]}$ to obtain the register $\left(\widetilde R\loPh{i}{*}\right)_{i\in[\numinputs]}$.
    \end{enumerate}
\end{itemize}
The resulting encoded registers and keys are held by \(\trustQStorage\).
The rest of the protocol is continued as before.

\begin{lemma}
\label{lem:sim-h0-h1}
\label{lem:input-commitment}
\(\Hyb_0=\Hyb_1\).
\end{lemma}
\begin{proof}
Correctness of teleportation immediately implies equivalence for the honest party. For the corrupted sender, observe that all operations on register $\left(\widetilde R\loPh{i}{*}\right)_{i\in[\numinputs]}$ prior to the adversary sending its teleportation labels commute with the adversary's operations. In particular, its preparation encoding $\left(Q\loPhLa{i}{*}{\mathsf{init}}\right)_{i\in[\numinputs]} \circ \QEnc$ commutes.
By correctness of the QECC for transversal Cliffords,
\begin{align*}
    Q\loPhLa{i}{*}{\mathsf{init}} \circ \QEnc
    &=
    Q\loPhLa{i}{*}{\mathsf{init}} \left(\overline{P_i}\ \overline{P_i}^\dagger\right) \circ \QEnc
    \\
    &= \left(Q\loPhLa{i}{*}{\mathsf{init}} \overline{P_i}\right) \circ \left(\QEnc \circ P_i^\dagger\right)
    \\
    &=
    Q\loPhLa{i}{*}{0} \circ \left(\QEnc \circ P_i^\dagger\right)
\end{align*}
The first line is as in $\Hyb_0$ and the last line is exactly according to $\Hyb_1$.
Finally, $Q\loPhLa{i}{*}{0}$ is also distributed as a uniformly random Pauli since $Q\loPhLa{i}{*}{\mathsf{init}}$ is independent of $P_i$.

\end{proof}

\subsection{\texorpdfstring{\(\Hyb_2\)}{Hyb2}: immediate teleportation}
\label{sec:sim-h2}

\(\Hyb_2\) changes the input encoding step further by replacing the encoding step \ref{step:sim-hyb1-encoding} from $\Hyb_1$, which prepares registers $\left(\widetilde R\loPh{i}{*}\right)_{i\in[\numinputs]}$, with a teleportation. Specifically, input encoding works as follows for the corrupted sender:
\begin{enumerate}
    \item[(a)] For each \(i\in[\ell_c]\), prepare an EPR pair \((L_i,D_i)\) and sample an independent uniform \(F_i\in\PauliGroupOf{\codelength}\).
    Apply \(\QEnc\) and then \(F_i\) to \(L_i\), obtaining \(\widetilde L_i\).
    Send \((\widetilde L_i,F_i)_{i\in[\ell_c]}\) to \(\adv\) and retain \((D_i)_{i\in[\ell_c]}\).

    \item[(b)] Receive the reported teleportation labels \(P_i\in\{I,X,Z,XZ\}\).
    Apply \(P_i^\dagger\) to each \(D_i\).
    % Denote their joint register by \(D_c\).

    \item[(c)] \label{step:sim-hyb2-encoding} \hybridbranch{\textbf{(MODIFIED)}} Do the following.

    \begin{enumerate}
        \item Prepare $\logicalwidth_{c,0}\codelength$ EPR pairs in registers $(M\loPh{i}{*},\widetilde R\loPh{i}{*})_{\logicalwidth_{c,0}}$.
        \item Apply $\QEnc$ to the extracted data register. This expands each logical qubit in register $D_i$ into a series of physical qubits in register $D\loPh{i}{*}$.
        \item For each physical qubit $i\in [\logicalwidth_{c,0}\codelength]$, perform the sender half of teleportation from $D\loPh{i}{*}$ through $M\loPh{i}{*}$ (i.e. Bell measure registers $(D\loPh{i}{*}, M\loPh{i}{*})$). Let $Q\loPhLa{i}{*}{0}$ be the resulting teleportation corrections.
    \end{enumerate}

\end{enumerate}

\begin{lemma}
\label{lem:sim-h1-h2}
\(\Hyb_1=\Hyb_2\).
\end{lemma}
\begin{proof}
    The only difference between the two hybrids is the teleportation instead of directly sampling and applying $Q\loPhLa{i}{*}{0}$ to register $D\loPh{i}{*}$ and renaming it to $\widetilde R\loPh{i}{*}$.
    By teleportation correctness via Bell measurement (\cref{eq:sim-teleport}), the teleportation corrections $Q\loPhLa{i}{*}{0}$ are uniform, and conditioned on them the state of \(\widetilde R\loPh{*}{*}\) is
    \[
        Q\loPhLa{*}{*}{0} \bigl(\QEnc^{\otimes\logicalwidth_{c,0}}(\rho)\bigr).
    \]
    where $\rho$ was the extracted input state.
\end{proof}

\subsection{\texorpdfstring{\(\Hyb_3\)}{Hyb3}: delayed teleportation}
\label{sec:sim-h3}

\(\Hyb_3\) postpones the teleportation Bell measurements of \(\Hyb_2\) until release, after the \textbf{verification} step.
During verification, it obtains each logical measurement value by computing on and measuring the noiseless encoded inputs, instead of decoding the protocol's data reports.
% The trap checks and release rule remain as in \(\Hyb_2\).

For this transition, write \(\hat D_\pty\) for the unpadded encoded data, and \((M_\pty,\tilde\rho_{\pty,0})\) for the EPR pairs through which it is teleported.
These are the same initial ciphertext registers used in \(\Hyb_2\).
Use the same teleportation representation for the honest input and the prescribed auxiliaries \(\omega_\pty\); by \cref{eq:sim-teleport}, this is exactly their original preparation under independent uniform pads.
With this notation, \(\Hyb_3\) changes the following phases.
\begin{enumerate}
    \item \textbf{Input encoding.}
    Extract \(D_c\) as before.
    Append the prescribed auxiliaries \(\omega_h,\omega_c\) to \(I_h,D_c\), respectively, and encode each logical wire using \(\QEnc\), obtaining \(\hat D_h,\hat D_c\).
    For each \(\pty\in\{0,1\}\), prepare \(\logicalwidth_{\pty,0}\codelength\) EPR pairs \((M_\pty,\tilde\rho_{\pty,0})\), but omit the immediate Bell measurement.
    Retain \(\hat D_\pty,M_\pty\) privately, use \(\tilde\rho_{\pty,0}\) as the verification ciphertext, and initialize \(Q_{\pty,0}=I\).

    \item \textbf{Verification.}
    Run the two verifications in protocol order, with the following changes.
    Here \(\pty\) denotes the input being verified.
    \begin{enumerate}
        \item \textbf{Unitary instructions.}
        Run \(\PiGate\) as usual.
        At physical coordinate \(i\), apply the prescribed \(U\in\set{I,X,Z,H,\CNOT}\) to the corresponding qubits of \(\hat D_\pty\) and its complex conjugate \(U^*\) to those of \(M_\pty\).
        Record the data re-encryption \(R_D\) by updating
        \[
            Q_i^{\mathsf{new}}:=R_DUQ_iU^\dagger.
        \]

        \item \textbf{Measurement instructions.}
        Run \(\PiMeas\), processing all physical reports and checking the traps as before, but omit correction and decoding of the data reports.
        Instead, measure the corresponding block of \(\hat D_\pty\) in the computational basis and apply \(\QDecZ\) to its outcome string.
        Use this logical value for the circuit's subsequent controls and verification flag.
        Retain the measured block and its partner in \(M_\pty\) for the final teleportation Bell measurement; subsequent unitary instructions act only on surviving wires.
    \end{enumerate}

    \item \textbf{Release.}
    Determine the decision and recipients as in \(\Hyb_2\), using the resulting flags and identification record.
    For each selected delivery, teleport by Bell-measuring \((\hat D_\pty,M_\pty)\), discard the outcomes on consumed wires, and let \(P\) denote the outcome on the output blocks.
    Deliver the ciphertext \(\tilde\rho_{\pty,\mathsf{out}}\) with key
    \[
        Q_{\pty,\mathsf{out}}\leftarrow Q_{\pty,\mathsf{out}}P.
    \]
    The recipient proceeds as before.
    Discard the registers for any unselected delivery.
\end{enumerate}
The private register \(\hat D_\pty\) is the \emph{data side}: it undergoes the noiseless compiled verification.
In \(\Hyb_4\), only this computation will be replaced by the ideal verification instrument and independent uniform outcomes for the added measurements.

\paragraph{Intermediate experiments.}

We connect \(\Hyb_2\) to \(\Hyb_3\) through the intermediate hybrids \(\Hyb'_{\pty,k}\) and \(\Hyb_{\pty,k}\), postponing teleportation first for input \(0\) and then for input \(1\).
Let \(m_\pty\) be the number of measurement instructions in \(\VerCircuit_\pty\).
For \(k=1,\ldots,m_\pty\), we pass through \(\Hyb_{\pty,k-1}\to\Hyb'_{\pty,k}\to\Hyb_{\pty,k}\), then finish with \(\Hyb_{\pty,m_\pty+1}\).
We start from \(\Hyb_{0,0}:=\Hyb_2\) and, after finishing the \(0\)-verification, set \(\Hyb_{1,0}:=\Hyb_{0,m_0+1}\).

For \(k\in[m_\pty]\), \(\Hyb'_{\pty,k}\) and \(\Hyb_{\pty,k}\) both teleport at the \(k\)th measurement and use noiseless values for the first \(k-1\) measurements.
They differ only at measurement \(k\): \(\Hyb'_{\pty,k}\) uses the decoded protocol reports, whereas \(\Hyb_{\pty,k}\) measures the data side directly.
Only the input encoding and verification of input \(\pty\) are changed from \(\Hyb_{\pty,0}\).

\textbf{Shared input encoding.}
Prepare \(\hat D_\pty\) and the EPR pairs \((M_\pty,\tilde\rho_{\pty,0})\) as in \(\Hyb_2\), but keep \(\hat D_\pty,M_\pty\) private and defer the teleportation Bell measurement.
Use \(\tilde\rho_{\pty,0}\) as the verification ciphertext and initialize \(Q_{\pty,0}=I\) as the protocol's initial key record.

\begin{enumerate}
    \item \textbf{Before measurement \(k\): follow \(\Hyb_3\).}

    \emph{Unitary instructions.}
    Run \(\PiGate\) as usual.
    At physical coordinate \(i\), mirror the prescribed \(U\in\set{I,X,Z,H,\CNOT}\) by applying \(U\) to the corresponding qubits of \(\hat D_\pty\) and \(U^*\) to those of \(M_\pty\).
    Record the data re-encryption \(R_D\) by updating
    \[
        Q_i^{\mathsf{new}}:=R_DUQ_iU^\dagger.
    \]

    \emph{Measurement instructions.}
    Run \(\PiMeas\) and check the traps as usual, but omit correction and decoding of the data reports.
    Instead, measure the corresponding block of \(\hat D_\pty\) in the computational basis and use \(\QDecZ\) of its outcome string.
    Retain the measured block, its partner in \(M_\pty\), and its key factors on their original wire labels for teleportation.
    Subsequent unitary instructions act only on surviving wires.

    \item \textbf{At measurement \(k\): choose the value and teleport.}
    Run the \(\PiMeas\) instruction through collection of the physical reports and the trap checks.
    Let \(j_k\) be the wire measured by this instruction.
    Then perform the appropriate branch:
    \begin{itemize}
        \item \textbf{\(\Hyb'_{\pty,k}\): teleport first, then use the reports.}
        Teleport by Bell-measuring \((\hat D_\pty,M_\pty)\), obtaining \(P\), and set \(Q\leftarrow Q P\).
        Correct the data reports using the \(X\) component of \(Q|_{j_k}\), decode them to obtain \(y_k\), and record \(y_k\) as the circuit's \(k\)th measurement outcome.

        \item \textbf{\(\Hyb_{\pty,k}\): measure the data side first, then teleport.}
        Measure block \(j_k\) of \(\hat D_\pty\) in the computational basis, obtaining \(w_k\), and set \(d_k:=\QDecZ(w_k)\).
        Teleport by Bell-measuring \((\hat D_\pty,M_\pty)\), obtaining \(P\), and set \(Q\leftarrow Q P\).
        Record \(d_k\) as the circuit's \(k\)th measurement outcome, omitting correction and decoding of the data reports.
    \end{itemize}
    Subsequent classical controls and the verification flag are computed from the recorded outcomes as in \(\VerCircuit_\pty\).
    After either branch, discard the key factors on all consumed wires, including \(j_k\).

    \item \textbf{After measurement \(k\): follow \(\Hyb_{\pty,0}\).}
    Continue with the remaining key.
    For each \emph{unitary instruction}, run \(\PiGate\) without further mirroring.
    For each \emph{measurement instruction}, run \(\PiMeas\) and use the corrected and decoded protocol reports.
    Release proceeds as in \(\Hyb_{\pty,0}\).
\end{enumerate}

\(\Hyb_{\pty,m_\pty+1}\) uses the same input encoding but follows \(\Hyb_3\) throughout verification, teleporting only at release.
This gives the endpoint \(\Hyb_{1,m_1+1}=\Hyb_3\).
Bell measurements for unselected deliveries have unused outcomes, so omitting them is exactly discarding their registers.

For the proofs below, write \(\tau_{\pty,k}\) for the time just after the \(k\)th physical reports and trap checks, before either branch of step~2.
Set \(\tau_{\pty,0}\) to input encoding and \(\tau_{\pty,m_\pty+1}\) to release, before any delivery.
Use the same current-key variable \(Q\) in both experiments; their values may differ until the teleportation update has been performed.
The next two lemmas justify the transitions \(\Hyb_{\pty,k-1}=\Hyb'_{\pty,k}\) and \(\Hyb'_{\pty,k}\approx\Hyb_{\pty,k}\), respectively.

\begin{lemma}
\label{lem:sim-delay}
For every \(\pty\in\{0,1\}\) and measurement index \(k\in[m_\pty]\),
\[
    \Hyb_{\pty,k-1}=\Hyb'_{\pty,k}.
\]
The final move, from the last measurement to release, satisfies
\[
    \Hyb_{\pty,m_\pty}=\Hyb_{\pty,m_\pty+1}.
\]
\end{lemma}
\begin{proof}
For each \(k\in[m_\pty+1]\), move the Bell measurement from \(\tau_{\pty,k-1}\) to \(\tau_{\pty,k}\).
For \(k\leq m_\pty\), this compares \(\Hyb_{\pty,k-1}\) with \(\Hyb'_{\pty,k}\).
The last move compares \(\Hyb_{\pty,m_\pty}\) with \(\Hyb_{\pty,m_\pty+1}\).
We can postpone the Bell measurement because the intervening interaction does not yet need its outcome.
No data report requires correction before the later time, and trap checks use their own pads.
Only the key updates depend on the Bell outcome, so it remains to show that delaying it gives the same updated key.
The data side undergoes only Clifford gates during this interval, allowing us to use Bell covariance for this calculation.

Let \(W\) be the product of the prescribed coordinate Cliffords between these times, with their public controls resolved.
In the next display, \(Q\) is the record in the later-teleportation experiment, immediately before its Bell measurement.
Starting with an early Bell outcome \(P\), the protocol's key updates instead give
\[
    QWPW^\dagger
\]
at the later time, including the factors needed to correct pending reports.
Bell covariance (\cref{lem:sim-bell-covariance}) moves the key conjugation \(P\mapsto WPW^\dagger\) to the input side of teleportation: apply \(W\) to the data register \(\hat D_\pty\) and \(W^*\) to the EPR half \(M_\pty\) before the Bell measurement.
These are exactly the mirrored gates in the later-teleportation experiment, so its Bell outcome is \(P'=WPW^\dagger\).
The resulting key \(QP'\) is therefore the same as the key updated after early teleportation.
This identifies the joint state and key used by the continuation, including the pending report corrections.
\end{proof}

\begin{lemma}
\label{lem:sim-decode-step}
For every \(\pty\in\{0,1\}\) and \(k\in[m_\pty]\),
\[
    \frac12\left\|\Hyb'_{\pty,k}-\Hyb_{\pty,k}\right\|_1
    \leq e^{-2\secparam/15}+2^{1-\secparam}.
\]
\end{lemma}
\begin{proof}
Consider the following truncated experiment.
Run \(\Hyb'_{\pty,k}\) to \(\tau_{\pty,k}\).
Measure block \(j_k\) of \(\hat D_\pty\), obtaining \(w_k\), and set \(d_k:=\QDecZ(w_k)\).
Then perform the scheduled teleportation Bell measurement and compute \(y_k\) from the corrected reports.
Stop at this point, retaining \((w_k,d_k,y_k)\) and the registers and keys needed to continue the execution.
We will compare the ideal value \(d_k\) and decoded value \(y_k\) in this experiment.

Continuing the truncated experiment with \(y_k\) and discarding \((w_k,d_k)\) exactly gives \(\Hyb'_{\pty,k}\).
Indeed, the Bell outcome on block \(j_k\) is used only through its \(X\) component to correct the pending reports.
The \(Z\) component is discarded, and the key on surviving blocks uses only their own Bell outcomes.
A Bell measurement with its \(Z\) component discarded measures computational-basis parity and then discards both qubits.
Measuring the data-side qubit first and forgetting its outcome leaves this operation unchanged, even on an entangled input.
Thus the additional measurement of \(\hat D_\pty\) does not change this continuation.
Continuing with \(d_k\) gives \(\Hyb_{\pty,k}\).
The computation of \(y_k\) is then unused and can be omitted.
Thus each measurement value has the same distribution as in the hybrid that uses it.

The two continuations agree whenever \(y_k=d_k\).
Their trace distance is therefore at most \(\Pr[y_k\ne d_k]\), the probability that the ideal measurement does not match the decoded measurement.
It remains to bound this probability in the truncated experiment.
\Cref{sec:sim-pauli-reduction} shows how to replace the adversary by one that only carries out Pauli attacks and shows that this replacement preserves the mismatch probability on branches without false identification and the probability of false identification.
With only Pauli errors, the ideal and decoded values agree whenever there are at most \(5\secparam\) faults and the honest party has not been identified.
\Cref{sec:sim-measurement-errors} bounds the probabilities of more than \(5\secparam\) faults and false identification by \(e^{-2\secparam/15}\) and \(2^{1-\secparam}\), respectively.
We combine them at the end of that subsection to finish the proof.
\renewcommand{\qedsymbol}{}
\end{proof}

\begin{lemma}
\label{lem:sim-h2-h3}
\begin{equation}
    \frac12\left\|\Hyb_2-\Hyb_3\right\|_1
    \leq(m_0+m_1)\bigl(e^{-2\secparam/15}+2^{1-\secparam}\bigr).
    \label{eq:sim-h2-h3}
\end{equation}
\end{lemma}
\begin{proof}
For each \(k\in[m_\pty]\), first use the equality \(\Hyb_{\pty,k-1}=\Hyb'_{\pty,k}\) from \cref{lem:sim-delay}, then apply \cref{lem:sim-decode-step} to reach \(\Hyb_{\pty,k}\).
The final move to \(\Hyb_{\pty,m_\pty+1}\) is exact by \cref{lem:sim-delay}.
Apply this chain first to the \(0\)-verification and then to the \(1\)-verification, and sum the \(m_0+m_1\) replacement bounds by the triangle inequality.
\end{proof}

\subsubsection{Reduction to a twirled adversary}
\label{sec:sim-pauli-reduction}
We replace the adversary in the truncated experiment by one that introduces only Pauli errors.
The replacement must preserve the probability that the ideal and decoded values differ without false identification, and the probability of false identification itself.
First, we move teleportation to input encoding and describe the stopped verification by a channel \(\mathcal T\).
This channel runs the verification on a freshly padded input, with public controls supplied by the noiseless data-side computation.
After erasing this verification's private keys, it returns the measurement records and unpadded surviving registers, or a marker if the honest party was identified.
\Cref{lem:sim-front-loading} shows that moving teleportation to input encoding gives this channel output while preserving both probabilities.
Second, after averaging over the private pads, we decompose its adversarial actions as a mixture of Pauli errors to obtain \(\mathcal T^{\mathsf{tw}}\).
\Cref{thm:sim-twirl-transfer} shows that the two channels have the same output, so bounds proved for the twirled adversary also hold in the truncated experiment.

\paragraph{The comparison channel \(\mathcal T\).}
\label{sec:sim-transfer}
For the measurement comparison, \(\mathcal T\) stops as soon as the \(k\)th decoded value is available.
We also allow it to stop at release, where its unpadded quantum output will be used in the later hybrids.

Fix \(\pty\in\{0,1\}\) and a joint input \(\omega_{\check D Z}\).
The register \(\check D\) contains \(\logicalwidth_{\pty,0}\codelength\) qubits, the initial data width of this verification.
The register \(Z\) contains the remaining execution registers, including the adversary's workspace and the other verification's registers and keys.
It also contains a classical string \(\mathbf c\) supplying this verification's public controls.
Any verification flag already computed on the data side is retained in \(Z\).
Choose a boundary \(T\), either just after a logical measurement has been corrected and decoded or at release before any delivery.

\begin{definition}
\label{def:sim-front-loaded}
The channel \(\mathcal T\) acts on \(\omega_{\check D Z}\) as follows.
\begin{enumerate}
    \item \emph{Initialize.}
    Sample a fresh uniform Pauli \(Q_{\mathsf{init}}\).
    Apply \(Q_{\mathsf{init}}\) to \(\check D\) and use the resulting physical blocks as \(\tilde\rho_{\pty,0}\).
    Set \(Q_{\pty,0}:=Q_{\mathsf{init}}\).

    \item \emph{Run.}
    Follow \cref{alg:fair-exchange-rewrite} up to \(T\), reading this verification's public controls from \(\mathbf c\).
    Correct reports and check traps as prescribed.
    Record the corrected data outcomes without using them to compute controls or the verification flag.
    Discard raw reports after correction unless they belong to the adversary's transcript or workspace.
    Operations outside this verification do not access its ciphertext or keys.
    If \(P_h\) is identified during verification \(Y\), output \(\bot_Y\) and discard everything else.

    \item \emph{Stop.}
    Unpad the surviving blocks.
    Discard the trusted party's records of this verification's keys, trap pads, permutations, and re-encryption Paulis.
    If \(T\) ends a measurement invocation, retain that invocation's corrected data string and decoded value.
    Discard the other corrected data outcomes.
    Keep the public transcript, trap-check results, counters, identifications, and all other registers.
\end{enumerate}
\end{definition}

\paragraph{Moving teleportation to input encoding.}
For the truncated experiment in \cref{lem:sim-decode-step}, take \(\tau=\tau_{\pty,k}\) and apply the output rules of \(\mathcal T\) to the retained state.
On branches where \(P_h\) was identified, these rules keep only a marker recording which verification identified it.
Otherwise, they keep \((w_k,d_k,y_k)\), unpad the surviving blocks, and discard this verification's private keys and randomness.
The probability of a mismatch without false identification and each false-identification probability are unchanged.
For the later release comparisons, take \(\tau\) to be release and use the same output rules.

Let \(V_{\pty,t}\) be the product of the prescribed coordinate Cliffords through time \(t\), with their public controls resolved.
Include every unitary instruction of the compiled circuit and all identity passes.
Keep the original wire labels, extending gates by the identity on previously measured wires.
Run the data-side computation up to \(\tau\) first, keeping its outcomes and controls in \(Z\).
Apply \(V_{\pty,\tau}^\dagger\) to its final register \(\hat D_\pty\), using the Clifford product determined by those controls.
Call the resulting register \(\check D\) and its joint state with \(Z\) \(\omega_{\check D Z}\).

\begin{lemma}
\label{lem:sim-front-loading}
After applying these output rules, the delayed-teleportation experiment has joint output \(\mathcal T(\omega_{\check D Z})\).
\end{lemma}
\begin{proof}
The data-side computation uses only the prescribed circuit and its own outcomes.
Its operations commute with the interaction on the other registers, so they can be performed first, with their classical results supplied at the original times.
This reordering preserves their correlations with the adversary and the other verification.
Set \(V:=V_{\pty,\tau}\).
The conjugate gates on \(M_\pty\) can likewise be grouped into \(V^*\) immediately before teleportation.

At time \(t\), let \(Q\) be the delayed experiment's current key, initialized at the identity and not yet updated with a Bell outcome.
If the initial record is instead \(Q_{\mathsf{init}}\), the same protocol updates give the restriction of
\begin{equation}
    QV_{\pty,t}Q_{\mathsf{init}}V_{\pty,t}^\dagger
    \label{eq:sim-key-rule}
\end{equation}
to the surviving wires and any measured wire whose reports still await correction.
Deleting a measured-wire factor commutes with every later update, since later gates act on other wires.

Writing
\[
    I\otimes V^*=(V\otimes V^*)(V^\dagger\otimes I)
\]
and using \cref{lem:sim-bell-covariance}, the Bell measurement with outcome \(P'\) equals a Bell measurement on \((\check D,M_\pty)\) with outcome \(P=V^\dagger P'V\).
Here \(Q\) is the delayed experiment's record just before teleportation.
Its updated key is
\[
    QP'
    =QVPV^\dagger.
\]
By \cref{eq:sim-key-rule}, this is precisely the key obtained by starting with \(P\) and performing the protocol's key updates, including the factors needed for pending reports.

The Bell measurement on \((\check D,M_\pty)\) now commutes with the preceding interaction.
Moving it to input encoding teleports \(\check D\) into \(\tilde\rho_{\pty,0}\) with uniform pad \(P\), as in \cref{eq:sim-teleport}, and sets \(Q_{\pty,0}:=P\).
Earlier data corrections may be performed and then discarded because they affect neither the supplied controls nor the trap tests.
These are exactly the stopping and erasure rules of \(\mathcal T\), proving the claim.

For the measurement comparison, the additional data-side measurement leaves block \(j_k\) in \(\ket{w_k}\), with \(w_k\) retained in \(Z\).
Starting from \(\check D\), the prescribed gates and earlier measurements return exactly this state at \(\tau\).
This follows because every previously measured block is retained in its measured state and later gates act trivially on it.
For the release comparisons in \(\Hyb_4\) and \(\Hyb_5\), any discarded measured-wire block of \(M_\pty\) may instead be Bell-measured with a fixed zero block and its outcome discarded.
The same argument then applies, also when the output data is fixed and its final state discarded.
\end{proof}

\paragraph{The twirled adversary.}
\label{sec:sim-conventions}
Index the corrupted party's coordinate actions in \(\PiGate\) and \(\PiMeas\) by \(s=1,2,\ldots\).
By purification and deferred measurement, represent action \(s\) by a unitary \(U_s\) on the current message and an enlarged workspace \(E\).
Place it after the prescribed operation and before the prescribed output measurement, if any.
It may depend on the preceding classical messages.
Include public basis changes in the prescribed operation so that output measurements are in the computational basis.
Apply the construction's deadline and default-message rules.
Replace missing quantum slots by independently padded \(\ket0\) states and missing or malformed reports by zeros.
These channels and the disposal of excess slots are included in this representation.
After identification, the corrupted party takes no further protocol roles, but still applies its final output channel.

Define \(\mathcal T^{\mathsf{tw}}\) by making the following replacements in \(\mathcal T\), up to \(T\) and the first identification.
\begin{enumerate}
    \item \textbf{Gate-evaluator action.}
    Expand \(U_s=\sum_P P\otimes A_P\) and replace it by the Pauli-replacement channel of \cref{def:pauli-replacement},
    \[
        \mathcal W_{U_s}(\rho)
        =\sum_P(P\otimes A_P)\rho(P\otimes A_P)^\dagger.
    \]
    On label \(P\), this applies \(P\) to the message and \(A_P\) to the workspace.

    \item \textbf{Measurement or checker action.}
    Replace the action together with its report correction.
    For a \(q\)-qubit message, use the workspace instrument
    \[
        A_{a,e}:=2^{-q/2}\bra a U_s\ket{a\oplus e},
        \qquad a,e\in\{0,1\}^q.
    \]
    Its operators satisfy \(\sum_{a,e}A_{a,e}^\dagger A_{a,e}=I_E\).
    On label \((a,e)\), retain \(a\) as the raw report.
    Measure the unpadded message and flip its outcome string by \(e\) to obtain the corrected outcomes.
    Erase the measured keys.
\end{enumerate}
Each replacement selects a label by an instrument on the workspace and applies a Pauli error to the message.
For the second replacement, this error is \(X^e\).

It remains to show that twirling preserves the output of \(\mathcal T\).

\begin{theorem}
\label{thm:sim-twirl-transfer}
For every joint input \(\omega\),
\[
    \mathcal T(\omega)=\mathcal T^{\mathsf{tw}}(\omega).
\]
\end{theorem}

We prove the equality by replacing the actions one at a time.
Let \(\mathcal T_s\) replace the first \(s\) actions, so \(\mathcal T_0=\mathcal T\).
The next two facts show that the message pads remain uniform and that the measurement replacement preserves the reports.

Let \(N\) be the message of action \(s\), after the prescribed operation.
It contains the current coordinate of all unmeasured data blocks for a gate evaluator, one data qubit for a measurement evaluator, and no data for a checker, together with the prescribed traps.
Condition on the classical history before \(U_s\), excluding keys and trap pads but including permutations, re-encryption Paulis, and earlier replacement labels.
Let \(B\) contain the data blocks still held by \(\trustQStorage\), \(Q\) the joint pad of \(NB\), and \(\mathcal P\) the Pauli group on \(NB\).

\begin{lemma}[Uniform pads]
\label{lem:sim-pad}
In \(\mathcal T_{s-1}\), for every such history, the conditional joint state has the form
\[
    \frac1{|\mathcal P|}\sum_{Q\in\mathcal P}\dyad Q\otimes\OTP_Q^{NB}(\sigma),
\]
where \(\sigma\) is independent of \(Q\).
\end{lemma}
\Needspace{6\baselineskip}
\begin{proof}
Initially, \(Q_{\mathsf{init}}\) is uniform and independent of \(\omega\).
Inductively, each step preserves the stated form:
\begin{itemize}
    \item Fresh traps have independent uniform pads, including checker traps written as \(\OTP_{UL_bU^\dagger}(U\ket{b^{\logicalwidth}})\).
    Permutations relabel keys bijectively, as do prescribed Clifford and re-encryption steps:
    \[
        RU\,\OTP_Q(\sigma)U^\dagger R^\dagger
        =\OTP_{RUQU^\dagger}(U\sigma U^\dagger).
    \]
    \item A replaced gate action \(P\otimes A_P\) commutes with the pad channel on its message, preserving the form on each label branch.
    A replaced measurement applies its labelled workspace operator and measures the data with the indicated bit flips.
    The remaining pads are unchanged.
    \item Correcting an honest computational- or Hadamard-basis outcome equals decrypting before measurement.
    Deleting the measured key leaves the remaining keys uniform and independent of the corrected outcome and unpadded state.
\end{itemize}
Trap tests, counters, and identifications use only corrected outcomes and trap pads.
Public controls come from \(\mathbf c\).
Interleaved operations do not use this verification's ciphertext or keys.
Thus classical processing also preserves the form, as does summing branches with the same history.
\end{proof}

\begin{lemma}
\label{lem:sim-measurement-replacement}
The measurement replacement at action \(s\) of \(\mathcal T_{s-1}\) preserves the joint state of its raw report, corrected outcomes, workspace, and remaining registers after erasing the measured keys.
\end{lemma}
\begin{proof}
By \cref{lem:sim-pad}, the message pad \(X^xZ^z\) is uniform and independent of the unpadded joint state and remaining keys.
Averaging over \(z\) removes the off-diagonal terms of the unpadded message in the computational basis.
For a surviving basis string \(b\), the workspace operator producing report \(a\) is \(\bra a U_s\ket{b\oplus x}\), and the corrected string is \(a\oplus x\).
Set \(e:=a\oplus x\oplus b\).
Then \(b\oplus x=a\oplus e\) and the corrected string is \(b\oplus e\).
Averaging over the uniform \(x\) supplies the factor \(2^{-q}\), giving exactly the operator \(A_{a,e}\) and the stated replacement on each \((a,e,b)\) branch.
The calculation applies to the operator-valued diagonal blocks of any joint input, so it also preserves reference correlations.
\end{proof}

\begin{proof}[Proof of \cref{thm:sim-twirl-transfer}]
It suffices to show \(\mathcal T_{s-1}(\omega)=\mathcal T_s(\omega)\) for every \(s\).
The two executions agree up to \(U_s\).
Fix the conditioning value of \cref{lem:sim-pad} and write the pad of \(N\) as \(Q_N\).
By \cref{lem:sim-pad}, \(Q_N\) is uniform and independent of the remaining keys and of the unpadded state \(\sigma\).
If this action returns a measurement report, \cref{lem:sim-measurement-replacement} gives equality.
The measured keys are never used again, and the replacement preserves the raw report and all corrected outcomes.
It remains to treat a gate-evaluator action.

We claim that the continuation after \(U_s\), including the terminal map, can be written as \(\mathcal C_s\circ\OTP_{Q_N}^{-1}\).
Here \(\mathcal C_s\) does not depend on \(Q_N\) and acts on \(\sigma\)'s registers after decryption.
By the evaluator order in \cref{alg:pi-circuit}, each returned qubit is honestly measured, re-encrypted by an honest gate, or unpadded at \(T\) before \(\adv\) can act on it again.
Move these decryptions backwards to just after \(U_s\), as follows.
\begin{itemize}
    \item For an honest measurement, the raw outcome is discarded.
    Its corrected outcome equals decryption followed by measurement.
    \item For unpadding at \(T\), the terminal map already decrypts.
    \item For an honest gate, the party applies \(U'\) and a fresh private data re-encryption \(R_D\) to \(\OTP_{Q'}(\cdot)\), where \(Q'\) is the current key.
    This key is obtained from the corresponding components of \(Q_N\) by the intervening Clifford updates.
    The step sets the new key to \(R_DU'Q'U'^{\dagger}\).
    Define \(Q^{\mathsf{new}}:=R_DU'Q'U'^\dagger\).
    For each \(Q'\), the map \(R_D\mapsto Q^{\mathsf{new}}\) is a bijection, so \(Q^{\mathsf{new}}\) is uniform and independent of \(Q'\).
    The subsequent protocol uses \(R_D\) only through the updated key.
    Its private record is discarded at \(T\).
    Therefore the step equals decrypting \(Q'\), applying \(U'\), and padding with a fresh uniform key \(Q^{\mathsf{new}}\).
\end{itemize}
Between \(U_s\) and these points, the key of \(N\) is changed only by prescribed Cliffords \(W\).
Since \(\OTP^{-1}_{WQ'W^\dagger}\circ\operatorname{Ad}_W=\operatorname{Ad}_W\circ\OTP^{-1}_{Q'}\), each decryption moves back to immediately after \(U_s\).
Operations of \(\adv\) and all other operations in between act on registers disjoint from the part being decrypted, and they do not depend on its key.
On halting branches the continuation discards everything, which also has this form.

In \(\mathcal T_{s-1}\), averaging over \(Q_N\) and applying \cref{eq:sim-twirl} gives
\[
    \E_{Q_N}\left[\mathcal C_s\circ\OTP_{Q_N}^{-1}\circ\,\mathcal U_s\circ\OTP_{Q_N}\right](\sigma)=\mathcal C_s\bigl(\mathcal W_{U_s}(\sigma)\bigr).
\]
The same average in \(\mathcal T_s\) gives \(\mathcal C_s(\mathcal W_{U_s}(\sigma))\) as well, because \(\mathcal W_{U_s}\) commutes with \(\OTP_{Q_N}\).
Where the decryption of a measured part is a corrected measurement, the version of \cref{eq:sim-twirl} with outcome correction applies.
Summing over conditioning values proves the claim.
\end{proof}

Together, \cref{lem:sim-front-loading,thm:sim-twirl-transfer} show that the truncated experiment and \(\mathcal T^{\mathsf{tw}}\) have the same probability of a mismatch \(y_k\ne d_k\) without false identification.
They also have the same probability of identifying \(P_h\) during each verification.
Thus bounds on these two events for the twirled adversary apply to the truncated experiment as well.

\subsubsection{Agreement of the ideal and decoded measurements}
\label{sec:sim-measurement-errors}
We now show why the ideal and decoded measurements agree in \(\mathcal T^{\mathsf{tw}}\) with overwhelming probability.
Each faulty action can change only one physical coordinate of a code block.
The secret traps limit the number of such faults, so the resulting errors remain within the code's correction radius.
We also bound false identification, since the honest party no longer protects the data once it has been identified.

Let \(P_h\) be the honest party and \(P_c\) the corrupted party, with \(c=1-h\).
Count a corrupted gate-evaluator action as a fault when its Pauli label is nonidentity, and a corrupted \(\PiMeas\) evaluator action as a fault when \(e\ne0\).
Let \(L_\pty\) be the number of these faults in the \(\pty\)-verification before the first identification.

Each replacement label, either \(P\) or \((a,e)\), is selected by an instrument on \(E\) alone.
Its probability therefore depends only on the current workspace state.
Thus the fresh permutations remain uniform even conditioned on the history and current label.
We prove in \cref{lem:sim-fault-count} that histories with more than \(5\secparam\) faults have total probability at most \(e^{-2\secparam/15}\).
\Cref{lem:sim-false-identification} bounds the probability of falsely identifying \(P_h\) during this verification by \(2^{-\secparam}\).

\begin{lemma}[Fault count]
\label{lem:sim-fault-count}
\label{cor:sim-fault}
In \(\mathcal T^{\mathsf{tw}}\),
\[
    \Pr[L_\pty>5\secparam]\leq e^{-2\secparam/15}.
\]
\end{lemma}
\begin{proof}
For a counted gate action with prescribed gate \(U\) and label \(P\), the Pauli
\[
    \tilde P:=(U^\dagger)^{\otimes3}PU^{\otimes3}
\]
has a nonidentity component.
The hidden permutation assigns that component to a \(\ket0\)-trap detecting \(X\) or a \(\ket+\)-trap detecting \(Z\) with probability at least \(\frac13\).
The checker is honest, so detection adds a strike against \(P_c\).
A counted measurement action is detected with probability at least \(\frac12\), immediately identifying \(P_c\).
Thus every counted action is detected with conditional probability at least \(\frac13\).

The detection indicators therefore stochastically dominate independent Bernoulli variables of parameter \(\frac13\).
To see this, let \(p_\ell\geq\frac13\) be the conditional detection probability at the \(\ell\)th fault and sample a fresh uniform \(V_\ell\in[0,1]\).
Couple detection to \(V_\ell\leq p_\ell\) and the Bernoulli variable to \(V_\ell\leq\frac13\).
Append independent variables if execution stops early.
If \(L_\pty>5\secparam\), the first \(5\secparam\) counted actions have fewer than \(\secparam\) detections, since \(\secparam\) gate detections or one measurement detection would identify \(P_c\) and stop the count.
The Chernoff bound of \cref{lem:chernoff}, with \(\mu=5\secparam/3\) and \(\delta=2/5\), gives
\[
    \Pr[L_\pty>5\secparam]
    \leq\Pr[\operatorname{Bin}(5\secparam,1/3)<\secparam]
    \leq e^{-2\secparam/15}.
\]
\end{proof}

\begin{lemma}[False identification]
\label{lem:sim-false-identification}
In \(\mathcal T^{\mathsf{tw}}\),
\[
    \Pr[\text{\(P_h\) is identified during the \(\pty\)-verification}]\leq2^{-\secparam}.
\]
\end{lemma}
\begin{proof}
The honest party's fresh traps never fail, so identifying \(P_h\) requires \(\secparam\) false alarms from \(P_c\) acting as checker.
For a fixed replacement label \((a,e)\), each checker trap pair has zero, one, or two outcomes flipped by \(e\).
Two changed outcomes identify \(P_c\) with certainty.
A single changed outcome lands on the returned trap or the fresh trap with equal probability.
If \(n\geq1\) pairs each have one changed outcome and none has two, the independent permutations give
\[
    \Pr[\text{false alarm}]=2^{-n}
    \leq1-2^{-n}=\Pr[\text{\(P_c\) identified}].
\]
Conditioned on either event, the false-alarm probability is at most \(\frac12\).
Reaching \(\secparam\) such alarms before \(P_c\) is identified therefore has probability at most \(2^{-\secparam}\).
\end{proof}

\begin{remark}[Error support]
\label{rem:sim-error-support}
Fix a label history in \(\mathcal T^{\mathsf{tw}}\) with \(L_\pty\leq5\secparam\) and no identification of \(P_h\) before \(T\).
At every \(\tau\leq T\), the unpadded unmeasured data differs from its prescribed evolution by a Pauli \(F_\tau\) of weight at most \(5\secparam\) per block, jointly with all other registers on this history.
Each corrected data string has the form \(w\oplus e\) with \(|e|\leq5\secparam\), where \(w\) is the measurement outcome under the prescribed evolution.
\end{remark}
Each counted action contributes errors or outcome flips at only its current coordinate, and prescribed coordinate Cliffords and Pauli re-encryptions preserve coordinate support.
Checker actions do not touch data, and after \(P_c\) is identified all remaining steps are honest.
Thus commuting the errors through the prescribed gates gives \(F_\tau\) supported on at most \(L_\pty\) coordinates, with the same bound on outcome flips.

\begin{proof}[Completion of the proof of \cref{lem:sim-decode-step}]
By \cref{lem:sim-front-loading,thm:sim-twirl-transfer}, the truncated experiment and \(\mathcal T^{\mathsf{tw}}\) have the same measurement records on branches without false identification.
They also have the same false-identification probabilities.
We bound the mismatch probability by one on false-identification branches and analyze the remaining branches in \(\mathcal T^{\mathsf{tw}}\).

Suppose \(P_h\) has not been identified and \(L_\pty\leq5\secparam\).
By \cref{rem:sim-error-support}, the corrected report is \(w_k\oplus e\) with \(|e|\leq5\secparam\).
The string \(w_k\) is the outcome of the noiseless encoded measurement, and \(5\secparam\leq t_{\mathsf{corr}}\).
The measurement interface of \cref{def:construction-qecc} therefore gives
\[
    y_k=\QDecZ(w_k\oplus e)=\QDecZ(w_k)=d_k.
\]
Thus the ideal and decoded measurement values can differ only if there are more than \(5\secparam\) faults or \(P_h\) was falsely identified.

By \cref{lem:sim-fault-count}, the first event has probability at most \(e^{-2\secparam/15}\).
By \cref{lem:sim-false-identification}, the false-identification probability in the current verification is at most \(2^{-\secparam}\).
For \(\pty=1\), the preceding \(0\)-verification is fully delayed.
Applying the same reduction at its release gives the same \(2^{-\secparam}\) bound for that verification.
The later operations do not change its identification record.
A union bound now gives
\[
    \Pr[y_k\ne d_k]\leq e^{-2\secparam/15}+2^{1-\secparam}.
\]
Continuing the truncated experiment with \(y_k\) or \(d_k\) therefore gives hybrids at trace distance at most this quantity, as required.
\end{proof}

\subsection{\texorpdfstring{\(\Hyb_4\)}{Hyb4}: ideal verification on the data side}
\label{sec:sim-h4}

\(\Hyb_4\) replaces the protocol-level execution of the compiled verification circuit by a direct evaluation of the (uncompiled) verification.
Explicitly, it changes the following phases of \(\Hyb_3\), as specified in \cref{alg:sim-final-hybrids-updated}.
\begin{enumerate}
    \item \textbf{Input encoding.}
    After extracting \(D_c\), replace the preparation of the data-side registers by ideal verification:
    \[
        (f_h,J_h)\gets\VerCircuit_h(I_h),
        \qquad
        (f_c,J_c)\gets\VerCircuit_c(D_c),
    \]
    using the verification instruments of \cref{sec:formal_model}.
    For each \(\pty\in\{0,1\}\), encode \(J_\pty\) blockwise using \(\QEnc\), obtaining only the output blocks \(\hat D_\pty\).
    Retain \(f_0,f_1\) and discard the instruments' unused workspace and measurement records.

    \item \textbf{Verification.}
    Leave \(\hat D_\pty\) untouched instead of applying the data-side gates and measurements.
    The reported measurements are replaced as follows. 
    For intermediate measurements which determine later classically controlled bits, sample an independent uniform bit as the outcome instead of decoding the reported measurement results. 
    The final verification outcome is \(f_\pty\), which was already computed.\footnote{Any wire which would be discarded in $\Hyb_3$ during verification is also discarded here.}

    % At each intermediate measurement which determines the next classically controlled gate, sample an independent uniform bit as the outcome instead of decoding the reported measurement results.

    % At the end of verification, use the already computed \(f_\pty\) as the verification flag.

    \item \textbf{Release.}
    For each selected delivery, teleport \(\hat D_\pty\) by Bell-measuring it with the surviving blocks of \(M_\pty\).
    Use the resulting teleportation Pauli to update \(Q_{\pty,\mathsf{out}}\) and deliver as in \(\Hyb_3\).
\end{enumerate}
All other operations are inherited from \(\Hyb_3\).

\Needspace{5\baselineskip}
\begin{lemma}
\label{lem:sim-h3-h4}
\(\Hyb_3=\Hyb_4\).
\end{lemma}
\begin{proof}
% In \(\Hyb_3\), a consumed wire's blocks of \((\hat D_\pty,M_\pty)\) are retained only for a Bell measurement whose outcome is discarded.
% Measuring and then discarding these blocks has the same effect on every remaining register as tracing them out.
% No later gate acts on them, no data-report correction uses their key factors, and the delivered key uses only output-wire factors.
% Thus the blocks and their factors in \(Q\) may be discarded when the wire is consumed.
% Retain the decoded logical values for controls and the verification flag; the data-side physical outcome strings have no further use.

The verification computation is an honest execution of the compiled circuit. 
\Cref{lem:sim-injection} shows that 1) the compiled verification circuit correctly implements the ideal verification and 2) the intermediate measurement outcomes are uniform and independent of the input or output. Therefore the reported measurement outcomes (both intermediate and final) are identically distributed in $\Hyb_3$ and $\Hyb_4$.
Finally, each intermediate independent bit may be sampled when its measurement invocation ends, since it is unused before then.
\end{proof}

\subsection{\texorpdfstring{\(\Hyb_5\)}{Hyb5}: ideal honest output}
\label{sec:sim-h5}

\(\Hyb_5\) replaces the honest party's decoded delivery in \(\Hyb_4\) by the corresponding noiseless post-verification output.

Explicitly, change the Delivery phase whenever \(P_h\) is selected to receive the output of the \(\pty\)-verification.
Noiselessly decode \(\hat D_\pty\) to recover \(J_\pty\), set \(O_h:=(d,J_\pty)\), and discard \((M_\pty,\tilde\rho_{\pty,\mathsf{out}})\) without a Bell measurement or key computation.
Thus \(P_h\) receives \(J_c\) on acceptance and \(J_h\) on rejection.
The decision, the adversary's delivery, and branches where \(P_h\) receives no delivery are inherited from \(\Hyb_4\).

\Needspace{5\baselineskip}
\begin{lemma}
\label{lem:sim-h4-h5}
\(\frac12\|\Hyb_4-\Hyb_5\|_1\leq2e^{-2\secparam/15}\).
\end{lemma}
\begin{proof}
The experiments agree until release.
Fix \(\pty\) and compare the branches where its verification supplies \(P_h\)'s output.
On these branches, \(P_h\) is not identified, and its delivery key is used only to unpad the ciphertext before decoding.
We may therefore erase this verification's private keys after unpadding, as required by \cref{thm:sim-twirl-transfer}, while retaining the other verification's ciphertext and key for the adversary's delivery.

Fix the supplied public-control string \(\mathbf c\) and use its subnormalized joint input state \(\omega_{JZ}\) of \(J_\pty\) and the remaining registers \(Z\), including the verification flags and any reference.
Apply \cref{lem:sim-front-loading} with \(\tau\) the release step.
For \(\Hyb_4\), the comparison input \(\check D\) is obtained by encoding \(J_\pty\), adjoining zero blocks on the consumed wires, and applying \(V_{\pty,\tau}^\dagger\).
The prescribed evolution returns the encoded \(J_\pty\) on the output blocks: each consumed block is a fixed zero block when measured, and later gates act trivially on it.
For \(\Hyb_5\), discarding \(M_\pty\) equals Bell-measuring it with a fixed state and discarding both measured registers and the outcome.
Thus its comparison uses a fixed input in place of \(\check D\) and discards the resulting output, while retaining \(J_\pty\) untouched for \(P_h\).

By \cref{thm:sim-twirl-transfer}, both comparisons equal their Pauli replacements.
For each history \(\eta\), \cref{lem:sim-product-form} gives the same completely positive map \(\mathcal N_\eta\) on \(Z\) in both comparisons.
Include in this map the restriction to release decisions that send this verification's output to \(P_h\); these decisions use only the flags and identification record in \(Z\).
The two subnormalized outputs, before the remaining delivery and the adversary's final channel, are therefore respectively
\[
    \bigl((\QDec^{\otimes\logicalwidth_{\pty,\mathsf{out}}}
    \circ\operatorname{Ad}_{F_\eta}
    \circ\QEnc^{\otimes\logicalwidth_{\pty,\mathsf{out}}})
    \otimes\mathcal N_\eta\bigr)(\omega_{JZ}),
    \qquad
    (\id_J\otimes\mathcal N_\eta)(\omega_{JZ}).
\]
If \(L_\pty\leq5\secparam\), \cref{rem:sim-error-support} bounds the weight of \(F_\eta\) on each block by \(5\secparam\leq t_{\mathsf{corr}}\).
The decoding guarantee of \cref{def:construction-qecc} makes these joint outputs equal, including their correlations with \(Z\).
On every other history, their trace-distance contribution is at most their common trace.
After summing over histories and supplied control strings, the total weight of these histories is at most \(\Pr[L_\pty>5\secparam]\leq e^{-2\secparam/15}\) by \cref{lem:sim-fault-count}.
The remaining operations cannot increase trace distance, so summing over \(\pty\in\{0,1\}\) proves the claim.
\end{proof}

\begin{lemma}[Product form of replaced executions]
\label{lem:sim-product-form}
Fix the supplied public-control string \(\mathbf c\) in \(\mathcal T^{\mathsf{tw}}\), and discard the corrected data outcomes.
Let \(\mathcal E\) be the prescribed data evolution with measured blocks discarded.
For each history \(\eta\) of replacement labels, trap outcomes, and identifications on which \(P_h\) is not identified, there is a completely positive map \(\mathcal N_\eta\) on \(Z\) such that the subnormalized output is
\[
    \bigl((\operatorname{Ad}_{F_\eta}\circ\mathcal E)\otimes\mathcal N_\eta\bigr)(\omega),
\]
where \(F_\eta\) is the Pauli of \cref{rem:sim-error-support} at \(T\).
The same map \(\mathcal N_\eta\) works for every joint input \(\omega\).
\end{lemma}
\begin{proof}
With \(\mathbf c\) fixed, the data undergoes the prescribed operations and the Pauli components of the replacement labels.
Commuting these Paulis through the prescribed evolution gives \(F_\eta\).
The labelled workspace operators and trap tests act only on \(Z\), and their composition gives \(\mathcal N_\eta\).
For a corrupted measurement, \cref{lem:sim-measurement-replacement} includes the raw report in the label of an instrument on the workspace.
Discarding the corrected outcome leaves the prescribed data measurement with its outcome discarded.
Honest reports go only to \(\trustQStorage\) and are also discarded.
Thus the maps factor on each history without requiring the input state to be a product.
\end{proof}

\subsection{\texorpdfstring{\(\Hyb_6\)}{Hyb6}: removing false identification}
\label{sec:sim-h6}

\(\Hyb_6\) replaces the release rule of \(\Hyb_5\) on false-identification branches by the ideal abort rule.

Explicitly, if \(P_h\) was identified, noiselessly decode \(\hat D_h\) to recover its own post-verification register \(J_h\) and set \(O_h:=(\rej,J_h)\) in place of its default output.
Discard the remaining teleportation registers without any final delivery to \(\adv\), and then run \(\adv\)'s final channel as before.
All other branches are inherited from \(\Hyb_5\).

\Needspace{5\baselineskip}
\begin{lemma}
\label{lem:sim-h5-h6}
\(\frac12\|\Hyb_5-\Hyb_6\|_1\leq2^{1-\secparam}\).
\end{lemma}
\begin{proof}
The experiments agree until release and differ only if \(P_h\) has been identified.
This event has the same probability in \(\Hyb_3\), \(\Hyb_4\), and \(\Hyb_5\): \cref{lem:sim-injection} preserves the joint law of the verification interaction in the first transition, and the second changes only delivery.
Apply \cref{lem:sim-front-loading,thm:sim-twirl-transfer} to each verification of \(\Hyb_3\), stopping at release.
These comparisons preserve the probability of identification in each verification, which is at most \(2^{-\secparam}\) by \cref{lem:sim-false-identification}.
The union bound over the two verifications therefore gives
\[
    \frac12\|\Hyb_5-\Hyb_6\|_1
    \leq\Pr[\text{\(P_h\) is identified}]
    \leq2\cdot2^{-\secparam}
    =2^{1-\secparam}.
\]
The first inequality follows by summing the subnormalized outputs on the differing branches, so it also accounts for the changed adversarial delivery and any reference correlations.
\end{proof}

\subsection{Equality with the ideal execution}

\begin{lemma}
\label{lem:sim-h6-ideal}
$\Hyb_6=\IDEAL^{h}_{\Sim^{\adv}}(\secparam,\rho)$.
\end{lemma}
\begin{proof}
Compare \(\Hyb_6\) with \cref{alg:sim-simulator} interacting with \(\Ffair\).
The corrupted verification can be postponed until the ideal interaction: the internal verifications access neither its input \(D_c\) nor its output \(J_c\), and use \(f_c\) only at release.
On abort branches, its outputs are discarded, so this operation can be omitted even when $D_c$ is entangled with retained registers.
Consumed blocks of \(M_\pty\) and their factors in \(Q\) are already discarded at the same times as in the simulator.
On the surviving blocks, both apply the same conjugate gates and re-encryption updates.

All remaining operations agree: the input extraction, EPR preparation, uniform added measurement outcomes, and verification transcript are identical; $\Ffair$'s outputs match the release rule of $\Hyb_6$, including aborts; and the simulator uses the same Bell measurement and update \(Q_{\pty,\mathsf{out}}\leftarrow Q_{\pty,\mathsf{out}}P\) before delivery.
Thus the two executions induce the same joint output state.
\end{proof}

\begin{proof}[Proof of \cref{thm:sim-security}]
Combine \cref{lem:sim-h0-h1,lem:sim-h1-h2}, \cref{eq:sim-h2-h3}, and \cref{lem:sim-h3-h4,lem:sim-h4-h5,lem:sim-h5-h6,lem:sim-h6-ideal} with the triangle inequality to obtain
\[
    \frac12\left\|
        \REAL^{h}_{\PiFair,\adv}(\secparam,\rho)
        -\IDEAL^{h}_{\Sim^{\adv}}(\secparam,\rho)
    \right\|_1
    \leq(m_0+m_1+2)\,e^{-2\secparam/15}+(m_0+m_1+1)\,2^{1-\secparam}.
\]
The bound is negligible because the measurement counts \(m_0,m_1\) of \cref{alg:fair-exchange-rewrite} are polynomial in \(\secparam\).
\end{proof}

Together with \cref{lem:sim-correctness}, the theorem gives information-theoretic security in the sense of \cref{dfn:secure-quantum-fair-exchange} under the stated assumptions.

% \Hao{
% Two features of the argument are essential.
% First, the transitions through a verification are exact except for the decode replacements of \cref{lem:sim-decode-step}.
% Every added measurement outcome and decision flag is a decoding of a codeword that the corrupted party has handled, so replacing it by a data-side value is a statistical step.
% Second, the conjugate of every prescribed coordinate Clifford, including unconditional gates and identity passes, is mirrored on $M_\pty$, and the released key is the protocol's indexed pad record after its teleportation update.
% Pauli twirling enters only through \cref{thm:sim-twirl-transfer}, and there only to bound the probabilities of decode failures, of wrong honest outputs, and of false identification.
% The final joint state, including the keys retained by the corrupted party, is never twirled.
% }

% \input{unused/proof}

% \input{preprocessing}

% \input{unused/one-side-identifiable}
% \input{unused/quantum-fair-exchange}
% \input{unused/n-party-quantum-fair-exchange}

% \input{unused/future-works}

% \input{unused/acknowledgements}

\bibliographystyle{alpha}
\bibliography{abbrev0,references,crypto}

\end{document}